\pdfoutput=1
\documentclass[aps,pra,twocolumn,superscriptaddress,longbibliography,nofootinbib]{revtex4-2}
\usepackage{amsmath,amssymb,amsthm,mathtools}
\usepackage[dvipsnames]{xcolor}
\usepackage{booktabs}%
\usepackage{enumitem}

\usepackage{graphicx}
\graphicspath{{figures/}}
\usepackage{tikz}
\usetikzlibrary{arrows.meta,positioning,decorations.pathreplacing}
\definecolor{edgecol}{HTML}{A50F15}
\tikzset{
  xin/.style={circle,draw,thick,minimum size=7mm,inner sep=0pt},
  xedge/.style={draw=edgecol,fill=edgecol!8,thick,rounded corners=2pt,minimum width=11mm,minimum height=5.5mm,inner sep=2pt},
  xslot/.style={draw,fill=white,minimum width=11mm,minimum height=1.0cm,inner sep=1pt,align=center},
  xg/.style={draw,fill=white,minimum height=5.5mm,minimum width=7mm,inner sep=1.5pt},
}

\usepackage[hyperfootnotes=false,colorlinks=true,linkcolor=blue!50!black,citecolor=blue!50!black,urlcolor=blue!50!black]{hyperref}
\usepackage{orcidlink}%

\theoremstyle{plain}
\newtheorem{theorem}{Theorem}[section]
\newtheorem{proposition}[theorem]{Proposition}
\newtheorem{lemma}[theorem]{Lemma}
\newtheorem{corollary}[theorem]{Corollary}

\theoremstyle{definition}
\newtheorem{definition}[theorem]{Definition}

\theoremstyle{remark}

\newcommand{\R}{\mathbb{R}}
\newcommand{\Herm}{\operatorname{Herm}}
\newcommand{\Tr}{\operatorname{Tr}}
\newcommand{\Sym}{\operatorname{Sym}}
\newcommand{\Symall}{\operatorname{Sym}^{\mathrm{all}}}

\begin{document}

\title{Kolmogorov--Arnold networks on quantum data}

\author{Vu-Quoc-Minh Nguyen\,\orcidlink{0009-0007-2748-5107}}
\affiliation{Identity Quantum Computing JSC, 117 Tran Duy Hung, Hanoi, Vietnam 10000}
\author{Tuan-Vu Truong\,\orcidlink{0009-0005-6357-6060}}
\affiliation{Identity Quantum Computing JSC, 117 Tran Duy Hung, Hanoi, Vietnam 10000}
\author{Tuan-Long Nguyen\,\orcidlink{0009-0008-8355-9569}}
\affiliation{Identity Quantum Computing JSC, 117 Tran Duy Hung, Hanoi, Vietnam 10000}
\author{Van-Thuyet Tran\,\orcidlink{0009-0001-2527-8856}}
\affiliation{Identity Quantum Computing JSC, 117 Tran Duy Hung, Hanoi, Vietnam 10000}
\author{Ngoc-Ngoan Do\,\orcidlink{0009-0007-9045-7790}}
\affiliation{Identity Quantum Computing JSC, 117 Tran Duy Hung, Hanoi, Vietnam 10000}
\author{Hoang-Long Nguyen\,\orcidlink{0009-0005-7922-9266}}
\affiliation{Identity Quantum Computing JSC, 117 Tran Duy Hung, Hanoi, Vietnam 10000}

\begin{abstract}
Kolmogorov--Arnold (KA) networks build functions of several variables out of functions of one variable and addition, and their quantum versions apply the same form to quantum data.
How these networks process
their data when the inputs are non-commuting operators is not yet understood. In this work,
we show that plain  KA networks of any depth fail to capture
the noncommutative relationship in quantum data,
since no such network outputs a commutator, and some of the quantities they can reach need a depth and a cost that grow quickly with the number of inputs. The reason
is that the node, which adds the outputs of the edges, forgets their order. To
address  this, we build a network, which we call RegKAN, in which a small quantum register replaces the
node. The register applies the edges one after another, with learned operations of its own in between, so that the network keeps track of the order of its inputs. We test
the construction in simulations of several targets, including
chains of nested anticommutators, time-evolved observables and second-order response functions. In these studies, at the same number of uses of the inputs, RegKAN outperforms both multivariable quantum signal processing (M-QSP) circuits  and plain KA networks trained in the same way, and when it is trained without being told the target, its learned register and edges reveal the structure of the target, the order of its words, the direction of time, and hidden parameters such as times and delays.
\end{abstract}

\maketitle

\section{Introduction}\label{sec:intro}
Machine learning on quantum computers has been studied intensively over the past decade~\cite{biamonte2017qml,cerezo2022challenges}, mainly along two routes. The first is hybrid networks, where quantum circuits with trainable parameters are optimized classically and process classical data loaded into the circuit~\cite{schuld2021encoding,perezsalinas2020reuploading}. The advantage of this route remains unclear, for several reasons. Loading classical data into qubits is costly~\cite{aaronson2015fineprint}, many trainable circuits lose their gradients as they grow~\cite{ragone2024lie,fontana2024adjoint}, and many of the ones that keep their gradients can be simulated efficiently on a classical computer~\cite{cerezo2025simulability}.

The second route takes quantum data as input, that is, the states, Hamiltonians and processes that experiments produce. Since the data is already quantum, there is no loading step, and here an advantage can be proved for some tasks~\cite{huang2021information,huang2022experiments,chen2021memory}. What a network for such data should look like, however, is still under investigation. Most quantum networks, whether for classical or quantum data, adapt a classical design, such as convolution~\cite{cong2019qcnn}, symmetry~\cite{larocca2022group,meyer2023symmetry,nguyen2024equivariant}, attention~\cite{khatri2024quixer}, or the Kolmogorov--Arnold (KA) form~\cite{ivashkov2024qkan,daskin2024qkan}. Since these designs come from the classical world, they assume that their inputs are numbers, and numbers always commute. Only a few networks take non-commuting operators into account, such as graph networks on several graph operators~\cite{velasco2024gtnn}, whose operators are classical matrices, and quantum neurons that apply an activation function to a Hamiltonian with non-commuting terms~\cite{he2026fermidirac}, whose data are states rather than operators. Quantum operators in general do not commute, so the same two operators applied in a different order give a different result, and many quantities of physical interest, such as time-evolved observables and response functions, depend exactly on this order.

In this work, we study this problem from the perspective of the KA network.
The classical KA network rests on a theorem saying that any continuous function of several numbers can be built from functions of one number and addition~\cite{kolmogorov1957,arnold1957}, and its quantum versions keep the same form, where each edge applies a function to one operator and each node adds the results together~\cite{ivashkov2024qkan}. Here we apply the same form to inputs that are non-commuting operators, as is the case for quantum data. This design fails for such inputs because of the node. Addition does not care about order, so every time the inputs pass through a node, the network forgets in which order they came. We then show that making the network deeper only recovers part of this order, at a cost that grows quickly with the number of inputs, and that some quantities stay out of reach no matter how deep the network is. To address this problem at its source, we replace the node with a small quantum register, a few qubits that serve as a memory. The register applies the edge functions one after another, in a fixed order, with learned operations of its own in between, so it keeps track of the order that addition throws away. We call the resulting network RegKAN. It is a parameterized quantum circuit, in which fixed calls to the inputs alternate with trainable gates, and as for other parameterized circuits, a classical optimizer trains its parameters.
Circuits that call their inputs in a fixed order with learned operations in between are not new in themselves, since Low has characterized which outputs such a schedule of calls can produce~\cite{low2026mqsp}, Shen et al.\ have shown how to build noncommutative polynomials exactly with such a schedule and a register of finite size~\cite{shen2026multivariable}, and learned registers between calls to the inputs have appeared before~\cite{mo2024pqcomb}. What is new here is to place the KA edges inside such a register, to prove how much memory it needs, and to work out what the edges and the register each contribute. A recent proposal builds KA networks from a related form of quantum signal processing (QSP)~\cite{low2017qsp,sarkar2026wqsp}. Its nodes, however, still add their inputs together, so the loss of order that we study here remains. A quantum version of the KA theorem for unitary-valued functions of numbers writes the function as an ordered product of exponentials of functions of one variable, since these exponentials do not commute~\cite{dzhenzher2026unitary}, but there the inputs are still numbers.

We test RegKAN on three case studies, the chain of nested anticommutators, the time-evolved observable and the second-order response function. In all three, at the same number of uses of the inputs, RegKAN performs better than trained multivariable QSP (M-QSP) circuits~\cite{rossi2022mqsp,motlagh2024gqsp} and plain KA networks, and when it is trained without being told the target, its register and edges reveal the structure of the target, such as the order of its words, the direction of time, and hidden times and delays.

The rest of the paper is organized as follows. Section~\ref{sec:setting} recalls the classical Kolmogorov--Arnold network, and Sec.~\ref{sec:limits} carries it from numbers to operators and shows what the resulting plain KA networks cannot compute. Section~\ref{sec:cost} shows how a plain KA network on quantum data becomes a quantum circuit. Section~\ref{sec:register} introduces RegKAN, in which a register applies the edges in order, and Sec.~\ref{sec:results} tests it on three targets, the chain of nested anticommutators, which needs memory, the time-evolved observable, which needs order and the ability to skip a use of the inputs, and the second-order response, which needs memory and order together. Section~\ref{sec:conclusion} concludes, and the appendices collect further limits of plain KA networks, the proofs, the constructions and the cost of the chain as a plain KA circuit. 

\section{Kolmogorov--Arnold networks}\label{sec:setting}\label{sec:kamath}
In this section, we recall the classical Kolmogorov--Arnold network, the theorem behind it and the trainable networks built on it.

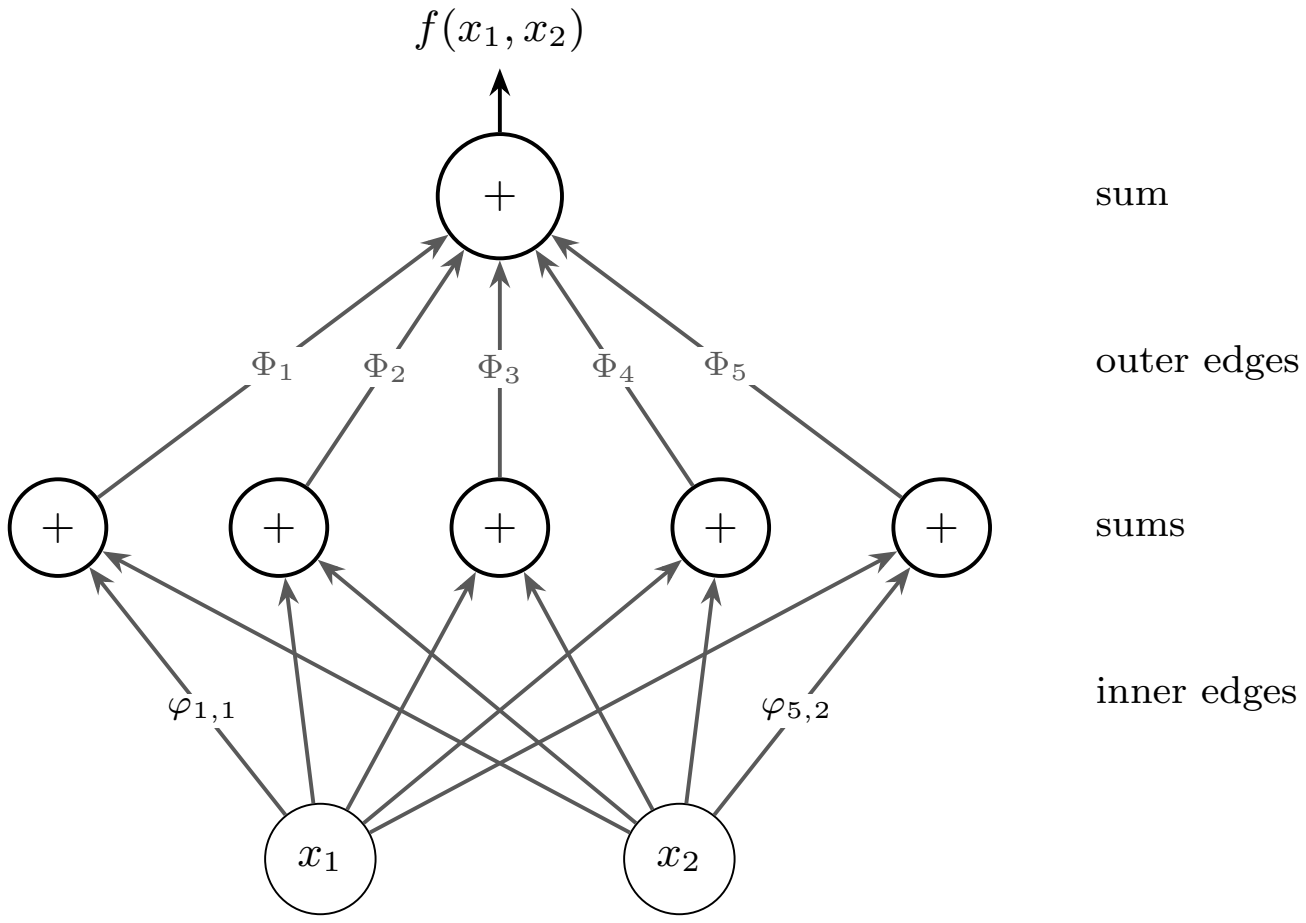
\begin{figure}[tb]
\centering
\resizebox{\columnwidth}{!}{%
\begin{tikzpicture}[font=\small,>={Stealth[length=2mm]},
  inp/.style={circle,draw,minimum size=8mm,inner sep=0pt},
  nd/.style={circle,draw,thick,minimum size=7mm,inner sep=0pt},
  e/.style={->,thick,gray!70!black},
  lab/.style={font=\scriptsize,fill=white,inner sep=1pt}]
\node[inp] (x1) at (-1.3,0) {$x_1$};
\node[inp] (x2) at (1.3,0) {$x_2$};
\foreach \q/\x in {1/-3.2,2/-1.6,3/0,4/1.6,5/3.2}{\node[nd] (s\q) at (\x,2.4) {$+$};}
\node[nd,minimum size=9mm] (f) at (0,4.8) {$+$};
\node (out) at (0,6.0) {$f(x_1,x_2)$};
\foreach \i in {x1,x2}{\foreach \q in {1,...,5}{\draw[e] (\i)--(s\q);}}
\foreach \q in {1,...,5}{\draw[e] (s\q)--node[lab,pos=0.5]{$\Phi_{\q}$}(f);}
\draw[->,thick] (f)--(out);
\path (x1)--node[lab,pos=0.42]{$\varphi_{1,1}$}(s1);
\path (x2)--node[lab,pos=0.42]{$\varphi_{5,2}$}(s5);
\node[font=\footnotesize,anchor=west] at (4.2,1.2) {inner edges};
\node[font=\footnotesize,anchor=west] at (4.2,2.4) {sums};
\node[font=\footnotesize,anchor=west] at (4.2,3.6) {outer edges};
\node[font=\footnotesize,anchor=west] at (4.2,4.8) {sum};
\end{tikzpicture}}
\caption{A classical Kolmogorov--Arnold network for two inputs. Every arrow is an \emph{edge}, which applies a function of one variable to what it carries. The inner edges $\varphi_{u,p}$ act on the inputs $x_p$, and the outer edges $\Phi_{u}$ act on the inner sums. Every circle is a \emph{node}, which adds what arrives. For two inputs, the Kolmogorov--Arnold theorem needs $2\cdot2+1=5$ inner sums, $f(x_1,x_2)=\sum_{u=1}^{5}\Phi_{u}\big(\varphi_{u,1}(x_1)+\varphi_{u,2}(x_2)\big)$. Only two inner edges are labelled.}
\label{fig:kan}
\end{figure}

Andrey Kolmogorov and Vladimir Arnold proved~\cite{kolmogorov1957,arnold1957} that every continuous function $f:[0,1]^n\to\R$ of $n$ numbers $x_1,\dots,x_n$ can be written as
\begin{equation}\label{eq:ka}
f(x_1,\dots,x_n)=\sum_{u=1}^{2n+1}\Phi_{u}\Big(\sum_{p=1}^{n}\varphi_{u,p}(x_p)\Big),
\end{equation}
where the inner functions $\varphi_{u,p}$ and the outer functions $\Phi_{u}$ each take a single variable, so the only operation that combines several variables is addition (Fig.~\ref{fig:kan}).

With numbers, which commute, even a product needs only sums and squares, by the polarization identity
\begin{equation}\label{eq:polarization}
xy=\tfrac14\big[(x+y)^2-(x-y)^2\big],
\end{equation}
a construction that fails once the inputs are operators.

Kolmogorov--Arnold networks (KANs)~\cite{liu2025kan} turn the theorem into a model with trainable parameters. They keep its structure and relax the rest. A KAN layer maps $n_{\mathrm{in}}$ numbers to $n_{\mathrm{out}}$ numbers by
\begin{equation}\label{eq:kanlayer}
y_j=\sum_{i=1}^{n_{\mathrm{in}}}\varphi_{j,i}(x_i),\qquad j=1,\dots,n_{\mathrm{out}},
\end{equation}
with one learnable one-variable function $\varphi_{j,i}$ on every edge, usually a spline or a polynomial. A KAN relaxes the theorem by learning smooth functions on its edges and by allowing any width and any number of layers.

\section{Limits of plain KA networks}\label{sec:limits}
We now carry the KA network over from numbers to operators and say exactly what the resulting networks can and cannot do. We find four limits. Three of them, the reachable set, the limit of one layer and the depth law, are exact, that is, no network goes beyond the limit, and everything within it is reached by some network. The exception is reversal symmetry, which every output has, but which from four inputs on is not sufficient for being reachable. The results are the following.%
\begin{itemize}[leftmargin=*]
\item \emph{The reachable set.} We call the set of everything that a plain KA network of any depth and width can output the reachable set. We show that it is the Jordan algebra of the inputs, which consists of everything that can be built from $I$ and the inputs with real linear combinations and the symmetric product $\tfrac12(XY+YX)$. This gives every output a symmetry. An output is a sum of \emph{words}, ordered products of inputs such as $AB$ and $BA$, with real coefficients. Reading every word backwards swaps $AB$ and $BA$, so it leaves $AB+BA$ unchanged, while $AB-BA$ changes sign. The symmetric product keeps this symmetry at every step, so every output is unchanged when its words are read backwards, and no network ever outputs a commutator such as $i[A,B]=i(AB-BA)$.%
\item \emph{Reversal symmetry is not enough.} Every reachable polynomial is unchanged by reading its words backwards, but this symmetry is not enough for a polynomial to be reachable. For up to three inputs, the reachable set contains every polynomial with this symmetry, while from four inputs on, it is strictly smaller, and the simplest polynomial that it misses is $A_1A_2A_3A_4+A_4A_3A_2A_1$ (Appendix~\ref{sec:reversal}).%
\item \emph{One layer.} A single layer sees only the run profile of each word, which records, for each input, the lengths of its runs, the unbroken stretches in which it appears, but not their order. For example, $AABAB$ and $ABAAB$ both have $A$-runs $\{2,1\}$ and $B$-runs $\{1,1\}$, so every output of one layer gives them the same coefficient. Conversely, one layer reaches every polynomial that depends only on run profiles, but for two inputs, these polynomials are only a fraction of the reachable set, which tends to zero as the words grow longer (Appendix~\ref{sec:onelayer}).%
\item \emph{The depth law.} Computing the nested anticommutator $C_m=\{A_m,\{\dots\{A_2,A_1\}\dots\}\}$, which we call the chain of $m$ inputs, takes exactly $m-1$ layers. No shallower network can output it, however wide it is.%
\end{itemize}
All of these limits come from one source, the sum at each node, which forgets the order of its inputs. In this section, we establish the reachable set and the depth law. We first carry the network over to operators and introduce the spaces of outputs of a given depth and the language of words, in which the results are stated. A built-in symmetry of every output then leads us to the reachable set, and we then turn to deeper networks and close with a summary. The other two limits are worked out in Appendix~\ref{app:limits}. The proofs of all results stated in this paper are collected in Appendix~\ref{app:proofs}.

\subsection{From numbers to operators}\label{sec:edges}

\subsubsection{Operator inputs and edges}\label{sec:opinputs}
We first carry the network over from numbers to operators, since the inputs in this paper are operators. For operators, we replace each number $x_p$ by an operator $A_p$. The inputs are $m$ Hermitian $D\times D$ matrices $A_1,\dots,A_m$, each rescaled, if needed, to a contraction, $\|A_p\|\le1$ in the operator norm, as a quantum circuit requires, since it can hold an operator only as a block of a unitary, and such a block has norm at most one (Sec.~\ref{sec:access}). An edge acts on an operator through its eigenvalues. If $A=V\,\mathrm{diag}(\lambda_1,\dots,\lambda_D)\,V^\dagger$ with $V$ unitary, then
\begin{equation}\label{eq:calculus}
\varphi(A)=V\,\mathrm{diag}\big(\varphi(\lambda_1),\dots,\varphi(\lambda_D)\big)\,V^\dagger .
\end{equation}
An edge therefore never mixes two different inputs, and all the mixing in the network happens at the nodes, which add the operators that arrive. Since the eigenvalues of a contraction lie in $[-1,1]$, an edge on an input only needs to be defined on this interval. A node adds several operators and can have a larger norm, so an edge on a node acts on a wider interval, which the circuit handles by rescaling (Sec.~\ref{sec:polyedges}).

We take every edge to be a polynomial with real coefficients, so that it maps a Hermitian operator to a Hermitian operator. This loses no generality, since an edge acts on the eigenvalues, so that $\|\varphi(A)-p(A)\|\le\max_{|x|\le1}|\varphi(x)-p(x)|$, and by the Weierstrass approximation theorem a polynomial $p$ comes as close as we like to any continuous edge $\varphi$ on $[-1,1]$. Polynomials are also the natural edges on a quantum circuit, which applies a polynomial of an input by using the input as many times as its degree~\cite{low2017qsp,gilyen2019qsvt}, once the polynomial is divided by its largest size on $[-1,1]$, and twice as many times when it mixes even and odd powers (Sec.~\ref{sec:edges-circuit}).

This operator form builds on the quantum KAN of Ivashkov et al.~\cite{ivashkov2024qkan}, whose inputs are classical vectors encoded as diagonal matrices, so that all of its operators commute. Here the operators need not commute, and then the polarization identity, Eq.~\eqref{eq:polarization}, no longer gives the product $AB$, but only the average of the two orders, $\tfrac12(AB+BA)$.%

\subsubsection{Networks, depth and width}\label{sec:network}
\begin{figure}[tb]
\centering
\resizebox{\columnwidth}{!}{%
\begin{tikzpicture}[font=\small,>={Stealth[length=2mm]},
  inp/.style={circle,draw,minimum size=8mm,inner sep=0pt},
  nd/.style={circle,draw,thick,minimum size=7mm,inner sep=0pt},
  e/.style={->,thick,gray!70!black},
  ed/.style={thick,gray!70!black,dashed}]
\node[inp] (a1) at (0,2.6) {$A_1$};
\node[inp] (a2) at (0,1.6) {$A_2$};
\node at (0,0.85) {$\vdots$};
\node[inp] (am) at (0,0) {$A_m$};
\foreach \c/\x in {p/2.8,q/5.4,r/8.8}{
  \node[nd] (\c1) at (\x,2.6) {$+$};
  \node[nd] (\c2) at (\x,1.6) {$+$};
  \node at (\x,0.85) {$\vdots$};
  \node[nd] (\c3) at (\x,0) {$+$};}
\node[nd,minimum size=9mm] (o) at (11.4,1.3) {$+$};
\node (out) at (12.9,1.3) {output};
\foreach \i in {a1,a2,am}{\foreach \j in {p1,p2,p3}{\draw[e] (\i)--(\j);}}
\foreach \i in {p1,p2,p3}{\foreach \j in {q1,q2,q3}{\draw[e] (\i)--(\j);}}
\foreach \i in {q1,q2,q3}{\draw[ed] (\i)--++(0.75,0);}
\foreach \j in {r1,r2,r3}{\draw[e,dashed] ([xshift=-1.1cm]\j.center)--(\j);}
\node at (7.1,1.3) {$\cdots$};
\foreach \i in {r1,r2,r3}{\draw[e] (\i)--(o);}
\draw[->,thick] (o)--(out);
\node[font=\footnotesize,align=center] at (0,-0.85) {inputs};
\node[font=\footnotesize,align=center] at (2.8,-0.85) {level $0$\\(inner sums)};
\node[font=\footnotesize,align=center] at (5.4,-0.85) {level $1$};
\node[font=\footnotesize,align=center] at (8.8,-0.85) {level $h-1$};
\node[font=\footnotesize,align=center] at (11.4,-0.85) {level $h$\\(output)};
\node[font=\footnotesize,text=gray!70!black] at (1.4,3.25) {inner edges};
\node[font=\footnotesize,text=gray!70!black] at (4.1,3.25) {layer $1$};
\node[font=\footnotesize,text=gray!70!black] at (7.1,3.25) {layers $2$ to $h-1$};
\node[font=\footnotesize,text=gray!70!black] at (10.1,3.25) {layer $h$};
\draw[decorate,decoration={brace,amplitude=4pt}] (3.2,3.6)--(11.0,3.6) node[midway,above=4pt,font=\footnotesize]{depth $h$, the layers after the inner sums};
\draw[decorate,decoration={brace,amplitude=4pt,mirror}] (2.2,-1.55)--(9.4,-1.55) node[midway,below=4pt,font=\footnotesize]{at most $w$ nodes in each level below the output, width $w$};
\end{tikzpicture}}
\caption{A network of depth $h$ and width $w$ on $m$ operator inputs. Every arrow is an edge, a real polynomial applied through the eigenvalues of what it carries, and every circle is a node, which adds what arrives together with a real constant. Each column of nodes is one level, of which only the first two nodes and the last are drawn. The edges from the inputs form the inner sums, and each later round of edges is one layer.}
\label{fig:levels}
\end{figure}
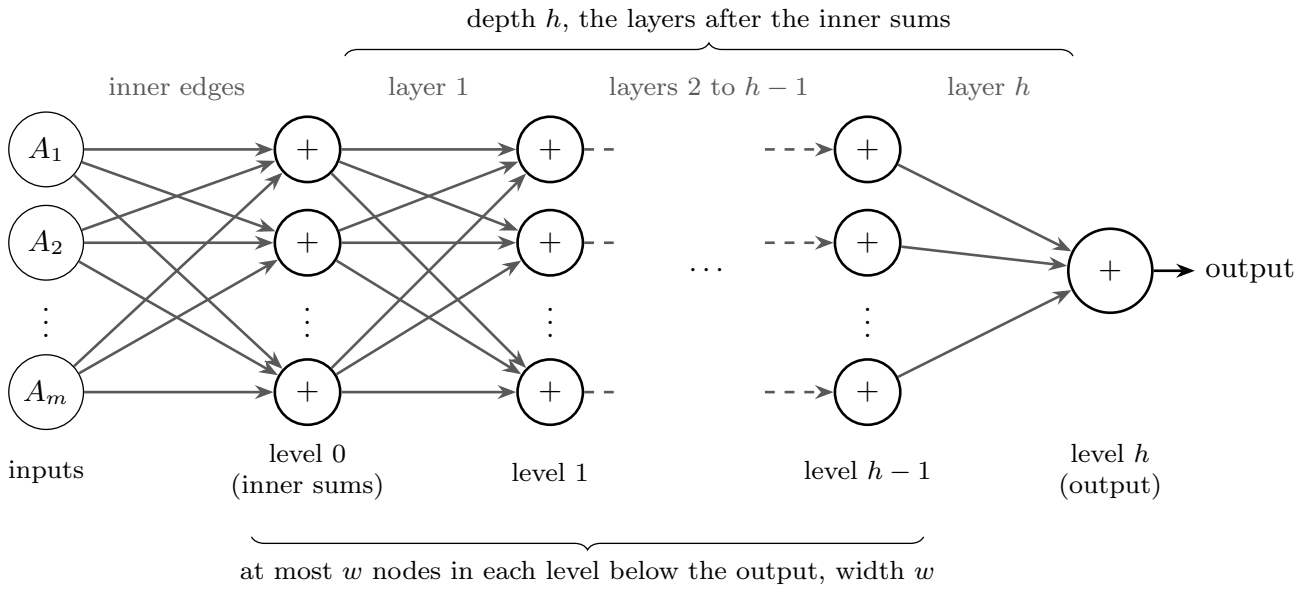

We now define a network on operators, together with its depth and its width, the two quantities in which the results of this section are stated. A \emph{network} on the inputs $A_1,\dots,A_m$ is organized in levels of nodes (Fig.~\ref{fig:levels}). The nodes of level~$0$, the \emph{inner sums}, each receive one edge from each input and have the form $c+\sum_{p=1}^m\varphi_p(A_p)$ with a real constant $c$. A node of level $\ell\ge1$ receives one edge from each node of level $\ell-1$ and adds them together with a real constant. The last level holds a single node, the \emph{output}. Edges may be any real polynomials, including constants and zero. The first round of edges, which acts on the inputs and forms the inner sums, does not count as a layer. Every later round of edges acts on nodes, and we call each of these rounds a \emph{layer}. The network has \emph{depth} $h$ if it has $h$ layers, that is, if its output lies in level $h$, and its \emph{width} is the largest number of nodes in any of the levels $0$ to $h-1$, so the output node does not count. Here we take real weights because they keep every node Hermitian, so that the next edge can act on its eigenvalues. With complex weights, a node such as $A+iB$ is no longer Hermitian, and the edge $(A+iB)^\dagger(A+iB)=A^2+B^2+i[A,B]$ already contains a commutator, which makes a different architecture. We also take inputs without special relations, since if the span of the inputs is closed under $i[\cdot,\cdot]$, as for $J_x$, $J_y$ and $J_z$, one layer already reaches every Hermitian polynomial in the inputs.%

In this count, the classical form of Fig.~\ref{fig:kan} has depth one, and a single inner sum has depth zero. The KAN literature~\cite{liu2025kan} and the usual convention for neural networks~\cite{eldan2016power} count one more layer, so that depth $h$ here means $h+1$ layers there.

\subsection{The reachable set}\label{sec:ceiling}
Before we can say what plain KA networks reach, we need two tools, the spaces of all outputs of a given depth and the language of words.

\subsubsection{Outputs of a given depth}\label{sec:Wh}
To describe all outputs of a given depth, regardless of width, we collect them into the linear spaces
\begin{equation}\label{eq:Wh}
\begin{aligned}
W_0&=\mathrm{span}\{I,\,A_p^k:\ 1\le p\le m,\ k\ge1\},\\
W_h&=\mathrm{span}\{\mathcal N^k:\ \mathcal N\in W_{h-1},\ k\ge0\}\qquad(h\ge1),
\end{aligned}
\end{equation}
where $I$ is the identity, $\mathcal N^0=I$, and $\mathrm{span}$ means all finite linear combinations with real coefficients. Every edge is a polynomial, a combination of powers of its input, and every node adds such combinations, so the nodes of level $h$ lie in $W_h$. For example, $A+B$ lies in $W_0$, so $(A+B)^2-A^2-B^2=AB+BA$ lies in $W_1$. We treat the elements of $W_h$ as polynomials in the inputs taken as non-commuting symbols, so that $A_1A_2$ and $A_2A_1$ are different products, and results proved in this form carry over to $D\times D$ matrices once $D$ is large enough. The argument above shows that every output of depth $h$ lies in $W_h$, so a target outside $W_h$ is out of reach for every network of depth $h$, whatever its width. We also need the converse, that every element of $W_h$ is the output of some network of depth $h$, so that a target in $W_h$ is known to be reachable. Finally, we need $W_h$ to split into parts with a fixed number of factors of each input, so that a target can be compared with one part at a time. The following lemma shows both the converse and the splitting.%
\begin{lemma}[Outputs of a given depth]\label{lem:Wh}%
The space $W_h$ is exactly the set of outputs of all networks of depth $h$, of any width, and $W_h$ grows with $h$. Each $W_h$ is multigraded, that is, spanned by elements with a fixed number of factors of each input.
\end{lemma}

\subsubsection{Words and the reversal}\label{sec:words}
We now introduce the language in which most results are stated. Every edge is a polynomial, so every output is a linear combination of ordered products of the inputs, with a formula that is the same for every choice of the input matrices, and we study this formula without assuming that the inputs commute. An ordered product of inputs, such as $A_1A_2A_2A_1$, is a \emph{word}, its number of factors is its \emph{length} $L$, and the empty word stands for $I$. With two inputs, we write them as $A$ and $B$. A polynomial is written as
\begin{equation}\label{eq:words}
f=\sum_w f_w\,w ,
\end{equation}
where $f_w$ is the coefficient of the word $w$, so that $f=2AB-BA$ has $f_{AB}=2$ and $f_{BA}=-1$. Two words are equal only if they have the same factors in the same order. On matrices, a polynomial can vanish without being zero as a formula, as $AB-BA$ does on $1\times1$ matrices, but only when its degree is at least $2D$~\cite{amitsur1950,rowen1980polynomial,drensky2000free}.

We also need one operation on words, reading them backwards, because every output of a plain KA network is unchanged by it. The \emph{reversal} of a word, $\mathrm{rev}(w)$, reads it backwards, so $\mathrm{rev}(A_1A_2A_3)=A_3A_2A_1$, and a polynomial is \emph{reversal-symmetric} if $f_{\mathrm{rev}(w)}=f_w$ for every word, as $AB+BA$ is and $AB-BA$ is not. For Hermitian inputs, reversal is what the conjugate transpose does to a word, $w(A)^\dagger=\mathrm{rev}(w)(A)$, where $w(A)$ is the matrix obtained by putting the inputs $A=(A_1,\dots,A_m)$ into $w$.

\subsubsection{The reachable set}\label{sec:reachset}
We first show that every output of a plain KA network has a symmetry that rules out commutators, and then we find the set of all outputs. Each input is a word with a single factor, so it is reversal-symmetric. Every edge applies a polynomial and every node adds, and sums and powers of reversal-symmetric polynomials are again reversal-symmetric. Every output of a plain KA network is therefore reversal-symmetric, and since its coefficients are real, it also commutes with complex conjugation of the inputs. The commutator $i[A,B]$ changes sign when its words are read backwards, so it can never be an output.%

\begin{figure}[tb]
\centering
\includegraphics[width=\columnwidth]{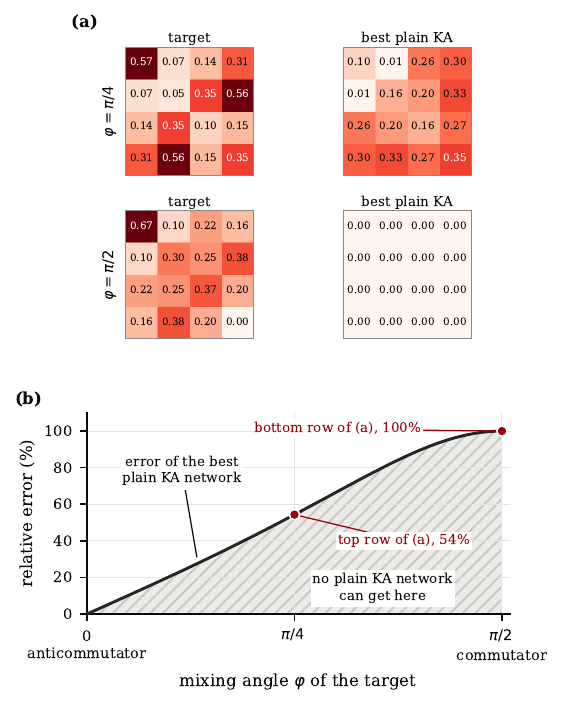}
\caption{No plain KA network makes the commutator part of the target. The data are $300$ pairs of random Hermitian $4\times4$ contractions together with their $300$ complex conjugates. (a) One pair at $\varphi=\pi/4$ (top) and at $\varphi=\pi/2$ (bottom), with the maps of the target and of the best plain KA output $\cos\varphi\,[(A+B)^2-A^2-B^2]$, one colour scale per row. The best output misses exactly $\sin\varphi\,i[A,B]$. (b) The error of the best plain KA network against $\varphi$. The line is the relative size of the commutator part of the target, $\big(\sin^2\!\varphi\,S_c/(\cos^2\!\varphi\,S_a+\sin^2\!\varphi\,S_c)\big)^{1/2}$, where $S_a$ and $S_c$ are the summed squared Frobenius norms of $\{A,B\}$ and $i[A,B]$ over the data, two parts that are orthogonal, $\Tr(\{A,B\}\,i[A,B])=0$. Conjugating the inputs conjugates the output of a plain KA network but flips the sign of the commutator part, so no plain KA network gets below the line, and the depth-one network, built and not trained, lies on it to within $3\times10^{-16}$. The red dots are the two rows of (a).}
\label{fig:limcomm}
\end{figure}

To see how far this keeps plain KA from a target, we take a family of targets that moves continuously from one that plain KA makes to one that it cannot make at all. The family is set by a mixing angle $\varphi$ between $0$ and $\pi/2$,
\begin{equation}\label{eq:Tphi}
T_\varphi=\cos\varphi\,\{A,B\}+\sin\varphi\,i[A,B],
\end{equation}
where $\{A,B\}=AB+BA$ is the anticommutator and $[A,B]=AB-BA$ is the commutator. The target is $\{A,B\}$ at $\varphi=0$ and $i[A,B]$ at $\varphi=\pi/2$, so $\varphi$ sets how much of it lies outside the reachable set. For each $\varphi$, we ask for the floor on the error, the smallest error that any plain KA network can reach. A network of depth one makes the anticommutator part, since $(A+B)^2-A^2-B^2=AB+BA$, but no plain KA network makes the commutator part. To find the floor, we compare the output $Y(A,B)$ of a network on a pair of inputs with its output on the complex conjugate pair. Conjugating the inputs conjugates every output, $Y(A^*,B^*)=Y(A,B)^*$, but it also flips the sign of the commutator part of the target, $T_\varphi(A^*,B^*)=T_{-\varphi}(A,B)^*$. Conjugating two matrices does not change the distance between them, so the error on the pair $(A^*,B^*)$ equals the distance from $Y(A,B)$ to $T_{-\varphi}(A,B)$. The one matrix $Y(A,B)$ therefore has to be close to both $T_\varphi(A,B)$ and $T_{-\varphi}(A,B)$, and the best it can do is their average, the anticommutator part $\cos\varphi\,\{A,B\}$. On data that contain every pair of inputs together with its complex conjugate, the error of every plain KA network is therefore at least the relative size of the commutator part, which is $100\%$ for the commutator alone (Fig.~\ref{fig:limcomm}).%

Figure~\ref{fig:limcomm} and several later figures show matrices for visual comparison, and we draw all these matrices in the same way. We draw a $D\times D$ matrix $M$ as its \emph{map}, a grid of $D\times D$ cells in which the cell in row $i$ and column $j$ is shaded by the size $|M_{ij}|$ of that entry, lighter for small and darker for large sizes, sometimes with the value printed in the cell. A model that makes its target well therefore has the same map as the target. The shading shows sizes and not phases, so the map of a Hermitian matrix, with $M_{ji}=M_{ij}^*$, is symmetric about the diagonal.

\begin{figure}[tb]
\centering
\resizebox{\columnwidth}{!}{%
\begin{tikzpicture}[font=\small,>={Stealth[length=2mm]},
  bx/.style={draw,rounded corners=2pt,minimum height=7mm,inner sep=4pt},
  e/.style={->,thick,gray!70!black}]
\node[bx] (x) at (0,1.2) {$X$};
\node[bx] (y) at (0,-0.2) {$Y$};
\node[bx] (s) at (2.6,1.2) {$X+Y$};
\node[bx] (sq) at (5.4,1.2) {$(X+Y)^2$};
\node[bx] (x2) at (5.4,0.3) {$X^2$};
\node[bx] (y2) at (5.4,-0.6) {$Y^2$};
\node[bx,draw=BrickRed,thick] (o) at (9.2,0.3) {$XY+YX$};
\draw[e] (x)--(s); \draw[e] (y)--(s);
\draw[e] (s)--node[above,font=\footnotesize]{square}(sq);
\draw[e] (x)--node[below,font=\footnotesize,pos=0.82]{square}(x2);
\draw[e] (y)--node[below,font=\footnotesize,pos=0.7]{square}(y2);
\draw[e] (sq)--node[above,font=\footnotesize,sloped]{$+1$}(o);
\draw[e] (x2)--node[above,font=\footnotesize]{$-1$}(o);
\draw[e] (y2)--node[below,font=\footnotesize,sloped]{$-1$}(o);
\node[font=\footnotesize,text=BrickRed,align=center] at (9.2,-0.8) {symmetric product only,\\ $XY$ alone is out of reach};
\end{tikzpicture}}
\caption{The squaring trick. Sums and squares give the symmetric product $XY+YX$ of two outputs $X$ and $Y$, but never $XY$ alone. Each squaring uses its argument twice.}
\label{fig:squaring}
\end{figure}
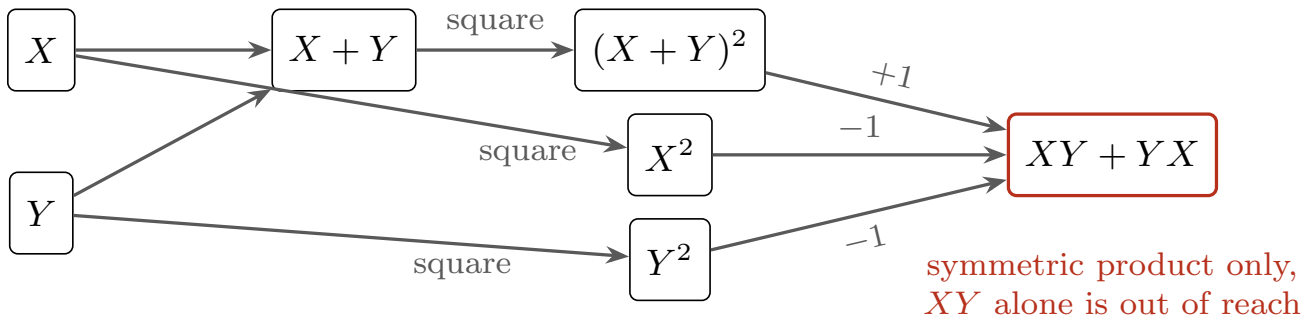

We now look for the set of all outputs, of any depth, which we call the \emph{reachable set}. A network multiplies two things that it has already built through the squaring trick, which holds for any two operators $X$ and $Y$,
\begin{equation}\label{eq:jordan}
(X+Y)^2-X^2-Y^2=XY+YX=2\,X\circ Y .
\end{equation}
The left side uses only sums and squares, so a network forms the symmetric, or Jordan, product $X\circ Y$ of any two of its outputs at the price of one extra layer (Fig.~\ref{fig:squaring}). For operators, this gives both orders together and never $XY$ on its own.

The squaring trick therefore reaches the whole \emph{Jordan algebra}~\cite{jordan1934,jacobson1968} generated by the inputs, that is, everything that can be built from $I$ and the inputs with real linear combinations and the product $\circ$. The network never leaves this algebra, since every edge raises a node $\mathcal N$ to powers, and $\mathcal N^k=\mathcal N\circ\mathcal N^{k-1}$.

Since $W_h$ holds exactly the outputs of depth $h$ and grows with $h$ (Lemma~\ref{lem:Wh}), this gives the reachable set of plain KA networks.%
\begin{theorem}[The reachable set]\label{thm:ceiling}
Let $W_\infty=\bigcup_hW_h$ be the set of outputs of plain KA networks of any depth. Then $W_\infty$ is the Jordan algebra generated by $I$ and the inputs. In particular, every output of every plain KA network is reversal-symmetric, and no network outputs a commutator $i[A,B]$.
\end{theorem}

\subsection{Deeper networks: the depth law}\label{sec:depthlaw}
The reachable set describes networks of unlimited depth, so we now ask how many layers a target needs. For the chain of $m$ inputs, we show that exactly $m-1$ layers are needed, however wide the network is, so width cannot replace depth. Throughout, we look only at the multilinear part of a polynomial, the words that use each of the $m$ inputs exactly once, so that every such word is an ordering of the inputs, which we may do since the outputs of each depth are multigraded (Lemma~\ref{lem:Wh}).

The \emph{chain} on $A_1,\dots,A_m$ starts from $A_1$ and $A_2$ and adds the other inputs in order, as the nested anticommutator
\begin{equation}\label{eq:chain}
\begin{aligned}
C_m&=\{A_m,\{A_{m-1},\dots\{A_3,\{A_2,A_1\}\}\dots\}\}\\
&=2^{m-1}\,(\cdots((A_1\circ A_2)\circ A_3)\cdots)\circ A_m ,
\end{aligned}
\end{equation}
with $\{X,Y\}=XY+YX$, or equivalently $C_1=A_1$ and $C_k=C_{k-1}A_k+A_kC_{k-1}$. For three inputs, $C_3=A_3A_2A_1+A_3A_1A_2+A_2A_1A_3+A_1A_2A_3$, the four words that keep $A_1$ and $A_2$ next to each other and put $A_3$ at either end, while $A_1A_3A_2$ and $A_2A_3A_1$ do not appear. We use this normalization, without factors of $\tfrac12$, throughout.

\begin{theorem}[Depth law]\label{thm:depthlaw}%
Let $m\ge2$ non-commuting inputs be given. No network of depth at most $m-2$, of any width, outputs the chain $C_m$. A network of depth $m-1$ and width $m$ outputs $C_m$ exactly, and at unlimited width, depth $m-1$ reaches the entire multilinear part of the reachable set.
\end{theorem}

The proof describes what a network of depth $h$ builds in the language of grouping trees, which record the inputs that a word keeps next to each other, and then finds a sign test, a signed sum of the coefficients of the words, taken separately for each first factor, that vanishes for every shallower network but not for the chain (Appendix~\ref{sec:trees}). The appendix also gives the general form of the depth law, for every polynomial that does not pass this test.

\begin{figure}[tb]
\centering
\includegraphics[width=\columnwidth]{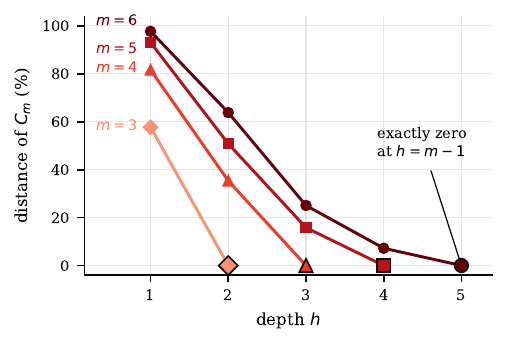}
\caption{The relative distance of the chain $C_m$ from the outputs of depth $h$, in the coefficients of its words, for $m=3$ (lightest red) to $m=6$ (darkest red). The outputs of each depth are multigraded, so this is its distance from every network of depth $h$, whatever its width. At depth $m-1$ the distance is zero to within $2\times10^{-15}$ (outlined markers).}
\label{fig:limdepth}
\end{figure}

The depth law, Theorem~\ref{thm:depthlaw}, is a statement about polynomials, and we now check how it carries over to matrices and to measured outputs. The depth law holds for Hermitian $D\times D$ inputs as soon as $2D>m$, that is, $D\ge\lfloor m/2\rfloor+1$, and exact formal ranks confirm it for $m=3$ to $6$ (Table~\ref{tab:depthlaw} in Appendix~\ref{sec:trees}). In the coefficients of its words, the chain stays $58\%$, $35\%$, $16\%$ and $7\%$ away from every network of depth $m-2$ for $m=3$ to $6$ (Fig.~\ref{fig:limdepth}). The law concerns the output operator. If only its trace is measured, words that differ by a cyclic rotation merge, and the trace of the chain can be built with only $\lfloor m/2\rfloor$ layers. A fixed probe $O$ that is not a multiple of the identity, as in most physical readouts, brings back the full depth $m-1$ for $\Tr(OC_m)$ once $D\ge\lceil m/2\rceil+1$.

Finally, we place the depth law among known results and compare it with the case of numbers. The depth law is a depth separation, a function that shallow networks cannot represent at any width but deeper ones can, as for neural networks~\cite{telgarsky2016benefits,eldan2016power}, but driven by non-commutativity rather than by oscillation, and it sits next to lower bounds for non-commutative arithmetic circuits~\cite{nisan1991lower,hrubes2011noncommutative}. For numbers, every ordering of a product is the same, so the chain collapses to $2^{m-1}x_1x_2\cdots x_m$, which one layer builds by polarization, whereas for operators the same target needs $m-1$ layers. The law still holds when the inputs are density matrices, at the price of one more dimension, $D\ge\lfloor m/2\rfloor+2$. Even two inputs need more and more depth as the length grows. Two layers reach every reversal-symmetric polynomial in $A$ and $B$ up to length $12$ but fall two dimensions short of them at length $13$, and no fixed depth suffices for every length.

\subsection{Summary}\label{sec:limitsummary}
In this section, we have mapped out what plain KA networks with real weights can and cannot do when their inputs are operators. Every output lies in the Jordan algebra of the inputs, so no depth ever reaches a commutator such as $i[A,B]$, and the chain of $m$ inputs needs exactly $m-1$ layers at any width. A single layer sees only the run profile of a word, which makes it blind to the order of the runs (Appendix~\ref{sec:onelayer}). All of these limits trace back to one feature of the network, the node, which adds its terms and so forgets their order. We next carry the network onto a quantum circuit, where its depth also becomes a cost, and then keep the edges and replace the node with a register that applies the edge outputs in a fixed order.

\section{From plain KA networks to quantum circuits}\label{sec:cost}
So far, we have treated KA networks on operators as formulas. The inputs of a KA network on quantum data, however, are themselves quantum, for instance density matrices or Hamiltonians given by circuits, so the network has to run on a quantum circuit, and from here on we treat every network of this paper, plain KA as well as RegKAN, as a quantum circuit. In this section, we show how a plain KA network, with its edges and sums, becomes a circuit, part by part, and what its depth costs there. The cost is measured in queries and in subnormalization. We first describe how the network accesses its inputs, then build its edges and assemble a whole network.

\subsection{How a plain KA network accesses its inputs}\label{sec:access}
We first establish how a quantum circuit can take an operator as its input. An edge acts on an input $A$ through its eigenvalues. On a circuit, however, $A$ itself poses a problem. A quantum circuit can only apply unitary operations, which preserve the norm of every state, whereas a Hermitian contraction $A$ in general reduces it, so $A$ cannot be applied as a gate. The standard remedy is to place $A$ inside a larger unitary, a block encoding~\cite{low2019qubitization,gilyen2019qsvt,martyn2021grand}, which acts on the data, the qubits on which $A$ acts, and on extra qubits called ancilla qubits, or ancillas.

\begin{definition}[Block encoding]\label{def:blockencoding}%
A unitary $U_A$ acting on $n_a$ ancilla qubits and the data is a \emph{block encoding} of $A$ if
\[
(\langle0^{n_a}|\otimes I)\,U_A\,(|0^{n_a}\rangle\otimes I)=A ,
\]
that is, $A$ appears as the top-left block of $U_A$.
\end{definition}

For quantum data, block encodings come from standard constructions, for a density matrix from a circuit that prepares a purification of it, and for a Hamiltonian given as a sum of Pauli terms from a linear combination of unitaries~\cite{gilyen2019qsvt,low2019qubitization}. Since a block of a unitary has norm at most one, every input has to be a contraction, and an operator $F$ with $\|F\|>1$ is block-encoded as $F/\alpha$ with $\alpha\ge\|F\|$, the \emph{subnormalization}. Reading out an expectation value of $F$ to precision $\varepsilon$ then takes about $\alpha^2/\varepsilon^2$ repetitions. When every input is the identity, for example, the chain $C_3$ equals $4I$, so any block encoding of it needs $\alpha\ge4$.

To compare models, we also need to count how often a circuit uses its inputs. One use of $U_A$, of its inverse $U_A^\dagger$, or of a version controlled by another qubit counts as one \emph{query}, the standard cost measure for such algorithms~\cite{gilyen2019qsvt}, and throughout the paper we compare models at equal numbers of queries. Queries come in two kinds. An \emph{uncontrolled} query always applies $U_A$, while a \emph{controlled} query applies it only when a control qubit is in one of its two states and does nothing when it is in the other, so a circuit can skip this use of the input. A controlled query cannot in general be built from uncontrolled ones~\cite{araujo2014control,gavorova2020control}. The reason is a phase. For any angle $\chi$, the unitaries $U_A$ and $e^{i\chi}U_A$ differ only by a global phase, so no circuit of uncontrolled queries can tell them apart. Their controlled versions do differ, since there the phase multiplies only the part of the state on which $U_A$ acts, and such a relative phase can be measured. Both kinds count as one query here, but the difference between them matters for targets that depend on order.%

We now choose one concrete block encoding of an input, from which we build the edges. It is
\begin{equation}\label{eq:WA}
W(A)=\begin{pmatrix}A&iS_A\\ iS_A&A\end{pmatrix},\qquad S_A=\sqrt{I-A^2},
\end{equation}
where each entry is a $D\times D$ block. It acts on one more qubit than $A$, its ancilla, whose states $|0\rangle$ and $|1\rangle$ label the rows and the columns of blocks~\cite{martyn2021grand}. For the ancilla in $|0\rangle$ and a normalized data state $|\psi\rangle$,
\begin{equation}\label{eq:WAaction}
W(A)\,|0\rangle|\psi\rangle=|0\rangle\,A|\psi\rangle+|1\rangle\,iS_A|\psi\rangle ,
\end{equation}
and the second part carries exactly the squared norm $1-\|A|\psi\rangle\|^2$ that $A$ removes. Measuring the ancilla and finding $0$, which happens with probability $p(0)=\|A|\psi\rangle\|^2$, leaves the data in the state
\begin{equation}\label{eq:psizero}
|\psi_0\rangle=\frac{(\langle 0|\otimes I)\,W(A)\,|0\rangle|\psi\rangle}{\sqrt{p(0)}}=\frac{A|\psi\rangle}{\|A|\psi\rangle\|},
\end{equation}
so one use of $W(A)$ followed by a measurement applies $A$~\cite{low2019qubitization}.

\subsection{Edges: a function of one operator on a circuit}\label{sec:edges-circuit}
Since an edge has to apply a polynomial of its input, we build it from a sequence of uses of $W(A)$ with trained rotations in between, as in quantum signal processing (QSP)~\cite{low2017qsp,gilyen2019qsvt}. In QSP, the edge applies a polynomial $P(\lambda)$ of the eigenvalue $\lambda$ that contains only even or only odd powers~\cite{low2017qsp,gilyen2019qsvt,martyn2021grand}, while the edges that we need, such as a time evolution $e^{-iAt}$, whose value on an eigenvalue $\lambda$ is $\cos(\lambda t)-i\sin(\lambda t)$, have both. QSP then builds the even and the odd part with two separate sequences, which applies only half of the function, a subnormalization of $2$ that compounds along every path of the network~\cite{martyn2021grand}. In this work, we therefore use generalized QSP (GQSP)~\cite{motlagh2024gqsp}, which reaches both parities with a single sequence.

We now build the edge. GQSP adds a control qubit $c$ to the ancilla of $W(A)$ and replaces each use of $W(A)$ by the controlled use
\begin{equation}\label{eq:control}
C=|0\rangle\langle0|_c\otimes W(A)+|1\rangle\langle1|_c\otimes I ,
\end{equation}
which does nothing when $c$ is in $|1\rangle$. Trained rotations act on $c$ between the uses, and the edge is
\begin{equation}\label{eq:gqspV}
V=(R_K\otimes I)\,C\,(R_{K-1}\otimes I)\cdots C\,(R_0\otimes I),
\end{equation}
where each $R_k$ is a general rotation of $c$, set by three trained angles, so that the edge has $3(K+1)$ angles and $K$ queries. Since a use can now also do nothing, every power of $W(A)$ appears, and
\begin{equation}\label{eq:gqspP}
(\langle0|_c\otimes I)\,V\,(|0\rangle_c\otimes I)=P(W(A))=\sum_{j=0}^Kc_j\,W(A)^j
\end{equation}
for any polynomial $P$ with $|P(z)|\le1$ on the unit circle~\cite{motlagh2024gqsp}. On an eigenvector of $A$ with eigenvalue $\lambda=\cos\theta$, $W(A)$ acts on its ancilla alone and has the two eigenvalues $e^{\pm i\theta}$, and with its ancilla in $|0\rangle$ the edge averages them,
\begin{equation}\label{eq:gqspcheb}
\tfrac12\big[P(e^{i\theta})+P(e^{-i\theta})\big]=\sum_{j=0}^Kc_j\cos(j\theta)=\sum_{j=0}^Kc_j\,T_j(\lambda),
\end{equation}
where $T_j$ are the Chebyshev polynomials of the first kind, $T_j(\cos\theta)=\cos(j\theta)$. This is a polynomial of degree $K$ with powers of both parities, and with real $c_j$ it is a polynomial edge of a plain KA network. Equations~\eqref{eq:gqspP} and~\eqref{eq:gqspcheb} thus remove the parity condition, since a single sequence now gives both even and odd powers. The bound $|P|\le1$, however, now holds on the unit circle, where $|P|$ can be larger than the edge itself, so a real edge built with $K$ queries can still need a rescaling, which the inverse uses that we add next remove at the price of twice the queries.

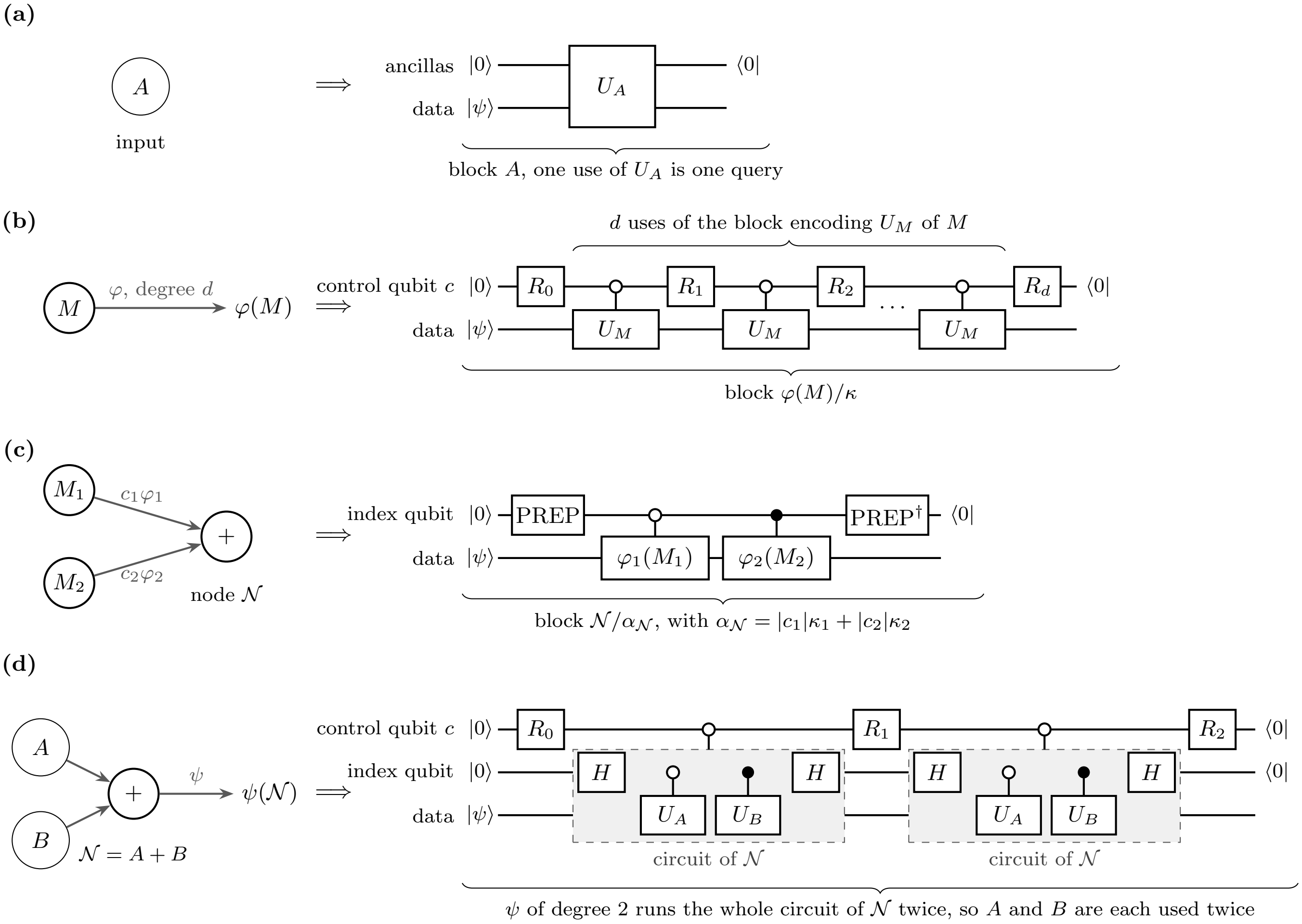
\begin{figure*}[tb]%

\centering
\resizebox{\textwidth}{!}{%
\begin{tikzpicture}[font=\small,>={Stealth[length=2mm]},
  inp/.style={circle,draw,minimum size=8mm,inner sep=0pt},
  nd/.style={circle,draw,thick,minimum size=7mm,inner sep=0pt},
  e/.style={->,thick,gray!70!black},
  g/.style={draw,thick,fill=white,minimum height=5.5mm,minimum width=6.5mm,inner sep=1.5pt}]
\begin{scope}
\node[font=\bfseries] at (-0.3,1.3) {(a)};
\node[inp] at (1.4,0.3) {$A$};
\node[font=\footnotesize] at (1.4,-0.5) {input};
\node at (4.1,0.3) {$\Longrightarrow$};
\foreach \y/\t/\k in {0.6/ancillas/{|0\rangle},0/data/{|\psi\rangle}}{
  \draw[thick] (6.4,\y)--(9.6,\y);
  \node[anchor=east,font=\footnotesize] at (5.9,\y) {\t};
  \node[font=\footnotesize] at (6.16,\y) {$\k$};}
\draw[thick,fill=white] (7.4,-0.27) rectangle (8.6,0.87); \node at (8.0,0.3) {$U_A$};
\node[font=\footnotesize] at (9.9,0.6) {$\langle0|$};
\draw[decorate,decoration={brace,amplitude=4pt,mirror}] (5.9,-0.5)--(10.2,-0.5) node[midway,below=4pt,font=\footnotesize]{block $A$, one use of $U_A$ is one query};
\end{scope}
\begin{scope}[yshift=-3.1cm]
\node[font=\bfseries] at (-0.3,1.5) {(b)};
\node[nd] (M) at (0.4,0.3) {$M$};
\draw[e] (M)--node[above,font=\footnotesize]{$\varphi$, degree $d$}(2.6,0.3);
\node[anchor=west] at (2.6,0.3) {$\varphi(M)$};
\node at (4.1,0.3) {$\Longrightarrow$};
\foreach \y/\t/\k in {0.6/{control qubit $c$}/{|0\rangle},0/data/{|\psi\rangle}}{
  \draw[thick] (6.4,\y)--(14.5,\y);
  \node[anchor=east,font=\footnotesize] at (5.9,\y) {\t};
  \node[font=\footnotesize] at (6.16,\y) {$\k$};}
\foreach \x/\n in {7.0/0,9.1/1,11.2/2,13.95/d}{\node[g] at (\x,0.6) {$R_{\n}$};}
\foreach \x in {8.05,10.15,12.9}{\draw[thick] (\x,0.6)--(\x,0.27); \draw[thick,fill=white] (\x-0.6,-0.27) rectangle (\x+0.6,0.27); \node at (\x,0) {$U_M$}; \draw[thick,fill=white] (\x,0.6) circle (2.4pt);}
\node at (11.95,0.3) {$\cdots$};
\node[font=\footnotesize] at (14.8,0.6) {$\langle0|$};
\draw[decorate,decoration={brace,amplitude=4pt}] (7.45,1.1)--(13.5,1.1) node[midway,above=4pt,font=\footnotesize]{$d$ uses of the block encoding $U_M$ of $M$};
\draw[decorate,decoration={brace,amplitude=4pt,mirror}] (5.9,-0.5)--(15.1,-0.5) node[midway,below=4pt,font=\footnotesize]{block $\varphi(M)/\kappa$};
\end{scope}
\begin{scope}[yshift=-6.3cm]
\node[font=\bfseries] at (-0.3,1.5) {(c)};
\node[nd] (M1) at (0.4,0.95) {$M_1$};
\node[nd] (M2) at (0.4,-0.35) {$M_2$};
\node[nd] (N) at (2.6,0.3) {$+$};
\draw[e] (M1)--node[above,font=\footnotesize,pos=0.45]{$c_1\varphi_1$}(N);
\draw[e] (M2)--node[below,font=\footnotesize,pos=0.45]{$c_2\varphi_2$}(N);
\node[font=\footnotesize] at (2.6,-0.5) {node $\mathcal N$};
\node at (4.1,0.3) {$\Longrightarrow$};
\foreach \y/\t/\k in {0.6/{index qubit}/{|0\rangle},0/data/{|\psi\rangle}}{
  \draw[thick] (6.4,\y)--(12.6,\y);
  \node[anchor=east,font=\footnotesize] at (5.9,\y) {\t};
  \node[font=\footnotesize] at (6.16,\y) {$\k$};}
\node[g] at (7.1,0.6) {PREP};
\draw[thick] (8.6,0.6)--(8.6,0.3); \draw[thick,fill=white] (8.6,0.6) circle (2.4pt);
\draw[thick,fill=white] (7.85,-0.3) rectangle (9.35,0.3); \node at (8.6,0) {$\varphi_1(M_1)$};
\draw[thick] (10.3,0.6)--(10.3,0.3); \fill (10.3,0.6) circle (2.4pt);
\draw[thick,fill=white] (9.55,-0.3) rectangle (11.05,0.3); \node at (10.3,0) {$\varphi_2(M_2)$};
\node[g] at (11.85,0.6) {PREP$^\dagger$};
\node[font=\footnotesize] at (12.9,0.6) {$\langle0|$};
\draw[decorate,decoration={brace,amplitude=4pt,mirror}] (5.9,-0.5)--(13.2,-0.5) node[midway,below=4pt,font=\footnotesize]{block $\mathcal N/\alpha_{\mathcal N}$, with $\alpha_{\mathcal N}=|c_1|\kappa_1+|c_2|\kappa_2$};
\end{scope}
\begin{scope}[yshift=-9.9cm]
\node[font=\bfseries] at (-0.3,2.1) {(d)};
\node[inp] (A) at (0,0.95) {$A$};
\node[inp] (B) at (0,-0.35) {$B$};
\node[nd] (N2) at (1.3,0.3) {$+$};
\draw[e] (A)--(N2); \draw[e] (B)--(N2);
\node[font=\footnotesize] at (1.3,-0.55) {$\mathcal N=A+B$};
\draw[e] (N2)--node[above,font=\footnotesize]{$\psi$}(2.7,0.3);
\node[anchor=west] at (2.7,0.3) {$\psi(\mathcal N)$};
\node at (4.1,0.3) {$\Longrightarrow$};
\foreach \y/\t/\k in {1.2/{control qubit $c$}/{|0\rangle},0.6/{index qubit}/{|0\rangle},0/data/{|\psi\rangle}}{
  \draw[thick] (6.4,\y)--(17.0,\y);
  \node[anchor=east,font=\footnotesize] at (5.9,\y) {\t};
  \node[font=\footnotesize] at (6.16,\y) {$\k$};}
\foreach \x/\n in {7.0/0,11.7/1,16.4/2}{\node[g] at (\x,1.2) {$R_{\n}$};}
\foreach \s in {0,4.7}{
  \begin{scope}[xshift=\s cm]
  \fill[gray!12] (7.45,-0.38) rectangle (11.25,0.92);
  \draw[dashed,gray!70!black] (7.45,-0.38) rectangle (11.25,0.92);
  \draw[thick] (9.35,1.2)--(9.35,0.92); \draw[thick,fill=white] (9.35,1.2) circle (2.4pt);
  \node[g] at (7.85,0.6) {$H$};
  \draw[thick] (8.85,0.6)--(8.85,0.27); \draw[thick,fill=white] (8.85,0.6) circle (2.4pt);
  \draw[thick,fill=white] (8.4,-0.27) rectangle (9.3,0.27); \node at (8.85,0) {$U_A$};
  \draw[thick] (9.9,0.6)--(9.9,0.27); \fill (9.9,0.6) circle (2.4pt);
  \draw[thick,fill=white] (9.45,-0.27) rectangle (10.35,0.27); \node at (9.9,0) {$U_B$};
  \node[g] at (10.85,0.6) {$H$};
  \end{scope}}
\node[font=\footnotesize,text=gray!50!black] at (9.35,-0.6) {circuit of $\mathcal N$};
\node[font=\footnotesize,text=gray!50!black] at (14.05,-0.6) {circuit of $\mathcal N$};
\node[font=\footnotesize] at (17.3,1.2) {$\langle0|$};
\node[font=\footnotesize] at (17.3,0.6) {$\langle0|$};
\draw[decorate,decoration={brace,amplitude=4pt,mirror}] (5.9,-0.95)--(17.6,-0.95) node[midway,below=4pt,font=\footnotesize]{$\psi$ of degree $2$ runs the whole circuit of $\mathcal N$ twice, so $A$ and $B$ are each used twice};
\end{scope}
\end{tikzpicture}}
\caption{How a plain KA network becomes a quantum circuit, part by part. Each row shows one part of a plain KA network on the left and the circuit that builds it on the right, drawn schematically and read from left to right, where $\langle0|$ at the right end of a wire marks that we keep the part of the state in which that qubit ends in $|0\rangle$. (a) An input $A$ becomes a block encoding $U_A$, a unitary on ancillas and the data whose top-left block, with the ancillas in $|0\rangle$, is $A$. One use of $U_A$ is one query. (b) An edge $\varphi$ of degree $d$ that acts on $M$, an input or a node of the level below, becomes a GQSP circuit. It uses the block encoding $U_M$ of $M$ $d$ times, each use controlled by the control qubit $c$ (open dot: it acts when $c$ is in $|0\rangle$), with rotations $R_0,\dots,R_d$ of $c$ in between, and keeping $c$ in $|0\rangle$ gives the block $\varphi(M)/\kappa$, with $\kappa$ the subnormalization of the edge term. (c) A node $\mathcal N=c_1\varphi_1(M_1)+c_2\varphi_2(M_2)$ becomes a linear combination of unitaries. PREP puts the index qubit into $\sqrt{|c_1|\kappa_1/\alpha_{\mathcal N}}\,|0\rangle+\sqrt{|c_2|\kappa_2/\alpha_{\mathcal N}}\,|1\rangle$, the circuit of the first edge acts when the index qubit is in $|0\rangle$ (open dot) and that of the second edge when it is in $|1\rangle$ (filled dot), each with the sign of its weight, and PREP$^\dagger$ undoes the preparation. Keeping the index qubit in $|0\rangle$ gives the block $\mathcal N/\alpha_{\mathcal N}$, with $\alpha_{\mathcal N}=|c_1|\kappa_1+|c_2|\kappa_2$. Each box $\varphi_e(M_e)$ is a circuit of (b), whose control qubit and ancillas are not drawn, and a constant term adds one more term, the identity. (d) Depth. An edge on a node calls the block encoding of that node, so each of its uses runs the whole circuit of the node again. Here the edge $\psi$ of degree $2$ acts on the inner sum $\mathcal N=A+B$, whose circuit (grey, dashed) is the linear combination of (c) with Hadamard gates $H$ as PREP and PREP$^\dagger$ and the block $(A+B)/2$. It runs twice, so $A$ and $B$ are each used twice. The ancillas of $U_A$ and $U_B$ are drawn as part of the data.}
\label{fig:kacircuit}
\end{figure*}

We now address a problem that GQSP alone does not solve. Two of our targets, the time-evolved observable and the second-order response, are built from time evolutions, so their edges have to apply $e^{-iAt}$, a function of size exactly $1$ at every eigenvalue. With its ancilla in $|0\rangle$, the edge built so far applies the average of $P(e^{i\theta})$ and $P(e^{-i\theta})$, two numbers whose size is at most $1$, so for a time evolution these two numbers would have to be equal for every $\theta$, and a polynomial in the nonnegative powers of $z=e^{i\theta}$ achieves this only if it is constant. A polynomial that also has negative powers of $z$ can take the same value at $z$ and at $1/z$, and GQSP adds such powers at no extra cost~\cite{motlagh2024gqsp}. We solve this by replacing $\mu$ of the $K$ uses by controlled uses of the inverse, applied when $c$ is in $|1\rangle$,
\begin{equation}\label{eq:inverse}
C'=|0\rangle\langle0|_c\otimes I+|1\rangle\langle1|_c\otimes W(A)^\dagger=(I\otimes W(A)^\dagger)\,C ,
\end{equation}
so that each inverse use contributes a negative power. Since the factor $I\otimes W(A)^\dagger$ commutes with $C$ and with every rotation, these factors collect at the end, and the edge, which we call $V_\mu$, becomes
\begin{equation}\label{eq:gqspPmu}
(\langle0|_c\otimes I)\,V_\mu\,(|0\rangle_c\otimes I)=W(A)^{-\mu}P(W(A)),
\end{equation}
with the same angles and still $K$ queries. The powers of $e^{i\theta}$ now run from $-\mu$ to $K-\mu$, and with $\mu=\lfloor K/2\rfloor$ they are balanced around zero, as a time evolution needs. With the ancilla in $|0\rangle$, the edge is $\sum_jc_j\,T_{|j-\mu|}(\lambda)$, which can now approximate $e^{-iAt}$. If, in addition, the coefficients of $j$ and $2\mu-j$ are equal, the polynomial on the unit circle equals the edge itself, so a real edge of degree $\mu$ that is bounded by $1$ needs no rescaling, at $K=2\mu$ queries.

Finally, we establish how the preparation of the ancilla decides what the edge is. In our edges, we keep the ancilla until the end of the circuit, without measuring it between two uses of $W(A)$, since the part of the state in which the ancilla flips then comes back and mixes powers of $A$~\cite{martyn2021grand},
\begin{equation}\label{eq:WAsquare}
(\langle 0|\otimes I)\,W(A)^2\,(|0\rangle\otimes I)=A\cdot A+iS_A\cdot iS_A=2A^2-I .
\end{equation}
The ancilla can be prepared in $|0\rangle$ or in $|+\rangle$. With $\Omega_A=A+iS_A$, the unitary that multiplies each eigenvector of $A$ by $e^{i\theta}$, $W(A)$ splits into two branches~\cite{motlagh2024gqsp},
\begin{equation}\label{eq:branches}
W(A)=|+\rangle\langle+|\otimes\Omega_A+|-\rangle\langle-|\otimes\Omega_A^\dagger .
\end{equation}
With the ancilla in $|0\rangle$, both branches run and are averaged. With the ancilla in $|+\rangle$, only the first runs, so the edge applies $\Omega_A^{-\mu}P(\Omega_A)$, which is $e^{-i\mu\theta}P(e^{i\theta})$ on each eigenvector, a complex function of the eigenvalue that is not a polynomial in it. The ancilla returns to $|+\rangle$ with certainty, every such function with $|P|\le1$ on the unit circle is reached, and no rescaling by $2$ appears. Both preparations use the same circuit and the same number of queries. A plain KA network prepares the ancilla in $|0\rangle$, so that each of its edges is a real polynomial, and the edges of RegKAN prepare it in $|+\rangle$. We now assemble a whole plain KA network from these real-polynomial edges and count what it costs.

\subsection{A plain KA network as a circuit}\label{sec:polyedges}
\begin{figure*}[tb]%

\centering
\resizebox{0.6\textwidth}{!}{%
\begin{tikzpicture}[font=\small,>={Stealth[length=2mm]},
  inp/.style={circle,draw,minimum size=8mm,inner sep=0pt},
  nd/.style={circle,draw,thick,minimum size=7mm,inner sep=0pt},
  e/.style={->,thick,gray!70!black}]
\node[font=\bfseries] at (-0.9,2.3) {(a)};
\node[inp] (A) at (0,1.05) {$A$};
\node[inp] (B) at (0,-0.25) {$B$};
\node[nd] (S1) at (2.8,1.7) {$+$}; \node[font=\footnotesize] at (2.8,1.13) {$A+B$};
\node[nd] (S2) at (2.8,0.4) {$+$}; \node[font=\footnotesize] at (2.8,-0.17) {$A$};
\node[nd] (S3) at (2.8,-0.9) {$+$}; \node[font=\footnotesize] at (2.8,-1.47) {$B$};
\draw[e] (A)--(S1); \draw[e] (B)--(S1); \draw[e] (A)--(S2); \draw[e] (B)--(S3);
\node[nd,minimum size=8mm] (Y) at (6.0,0.4) {$+$};
\draw[e] (S1)--node[above,font=\footnotesize,sloped,pos=0.45]{$x^2$}(Y);
\draw[e] (S2)--node[above,font=\footnotesize,pos=0.45]{$-x^2$}(Y);
\draw[e] (S3)--node[below,font=\footnotesize,sloped,pos=0.45]{$-x^2$}(Y);
\draw[->,thick] (Y)--(7.1,0.4);
\node[anchor=west] at (7.1,0.4) {$Y=AB+BA$};
\node[font=\footnotesize] at (0,-2.05) {inputs};
\node[font=\footnotesize] at (2.8,-2.05) {level $0$};
\node[font=\footnotesize] at (6.0,-2.05) {level $1$, output};
\end{tikzpicture}}

\vspace{4mm}
\resizebox{\textwidth}{!}{%
\begin{tikzpicture}[font=\large,
  g/.style={draw,thick,fill=white,minimum height=5.5mm,minimum width=5.5mm,inner sep=1.2pt},
  ctl/.style={circle,draw,thick,fill=white,inner sep=1pt,font=\small}]
\node[font=\bfseries] at (-3.2,2.8) {(b)};
\foreach \y/\t/\k in {2.1/{index, $2$ qubits}/{|00\rangle},1.4/{control qubit $c$}/{|0\rangle},0.7/{index of $A+B$}/{|0\rangle},0/data/{|\psi\rangle}}{
  \draw[thick] (0,\y)--(18.4,\y);
  \node[anchor=east,font=\normalsize] at (-0.6,\y) {\t};
  \node[font=\normalsize] at (-0.3,\y) {$\k$};}
\node[g] at (0.85,2.1) {PREP};
\draw[thick,gray!60!black] (1.55,-0.45) rectangle (9.25,1.75);
\draw[thick] (5.4,2.1)--(5.4,1.75); \node[ctl] at (5.4,2.1) {$0$};
\foreach \x/\n in {1.9/0,5.4/1,8.9/2}{\node[g] at (\x,1.4) {$R_{\n}$};}
\foreach \s in {0,3.5}{
  \begin{scope}[xshift=\s cm]
  \fill[gray!12] (2.15,-0.35) rectangle (5.15,1.02);
  \draw[dashed,gray!70!black] (2.15,-0.35) rectangle (5.15,1.02);
  \draw[thick] (3.65,1.4)--(3.65,1.02); \draw[thick,fill=white] (3.65,1.4) circle (2.4pt);
  \node[g] at (2.55,0.7) {$H$};
  \draw[thick] (3.3,0.7)--(3.3,0.27); \draw[thick,fill=white] (3.3,0.7) circle (2.4pt);
  \draw[thick,fill=white] (2.98,-0.27) rectangle (3.62,0.27); \node at (3.3,0) {$U_A$};
  \draw[thick] (4.05,0.7)--(4.05,0.27); \fill (4.05,0.7) circle (2.4pt);
  \draw[thick,fill=white] (3.73,-0.27) rectangle (4.37,0.27); \node at (4.05,0) {$U_B$};
  \node[g] at (4.75,0.7) {$H$};
  \end{scope}}
\draw[thick,gray!60!black] (9.6,-0.45) rectangle (12.9,1.75);
\draw[thick] (11.25,2.1)--(11.25,1.75); \node[ctl] at (11.25,2.1) {$1$};
\foreach \x/\n in {9.95/0,11.25/1,12.55/2}{\node[g] at (\x,1.4) {$R_{\n}$};}
\foreach \x in {10.6,11.9}{\draw[thick] (\x,1.4)--(\x,0.27); \draw[thick,fill=white] (\x-0.32,-0.27) rectangle (\x+0.32,0.27); \node at (\x,0) {$U_A$}; \draw[thick,fill=white] (\x,1.4) circle (2.4pt);}
\draw[thick,gray!60!black] (13.25,-0.45) rectangle (16.55,1.75);
\draw[thick] (14.9,2.1)--(14.9,1.75); \node[ctl] at (14.9,2.1) {$2$};
\foreach \x/\n in {13.6/0,14.9/1,16.2/2}{\node[g] at (\x,1.4) {$R_{\n}$};}
\foreach \x in {14.25,15.55}{\draw[thick] (\x,1.4)--(\x,0.27); \draw[thick,fill=white] (\x-0.32,-0.27) rectangle (\x+0.32,0.27); \node at (\x,0) {$U_B$}; \draw[thick,fill=white] (\x,1.4) circle (2.4pt);}
\node[g] at (17.45,2.1) {PREP$^\dagger$};
\foreach \y/\b in {2.1/{\langle00|},1.4/{\langle0|},0.7/{\langle0|}}{\node[font=\normalsize] at (18.85,\y) {$\b$};}
\node[font=\normalsize,align=center] at (5.4,-1.15) {$x^2$ of $A+B$\\ uses $A$ twice and $B$ twice};
\node[font=\normalsize,align=center] at (11.25,-1.15) {$-x^2$ of $A$\\ uses $A$ twice};
\node[font=\normalsize,align=center] at (14.9,-1.15) {$-x^2$ of $B$\\ uses $B$ twice};
\draw[decorate,decoration={brace,amplitude=5pt,mirror}] (-0.6,-1.95)--(19.2,-1.95) node[midway,below=5pt,font=\normalsize]{block $Y/6$, with $A$ used $4$ times and $B$ used $4$ times};
\end{tikzpicture}}
\caption{One plain KA network as a circuit. The network of depth one of Fig.~\ref{fig:squaring}, $Y=(A+B)^2-A^2-B^2=AB+BA$, built with the rules of Fig.~\ref{fig:kacircuit}. (a) The network. Its level $0$ has three inner sums, $A+B$, $A$ and $B$, whose edges are the identity, with the zero edges not drawn, and its output adds $x^2$ of $A+B$ to $-x^2$ of $A$ and $-x^2$ of $B$. (b) Its circuit. PREP puts the two index qubits into $\sqrt{4/6}\,|00\rangle+\sqrt{1/6}\,|01\rangle+\sqrt{1/6}\,|10\rangle$, the three boxes act when the index holds $0$, $1$ and $2$ (numbers in circles), the two minus signs are phases $-1$ inside the second and third boxes, and PREP$^\dagger$ undoes the preparation. Keeping every ancilla in $|0\rangle$ gives the block $Y/6$, where $6=4+1+1$ adds the subnormalization $4$ of $(A+B)^2$, which is built from the block $(A+B)/2$, and $1$ each for $A^2$ and $B^2$. The first box is Fig.~\ref{fig:kacircuit}(d), the edge $x^2$ on the block $(A+B)/2$, which runs the circuit of $A+B$ (grey, dashed) twice. The second and third boxes apply $x^2$ to $A$ and to $B$ with two uses each. In total, the circuit uses $A$ four times and $B$ four times. The rotations $R_k$ and the ancillas of $U_A$ and $U_B$ are drawn as in Fig.~\ref{fig:kacircuit}.}
\label{fig:kacircuitex}
\end{figure*}
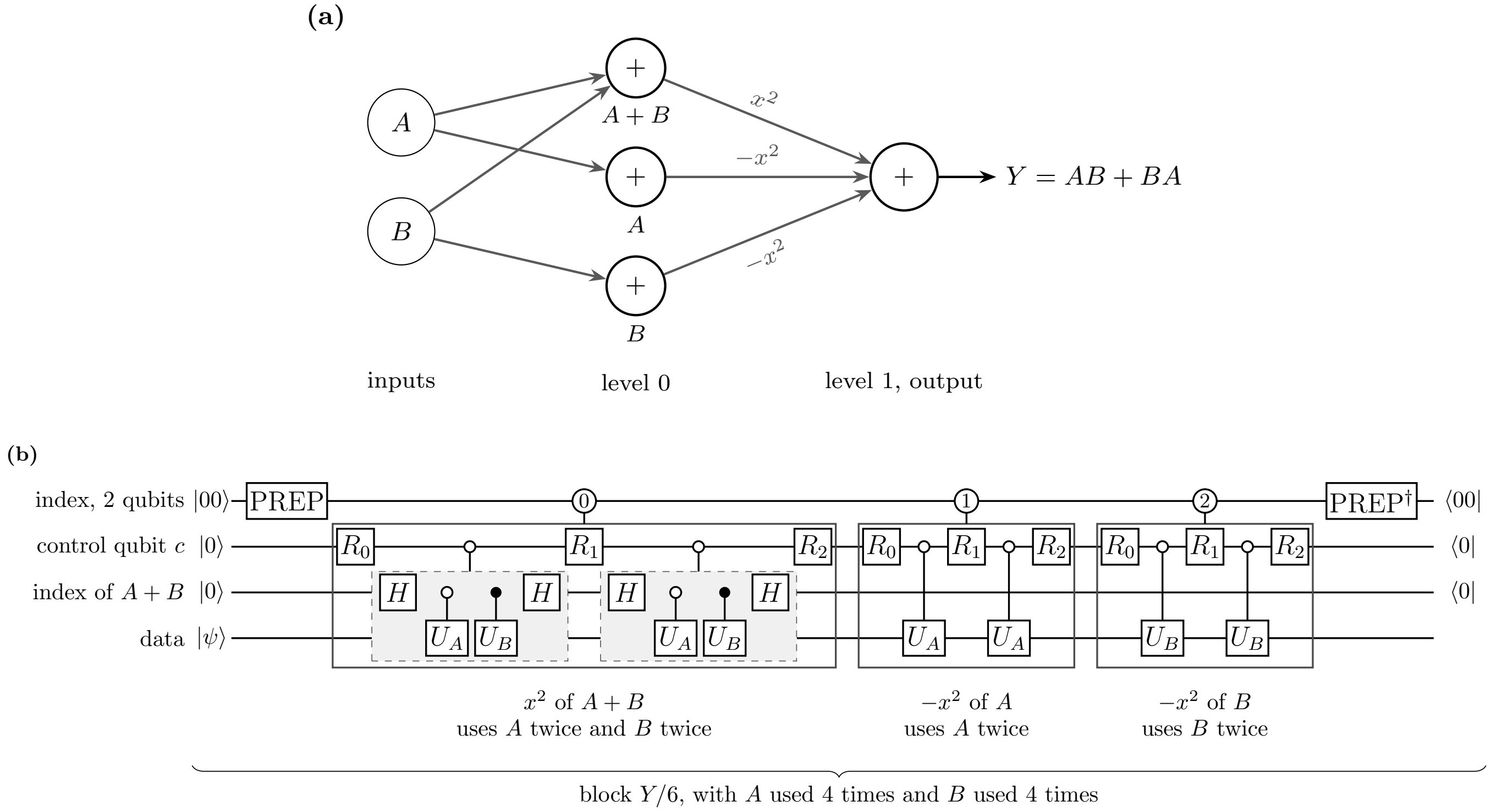

We now assemble a whole plain KA network as a circuit and count what it costs, first in queries and then in subnormalization. We need both counts to compare plain KA networks with RegKAN in Sec.~\ref{sec:results}. Every model of this paper is compared at equal numbers of queries, so we have to know how many queries a plain KA network uses, and the subnormalization $\alpha$ of its output sets how many repetitions it takes to read the output, about $\alpha^2/\varepsilon^2$ for precision $\varepsilon$. Both counts depend on the depth of the network, which some targets need, as Sec.~\ref{sec:depthlaw} showed for the chain with its $m-1$ layers. Figure~\ref{fig:kacircuit} draws the circuit of each part of the network together with both costs, and Fig.~\ref{fig:kacircuitex} assembles these parts into the circuit of the network of depth one, $(A+B)^2-A^2-B^2=AB+BA$, which uses each input four times and has the subnormalization $6$. We first build the circuit of an edge that acts on a node and the circuit of a node, and then count the queries of the whole network and after that its subnormalization.

The edge built so far acts on an input, but in a deeper network edges also act on nodes. An edge $e$ acts on $M_e$, which is an input or a node of the level below, and the circuit reaches $M_e$ only through its block encoding. A node $\mathcal N=c+\sum_ec_e\,\varphi_e(M_e)$ adds the terms of its edges with real weights, and a circuit adds operators with a \emph{linear combination of unitaries} (LCU)~\cite{childs2012lcu,gilyen2019qsvt}. The circuit prepares extra qubits, the index qubits, in a state that carries the weights, a step called PREP, applies each term controlled on the value of the index qubits, and undoes the preparation with PREP$^\dagger$.

For the queries, an edge whose polynomial $\varphi_e$ has only even or only odd powers uses the block encoding of $M_e$ as many times as its degree $d_e$. An edge that mixes even and odd powers uses it $2d_e$ times. The powers of $e^{i\theta}$ then run from $-d_e$ to $d_e$ (Sec.~\ref{sec:edges-circuit}), which takes $d_e$ forward and $d_e$ inverse uses, and in return the edge avoids the subnormalization of $2$ that building its even and its odd part separately would cost. A node runs each of its terms once, so it uses each input as many times as all its edges use it in total. When $M_e$ is a node, each use of its block encoding runs the whole circuit of that node again, so the degrees multiply along each path, and the number of uses of an input is the sum, over all paths from the output down to that input, of the products of the degrees along the path.%

For the subnormalization, the block encoding of $M_e$ holds not $M_e$ itself but $M_e/\alpha_{M_e}$, where $\alpha_{M_e}$ is the subnormalization of $M_e$, equal to $1$ for an input. To apply $\varphi_e(M_e)$, the edge therefore applies the rescaled polynomial $\tilde\varphi_e(y)=\varphi_e(\alpha_{M_e}y)/\kappa_e$ to this block encoding, and $\tilde\varphi_e$ has to be bounded by $1$ on $[-1,1]$, because the circuit is unitary. A factor $\kappa_e$ that achieves this is the largest size of $\varphi_e$ on the range of $M_e$,
\begin{equation}\label{eq:Ke}
\kappa_e=\max_{|x|\le\alpha_{M_e}}|\varphi_e(x)|,
\end{equation}
and this factor is the subnormalization of the edge term $\varphi_e(M_e)$. A node then holds $\mathcal N/\alpha_{\mathcal N}$, with the subnormalization $\alpha_{\mathcal N}=|c|+\sum_e|c_e|\kappa_e$. Along a path, an edge $x^d$ gives $\kappa_e=\alpha_{M_e}^{\,d}$, so the subnormalization is raised to the power $d$ at every such edge.

\subsection{Summary}\label{sec:costsummary}%
In this section, we have carried a plain KA network onto a quantum circuit. Each input enters through a block encoding, each edge is a GQSP sequence that applies a real polynomial to the block encoding of an input or of a node, and each node adds its edge terms with an LCU. On the circuit, both costs grow with depth, since the degrees of the edges multiply along every path in the number of queries, and every edge $x^d$ raises the subnormalization to the power $d$. Together with the depth law, Theorem~\ref{thm:depthlaw}, this growth becomes exponential for the chain. The chain needs $m-1$ layers, so a plain KA network built layer by layer uses $A_1$ and $A_2$ at least $2^{m-1}$ times each, while a circuit that applies the inputs in order uses them $2m-1$ times in total~(Appendix~\ref{sec:queries}). These costs, too, trace back to the node. A node only adds, so the network has to form a product of inputs by squaring. Each squaring takes an extra layer, and this layer runs the whole circuit below it twice. For the chain, the uses of $A_1$ and $A_2$ therefore double with every layer. We next keep the edges and replace the node with a register, which applies the edge outputs in a fixed order, as the circuit that applies the inputs in order does.%

\section{RegKAN}\label{sec:register}
So far, we have found that every limit of plain KA networks comes from the node, which adds the edge outputs with real weights and so forgets their order. In this section, we keep the edges and replace the node with a register, a few qubits that apply the edge outputs one after another in a fixed order and can carry information from one step to the next. We call the resulting network RegKAN. We first build the model, the register itself, the schedule that sets which input each slot reads, how the register unitaries are found, by hand or by training, and the models that we compare it with. Section~\ref{sec:results} then tests it on three targets, each chosen to isolate one part of the architecture.

For each target, we first build a version of RegKAN that is told the words of the target, the ordered products of inputs that it contains. This version shows the best that the architecture can do, and we call it the ceiling. We then train a version that is not told the words, which we call the structure-free model, and compare it, at the same number of queries, with plain KA networks and with two quantum circuits that use the inputs in the same order but have no register. The three targets, and what we find for each, are the following.
\begin{figure*}[tb]%
\centering
\resizebox{0.9\textwidth}{!}{%
\begin{tikzpicture}[font=\small,>={Stealth[length=1.8mm]},
  inp/.style={circle,draw,minimum size=7mm,inner sep=0pt},
  sl/.style={draw,fill=white,minimum width=1.0cm,minimum height=0.55cm,font=\footnotesize,inner sep=1pt}]
\begin{scope}
\node[font=\bfseries] at (-0.6,2.0) {(a)};
\node[inp] (A) at (0,1.45) {$A$};
\node[inp] (B) at (0,-0.05) {$B$};
\node[circle,draw,thick,minimum size=9mm] (S) at (3.4,0.7) {$+$};
\draw[->,thick] (A.east) to[out=0,in=145] node[pos=0.45,above,font=\footnotesize]{$\varphi_A(A)$} (S);
\draw[->,thick] (B.east) to[out=0,in=215] node[pos=0.45,below,font=\footnotesize]{$\varphi_B(B)$} (S);
\draw[->,thick] (S.east)--++(1.0,0) node[right]{$y$};
\node[font=\footnotesize] at (3.4,-0.05) {node};
\end{scope}
\begin{scope}[xshift=6.6cm]
\node[font=\bfseries] at (-0.6,2.0) {(b)};
\node[inp] (A2) at (0,1.45) {$A$};
\node[inp] (B2) at (0,-0.05) {$B$};
\node[draw=BrickRed,fill=BrickRed!7,thick,rounded corners,minimum width=3.9cm,minimum height=1.3cm] (R) at (3.75,0.7) {};
\node[font=\footnotesize,text=BrickRed] at (3.75,1.6) {register};
\node[sl] at (2.55,0.85) {$\varphi_1(A)$};
\node[sl] at (3.75,0.85) {$B$};
\node[sl] at (4.95,0.85) {$\varphi_2(A)$};
\draw[->,BrickRed] (2.1,0.3)--(5.4,0.3);
\node[font=\scriptsize,text=BrickRed,fill=BrickRed!7,inner sep=1pt] at (3.75,0.3) {order};
\draw[->,thick] (A2.east) to[out=0,in=165] node[pos=0.55,above=2pt,font=\footnotesize]{edges} (R.west|-0,0.95);
\draw[->,thick] (B2.east) to[out=0,in=195] node[pos=0.55,below=2pt,font=\footnotesize]{raw} (R.west|-0,0.45);
\draw[->,thick] (R.east)--++(0.6,0) node[right]{$Y$};
\end{scope}
\end{tikzpicture}}

\vspace{4mm}
\resizebox{0.9\textwidth}{!}{%
\begin{tikzpicture}[font=\small]
\node[font=\bfseries] at (-4.4,1.9) {(c)};
\foreach \y/\t in {1.2/{control qubit},0.6/{$q-1$ auxiliary qubits},0/{data}}{
  \draw[thick] (0,\y)--(10.2,\y);
  \node[anchor=east,font=\footnotesize] at (-0.5,\y) {\t};}
\node[font=\footnotesize] at (-0.24,1.2) {$|0\rangle$};
\node[font=\footnotesize] at (-0.24,0.6) {$|0\rangle$};
\node[font=\footnotesize] at (-0.24,0) {$|\psi\rangle$};
\draw (0.32,0.48)--(0.48,0.72);
\foreach \x/\l in {1.2/0,3.9/1,6.6/2,9.3/3}{
  \draw[thick,fill=white] (\x-0.4,0.38) rectangle (\x+0.4,1.42);
  \node at (\x,0.9) {$U_{\l}$};}
\foreach \x/\op/\l in {2.55/{\varphi_1(A)}/1,5.25/{B}/2,7.95/{\varphi_2(A)}/3}{
  \draw[thick] (\x,1.2)--(\x,0.27);
  \fill (\x,1.2) circle (2.4pt);
  \draw[thick,fill=white] (\x-0.6,-0.27) rectangle (\x+0.6,0.27);
  \node at (\x,0) {$\op$};
  \node[font=\footnotesize,text=gray!60!black] at (\x,-0.6) {slot \l, $\Gamma_{\l}$};}
\node[font=\footnotesize] at (10.5,1.2) {$\langle0|$};
\node[font=\footnotesize] at (10.5,0.6) {$\langle0|$};
\draw[decorate,decoration={brace,amplitude=4pt}] (0.75,1.6)--(9.75,1.6) node[midway,above=4pt,font=\footnotesize]{$\mathcal U$};
\draw[decorate,decoration={brace,amplitude=5pt,mirror}] (-0.5,-0.95)--(10.8,-0.95) node[midway,below=5pt,font=\footnotesize]{block $F=(\langle0|\otimes I)\,\mathcal U\,(|0\rangle\otimes I)$};%
\end{tikzpicture}}
\caption{RegKAN and the plain KA network it modifies. (a) A plain KA network on two inputs $A$ and $B$, in which a node adds the edge outputs $\varphi_A(A)$ and $\varphi_B(B)$, so the result does not depend on their order. (b) RegKAN on the same inputs. The input $A$ feeds two edges $\varphi_1$ and $\varphi_2$, the input $B$ enters raw, and a register applies the three slots $\varphi_1(A)$, $B$ and $\varphi_2(A)$ one after another, in the order of the arrow. (c) The model of (b) as a circuit, read from left to right. The top two wires are the register, its control qubit and its $q-1$ auxiliary qubits (slash), both starting in $|0\rangle$, and the bottom wire is the data. Each slot is a box on the data, controlled by the control qubit of the register (black dot), and the boxes $U_0,\dots,U_3$ are the trained register unitaries, which never act on the data. The brace above marks the circuit $\mathcal U$, and the brace below marks its block $F$, the circuit with the register started in $|0\rangle$ and kept in $\langle0|$.}
\label{fig:regkan}
\end{figure*}
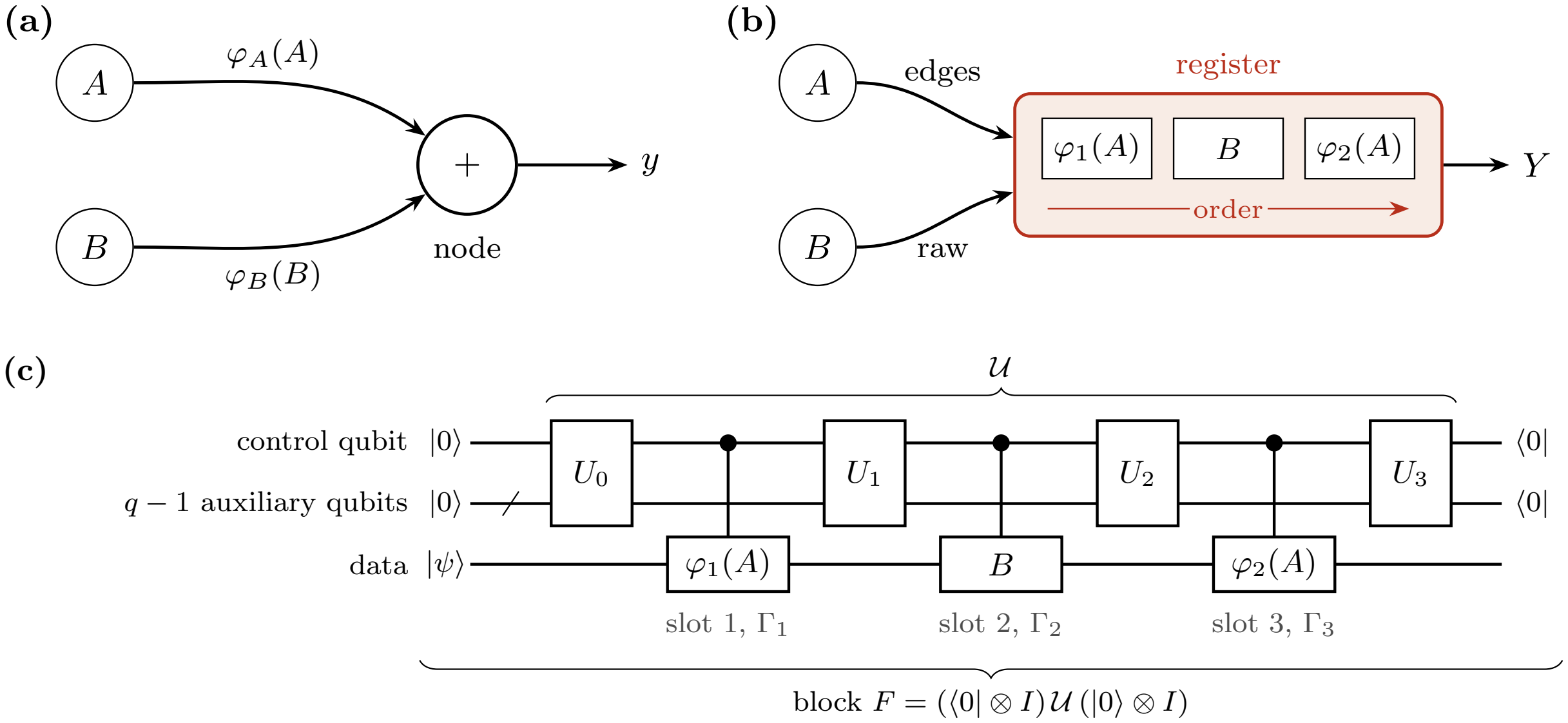

\begin{itemize}[leftmargin=*]
\item \emph{The chain} $C_m=\{A_m,\{A_{m-1},\dots\{A_2,A_1\}\dots\}\}$, the nested anticommutator of $m$ inputs, tests memory. The register builds it exactly with $m-1$ qubits, and the structure-free model learns it up to $m=5$ with $2m^2$ queries, while plain KA needs a number of queries that grows as $2^m$ and the circuits without a register stay close to $100\%$ error.
\item \emph{The time evolution} $e^{iAt}Be^{-iAt}$, an observable $B$ evolved for a time $t$ under a Hamiltonian $A$, tests order. The structure-free model reaches errors of a few times $10^{-4}$ with $88$ queries and finds the order of the two exponentials and the time by itself, while no plain KA network comes below $62\%$.
\item \emph{The second-order response} $i^2[[C(t_1+t_2),B(t_1)],A]$ describes how a system that evolves under a Hamiltonian $H$ and receives two short pulses, generated by $A$ and, a time $t_1$ later, by $B$, responds when $C$ is measured a time $t_2$ after the second pulse, where $X(t)$ is the operator $X$ evolved under $H$ for a time $t$. It needs memory and order together. The structure-free model reaches $0.2\%$ with $352$ queries and finds the delays of the response by itself, while plain KA and the circuits without a register stay at the error of a model that always outputs zero, and without its one memory qubit, the register stops at $8\%$.
\end{itemize}

\subsection{The register: putting edges in order}\label{sec:part-register}
We now construct the register that replaces the node, a few qubits that apply the edge outputs one after another, in a fixed order, to the data, and that can carry information from one edge output to the next. Circuits that call their inputs in a fixed order, with unitaries on a small register in between, are a form of multivariable QSP~\cite{rossi2022mqsp}, and Ref.~\cite{low2026mqsp} characterizes which blocks a fixed order of calls can produce. Figure~\ref{fig:regkan} compares the two, with the node of a plain KA network in panel (a), the register in panel (b), and the same model as a circuit in panel (c).

\paragraph{The qubits of the register.} The register has $q$ qubits. One of them, the control qubit of the register, decides before each edge output whether the data receives it, so that a slot can be skipped and the block becomes a weighted sum of ordered products of the edge outputs, as we show below. The other $q-1$, the auxiliary qubits, never touch the data, but they can store information that the register uses later, for instance whether an earlier edge output was applied, which is the memory that a target such as the chain of nested anticommutators needs, the more of it the more inputs it has. We write $P_0$ and $P_1$ for the projections onto the register states whose control qubit is $0$ or $1$, which do nothing to the auxiliary qubits. The control qubit of the register is not the control qubit $c$ of a GQSP edge, and whenever both appear we say which one we mean.

\paragraph{Slots.} The circuit acts on the data through $L$ slots~\cite{low2026mqsp}, one for each operator that it applies. Slot $\ell$ carries one operator $O_\ell$ on the data, either the output of an edge or a raw input. In Fig.~\ref{fig:regkan}(b), the three slots carry $O_1=\varphi_1(A)$, $O_2=B$ and $O_3=\varphi_2(A)$. A slot applies its operator only when the control qubit of the register is in $|1\rangle$,
\begin{equation}\label{eq:slot}
\Gamma_\ell=P_0\otimes I+P_1\otimes O_\ell ,
\end{equation}
so with the control qubit in $|0\rangle$ the data is left alone, and with it in $|1\rangle$ the data receives $O_\ell$. On the circuit, a slot is the unitary that builds its operator, one use of $W(A)$ for a raw input or a GQSP edge, controlled by the control qubit of the register, and every slot needs ancillas of its own. Two raw slots that share one ancilla, for instance, give $\langle0|W(B)W(A)|0\rangle=BA-S_BS_A$ instead of $BA$, because the second slot brings back the part of the state that the first pushed out of $|0\rangle$. The one exception is the ancilla of $W$ in the edges, which starts in $|+\rangle$ and stays there, $W(A)\,|+\rangle|\phi\rangle=|+\rangle\,\Omega_A|\phi\rangle$, so all edges can share it.

\paragraph{The circuit.} Before the first slot, between two slots and after the last one, a trained unitary $U_\ell$ acts on the register alone. These register unitaries are the trained part of the register. By setting the control qubit, $U_\ell$ decides whether the next slot acts, and by writing into and reading from the auxiliary qubits, it can make this decision depend on earlier slots. The whole circuit, read from right to left so that the first slot acts first, is
\begin{equation}\label{eq:circuit}
\mathcal U=(U_L\otimes I)\,\Gamma_L\,(U_{L-1}\otimes I)\cdots(U_1\otimes I)\,\Gamma_1\,(U_0\otimes I).
\end{equation}

\paragraph{The block.} As for the edges, we start the register in $|0\rangle$ and keep the part of the final state in which it is again in $|0\rangle$,
\begin{equation}\label{eq:Uaction}
\mathcal U\,|0\rangle|\psi\rangle=|0\rangle\,F|\psi\rangle+\sum_{x\neq0}|x\rangle\,\tilde F_x|\psi\rangle ,
\end{equation}
where $|x\rangle$ runs over the other register states and the operators $\tilde F_x$ are discarded. The operator that the circuit applies to the data is the block
\begin{equation}\label{eq:blockF}
F=(\langle0|\otimes I)\,\mathcal U\,(|0\rangle\otimes I),
\end{equation}
and since every factor of $\mathcal U$ has norm at most one when every $O_\ell$ is a contraction, $\|F\|\le1$.

\paragraph{What the block computes.} We split every slot into a part that skips it and a part that applies it. Writing $O_\ell^0=I$ and $O_\ell^1=O_\ell$,
\begin{equation}\label{eq:slotsplit}
\Gamma_\ell=\sum_{b_\ell\in\{0,1\}}P_{b_\ell}\otimes O_\ell^{b_\ell},
\end{equation}
where $b_\ell=0$ means that slot $\ell$ is skipped and $b_\ell=1$ that it is applied. Putting this into every slot of the circuit and multiplying out gives one term for every choice $b=(b_1,\dots,b_L)$, in which the register factors and the data factors multiply separately, and keeping the register in $|0\rangle$ turns each register factor into a number,
\begin{equation}\label{eq:Fexp}
\begin{gathered}
F=\sum_{b\in\{0,1\}^L}a_b\,O_L^{b_L}\cdots O_1^{b_1},\\
a_b=\langle0|\,U_LP_{b_L}U_{L-1}\cdots U_1P_{b_1}U_0\,|0\rangle .
\end{gathered}
\end{equation}
The block is therefore a weighted sum of ordered products of the slot operators. Each product contains the slots that $b$ applies, in the order in which the circuit applies them, with the earliest slot on the right, and its weight $a_b$ is a complex number set by the register unitaries. Since the circuit always applies an earlier slot before a later one, a product never appears in the reversed order, so the register keeps the products of the edge outputs in their order, where a summing node could only return a weighted sum of them.

\paragraph{What the auxiliary qubits do.} We split each register unitary into blocks $(U_\ell)_{b'b}=(\langle b'|\otimes I)\,U_\ell\,(|b\rangle\otimes I)$, labelled by the state of the control qubit before and after it, each a $2^{q-1}\times2^{q-1}$ matrix on the auxiliary qubits. With $b_0=b_{L+1}=0$, the weight of a choice is a product of these blocks,
\begin{equation}\label{eq:abmps}
a_b=\langle0|\,(U_L)_{b_{L+1}b_L}\,(U_{L-1})_{b_Lb_{L-1}}\cdots(U_1)_{b_2b_1}\,(U_0)_{b_1b_0}\,|0\rangle ,
\end{equation}
where $\langle0|$ and $|0\rangle$ now act on the auxiliary qubits. For $q=1$ there are no auxiliary qubits, every block is a number, and
\begin{equation}\label{eq:abq1}
a_b=\prod_{\ell=0}^{L}(U_\ell)_{b_{\ell+1}b_\ell}\qquad(q=1),
\end{equation}
so each factor depends only on two consecutive choices. For $q\ge2$, the blocks are matrices, and their product carries a state of the auxiliary qubits from one slot to the next, so the weight can depend on choices made many slots apart. This is the memory of the register.

\paragraph{The output.} The block is in general not Hermitian, while the output of a network should be an observable. RegKAN therefore returns
\begin{equation}\label{eq:Y}
Y=s\,\Herm(F),\qquad \Herm(F)=\tfrac12\big(F+F^\dagger\big),
\end{equation}
with a trained real scale $s$, which is needed because $\|F\|\le1$ while a target can have a larger norm. This form is what a Hadamard test~\cite{aharonov2009jones}, a standard circuit that measures the real part of the overlap between a state and its image under a unitary, reads out. An extra qubit controls the circuit and is then measured, and the mean of its outcomes $z=\pm1$ is
\begin{equation}\label{eq:hadherm}
\langle z\rangle=\mathrm{Re}\,\langle\psi|F|\psi\rangle=\langle\psi|\Herm(F)|\psi\rangle ,
\end{equation}
so multiplying the measured mean by $s$ gives $\langle\psi|Y|\psi\rangle$. So far we have taken the operators of the slots as given, and we next choose which input each slot reads.

\subsection{The schedule: which input each slot reads}\label{sec:schedule}
The register decides whether each slot acts, but not what a slot applies. Every slot is a call to one of the inputs, and which input it calls is a discrete choice built into the circuit, which training cannot change, since training only adjusts continuous parameters such as rotation angles. We therefore choose which input each slot calls before training, and keep these choices unchanged, in a list that we call the schedule. The schedule matters for two reasons. First, the register can skip a slot but never move one, so the schedule decides which ordered products of the inputs the block can contain at all. Second, every slot costs its queries, so the schedule also decides the cost of the circuit.

We now write the schedule in symbols. The network has $m$ inputs $A_1,\dots,A_m$, each used only through its block encoding $W(A_v)$, and every slot reads exactly one of them. We write the input that slot $\ell$ reads as an index $v_\ell\in\{1,\dots,m\}$, so that the schedule is the list $v=(v_1,\dots,v_L)$. The same input may appear at several places, and then several slots read it, each at its own time. A slot can use its input in one of two ways. It can apply the input itself, one use of $W(A_{v_\ell})$ with its ancilla in $|0\rangle$, and we call it a raw slot, or it can apply an edge of the input, and we call it an edge slot,
\begin{equation}\label{eq:slotop}
O_\ell=\begin{cases}A_{v_\ell}&\text{(raw slot)},\\[2pt] \varphi_\ell(A_{v_\ell})&\text{(edge slot)}.\end{cases}
\end{equation}
Every edge slot has its own edge with its own trained angles, so two edge slots that read the same input can apply different functions of it, and we count the choice between raw and edge as part of the schedule. In Fig.~\ref{fig:regkan}, for instance, the schedule is $(A,B,A)$, with edge slots at the ends and a raw slot in the middle.

The schedule also sets the cost of the circuit. A raw slot uses its input once and an edge slot $K$ times, so the circuit uses the inputs
\begin{equation}\label{eq:Nuses}
N=\sum_{\ell=1}^{L}k_\ell,\qquad k_\ell=\begin{cases}1&\text{(raw slot)},\\[2pt] K&\text{(edge slot)},\end{cases}
\end{equation}
times, whatever the register unitaries are, since they never act on the data. A slot costs its queries whether the register applies it or skips it, because its controlled use of $W$ is part of the circuit either way. We quote the cost of a model as
\begin{equation}\label{eq:Q}
Q=2N ,
\end{equation}
the queries of the circuit and of its adjoint together, which is what the output costs when it is not measured but passed on, as a block encoding of the Hermitian operator $\Herm(F)$, inside a larger circuit. We count every model in this way, the baselines included, so the factor $2$ changes no comparison, and the schedule $(A,B,A)$ with two edge slots, for instance, has $N=2K+1$ and $Q=46$ at $K=11$.

We now establish which products of the inputs the block can contain. Every term of the block reads the inputs in an order obtained from the schedule by deleting the skipped entries, a \emph{subsequence} of the schedule, since skipping a slot deletes it but nothing in the circuit can exchange two slots. A schedule on which the block makes a target exactly must therefore contain every word of the target as a subsequence, and with enough auxiliary qubits such a schedule is also enough, up to an overall factor that the scale absorbs~\cite{low2026mqsp}. On the schedule $(A,B)$, for instance, the block contains $BA$ but never $AB$, while $(A,B,A)$ contains both~\cite{low2026mqsp}. The argument concerns only which inputs are read and in which order, so it holds for edge slots too.

In this work, we use two types of schedule, structured and structure-free. A structured schedule is built from the words of the target. We take a shortest common supersequence of the words, so that every word is available and no slot is wasted, and we make a slot an edge slot only where the target needs a function of its input. The Hermitian part of the output helps here, since it adds to every word its adjoint, which for Hermitian inputs reads the same inputs in the reverse order, so the block needs only one word of each such pair. A structured schedule is given the answer, so we use it for the ceiling and not for the model whose learning we test. A structure-free schedule is not told the words, and it repeats the $m$ inputs in a fixed order $n_{\mathrm{cyc}}$ times,
\begin{equation}\label{eq:cyclic}
v=(\underbrace{1,2,\dots,m}_{\text{cycle }1},\ \underbrace{1,2,\dots,m}_{\text{cycle }2},\ \dots,\ \underbrace{1,2,\dots,m}_{\text{cycle }n_{\mathrm{cyc}}}),
\end{equation}
with $L=mn_{\mathrm{cyc}}$ slots. Every word of at most $n_{\mathrm{cyc}}$ factors is a subsequence of it, since its $i$-th factor can be taken from the $i$-th cycle, and the number of cycles is the one choice that depends on the target, through the length of its words. Every slot of a structure-free schedule is of the same kind, raw for the chain and an edge for the other two targets, so that the kind of a slot does not tell the model which input plays which role, and which slots to apply and which function each slot applies are left to the register and the edges. For each of our three targets, the structure-free schedule contains the structured one as a subsequence, so a register can reproduce the ceiling by skipping the other slots.

\subsection{How the register unitaries are found}\label{sec:training}%
The schedule sets which input each slot reads, but the register unitaries and the edges still have to be set. We set them by hand when the words of the target are known, and train them otherwise.

By hand, we use the branch recipe~\cite{low2026mqsp}. A register of $q$ qubits runs $r=2^{q-1}$ branches side by side, one for each basis state $\beta$ of its auxiliary qubits. Branch $\beta$ applies only the slots with $b_\ell(\beta)=1$, and the branches are added with phases $\zeta_\beta$ of size one, so the block is
\begin{equation}\label{eq:branchrecipe}
F=\frac1r\sum_{\beta=0}^{r-1}\zeta_\beta\,O_L^{b_L(\beta)}\cdots O_1^{b_1(\beta)} .
\end{equation}
Every product that we want in the block costs one branch, so $r$ products cost $q=1+\log_2r$ qubits. The edges of a construction are set by hand as well, as truncated series of the functions that the target needs, such as the Jacobi--Anger series of a time evolution~\cite{motlagh2024gqsp}. The structured model built in this way from the formula of the target is the \emph{construction}, and the same model trained from random starts is the \emph{trained ceiling}. In each case study, we compare the structure-free model with the more accurate of the two.

To train, we draw random Hermitian contractions as inputs, label each tuple with its exact target $T$, and minimize the relative squared error
\begin{equation}\label{eq:loss}
\mathcal L=\frac{\sum_n\|Y_n-T_n\|_F^2}{\sum_n\|T_n\|_F^2}
\end{equation}
over the angles of the edges, the generators $G_\ell$ of the register unitaries $U_\ell=e^{iG_\ell}$ and the scale $s$, where $\|\cdot\|_F$ is the Frobenius norm, the square root of the sum of the squared sizes of the entries. Dividing by the size of the targets puts every target on the same scale, so that the output zero has $\mathcal L=1$, an error of $100\%$. The Frobenius norm measures the error on a typical state, since averaged over uniformly random states $|\psi\rangle$, $\|(Y-T)|\psi\rangle\|^2$ is $\|Y-T\|_F^2/D$. We use Adam~\cite{kingma2015adam} followed by L-BFGS~\cite{liu1989lbfgs}, from several random starts. For the time evolution and the response, we first train every start briefly, a stage that we call the screen, and train to the end only the starts with the lowest error on a separate set of validation tuples. The test tuples are used only after training has ended. All models are simulated exactly, so the reported errors contain no statistical error from a finite number of measurement runs. Every edge has $K=11$ uses, of which $\mu=5$ are inverse uses, with the ancilla of $W$ in $|+\rangle$. For every model we report the test error $\varepsilon_{\mathrm{test}}$, the square root of the same ratio on tuples not used in training, together with its scale $|s|$, which sets how many measurement runs the model needs, since reaching a standard error $\varepsilon$ on $\langle\psi|Y|\psi\rangle$ takes
\begin{equation}\label{eq:runs}
M\le\frac{s^2}{\varepsilon^2}
\end{equation}
runs, and since $\|F\|\le1$, no model can have $|s|$ below the norm of its output, $|s|\ge\|Y\|$.

\subsection{The baselines}\label{sec:baselines}
We now set up the comparisons. To see what the register adds, we compare RegKAN with baselines that differ from it in the architecture and in nothing else. Every model is trained, selected and tested on the same tuples, with the same loss and optimizers, and with its learning rate and its best random start chosen on the validation tuples. Every model uses the inputs only through queries to their block encodings, with no trained gate on the data, and is compared with RegKAN at the same $Q=2N$. No model is told the words of the target. Every model is a unitary circuit whose block $F$ on the data gives the output $Y=s\,\Herm(F)$, read out with the same Hadamard test.

\begin{figure*}[tb]%
\centering
\resizebox{0.8\textwidth}{!}{%
\begin{tikzpicture}[font=\small]
\node[font=\bfseries] at (-4.4,1.3) {(a)};
\foreach \y/\t in {0.6/{signal qubit},0/{data}}{
  \draw[thick] (0,\y)--(14.0,\y);
  \node[anchor=east,font=\footnotesize] at (-0.5,\y) {\t};}
\node[font=\footnotesize] at (-0.24,0.6) {$|0\rangle$};
\node[font=\footnotesize] at (-0.24,0) {$|\psi\rangle$};
\foreach \x/\n in {0.8/0,2.9/1,5.0/2,7.1/3,9.2/4,11.3/5,13.4/6}{
  \draw[thick,fill=white] (\x-0.32,0.38) rectangle (\x+0.32,0.82);
  \node at (\x,0.6) {$R_{\n}$};}
\foreach \x/\op in {1.85/A,3.95/A,6.05/B,8.15/B,10.25/A,12.35/A}{
  \draw[thick,fill=white] (\x-0.6,-0.27) rectangle (\x+0.6,0.87);
  \node at (\x,0.3) {$W(\op)$};}
\node[font=\footnotesize] at (14.3,0.6) {$\langle0|$};
\foreach \x/\l in {2.9/1,7.1/2,11.3/3}{\node[font=\footnotesize,text=gray!60!black] at (\x,-0.6) {slot \l, $K$ uses};}
\draw[decorate,decoration={brace,amplitude=4pt}] (0.45,1.1)--(13.75,1.1) node[midway,above=4pt,font=\footnotesize]{$V$};
\draw[decorate,decoration={brace,amplitude=5pt,mirror}] (-0.5,-0.95)--(14.6,-0.95) node[midway,below=5pt,font=\footnotesize]{block $F$$=(\langle0|\otimes I)\,V\,(|0\rangle\otimes I)$};
\end{tikzpicture}}

\vspace{4mm}
\resizebox{0.8\textwidth}{!}{%
\begin{tikzpicture}[font=\small]
\node[font=\bfseries] at (-4.4,1.9) {(b)};
\foreach \y/\t in {1.2/{control qubit $c$},0.6/{shared ancilla},0/{data}}{
  \draw[thick] (0,\y)--(14.0,\y);
  \node[anchor=east,font=\footnotesize] at (-0.5,\y) {\t};}
\node[font=\footnotesize] at (-0.24,1.2) {$|0\rangle$};
\node[font=\footnotesize] at (-0.24,0.6) {$|+\rangle$};
\node[font=\footnotesize] at (-0.24,0) {$|\psi\rangle$};
\foreach \x/\n in {0.8/0,2.9/1,5.0/2,7.1/3,9.2/4,11.3/5,13.4/6}{
  \draw[thick,fill=white] (\x-0.32,0.98) rectangle (\x+0.32,1.42);
  \node at (\x,1.2) {$R_{\n}$};}
\foreach \x/\op in {1.85/A,6.05/B,10.25/A}{
  \draw[thick] (\x,1.2)--(\x,0.87);
  \fill (\x,1.2) circle (2.4pt);
  \draw[thick,fill=white] (\x-0.6,-0.27) rectangle (\x+0.6,0.87);
  \node at (\x,0.3) {$W(\op)^\dagger$};}
\foreach \x/\op in {3.95/A,8.15/B,12.35/A}{
  \draw[thick] (\x,1.2)--(\x,0.87);
  \draw[thick,fill=white] (\x,1.2) circle (2.4pt);
  \draw[thick,fill=white] (\x-0.6,-0.27) rectangle (\x+0.6,0.87);
  \node at (\x,0.3) {$W(\op)$};}
\node[font=\footnotesize] at (14.3,1.2) {$\langle0|$};
\node[font=\footnotesize] at (14.3,0.6) {$\langle+|$};
\foreach \x/\l in {2.9/1,7.1/2,11.3/3}{\node[font=\footnotesize,text=gray!60!black] at (\x,-0.6) {slot \l, $K$ uses};}
\draw[decorate,decoration={brace,amplitude=4pt}] (0.45,1.7)--(13.75,1.7) node[midway,above=4pt,font=\footnotesize]{$V$};
\draw[decorate,decoration={brace,amplitude=5pt,mirror}] (-0.5,-0.95)--(14.6,-0.95) node[midway,below=5pt,font=\footnotesize]{block $F$$=(\langle0|_c\langle+|\otimes I)\,V\,(|0\rangle_c|+\rangle\otimes I)$};
\end{tikzpicture}}
\caption{The circuits of the two quantum baselines on the slots $(A,B,A)$, drawn with $K=2$ uses per slot, where the trained models use $K=11$. (a) M-QSP. The signal qubit starts in $|0\rangle$ and carries the trained rotations $R_n$, and every use of $W(A)$ or $W(B)$ acts on it and on the data $|\psi\rangle$, without control, so no term of the block leaves a use out. (b) M-QSP with controlled uses. The control qubit $c$ carries the rotations, and all uses share one ancilla in $|+\rangle$. In each slot, the inverse use $C'$ applies $W(A)^\dagger$ when $c$ is in $|1\rangle$ (filled dot) and the forward use $C$ applies $W(A)$ when $c$ is in $|0\rangle$ (open dot). A use can thus do nothing, as a slot of RegKAN can, but between two uses only $c$ carries anything, as in a register of one qubit.}
\label{fig:qspcircuits}
\end{figure*}
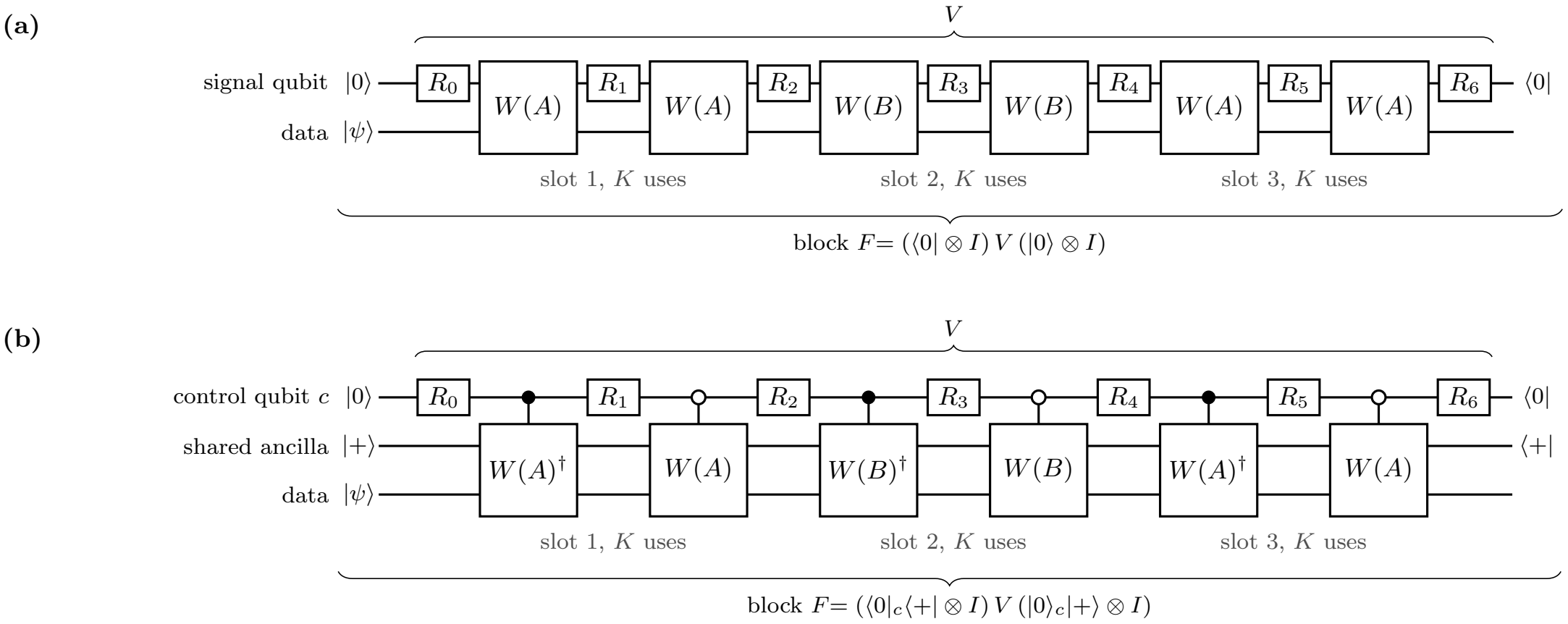

\paragraph{Plain KA.} The first baseline is the network that RegKAN modifies, so it tests directly whether the sum at the node is what limits the network. We build it as the quantum KA networks of Ref.~\cite{ivashkov2024qkan} are built, with real Chebyshev edges,
\begin{equation}\label{eq:chebedge}
\varphi(x)=\sum_{j=0}^{K}a_j\,T_j(x),
\end{equation}
and with sums made by a linear combination of unitaries. A network of depth one on the inputs $A_1,\dots,A_m$ has $w$ inner sums $\mathcal N_{u}$ and the output
\begin{equation}\label{eq:plainka}
\begin{gathered}
\mathcal N_{u}=c_{u}\,I+\sum_{p=1}^{m}\varphi_{u,p}(A_p),\\
Y=c_0\,I+\sum_{p=1}^{m}\varphi_{0,p}(A_p)+\sum_{u=1}^{w}\Phi_{u}\!\left(\frac{\mathcal N_{u}}{r_{u}}\right),
\end{gathered}
\end{equation}
where $\varphi_{u,p}$ is the edge from input $p$ to inner sum $u$, $\varphi_{0,p}$ the edge from input $p$ straight to the output, $\Phi_{u}$ the outer edge of inner sum $u$, and the constants $c_{u}$ and $c_0$ are real. The number $r_{u}$ is the sum of the absolute values of all coefficients of $\mathcal N_{u}$, and since $|T_j(x)|\le1$ on $[-1,1]$, dividing by it keeps the argument of $\Phi_{u}$ a contraction. For the chain, we also use deeper networks, with one more level of inner sums for every further layer. Every use of an inner sum by its outer edge runs all the edges below it again, so the network uses its inputs
\begin{equation}\label{eq:plainkaN}
N=\sum_{p=1}^{m}K_{0,p}+\sum_{u=1}^{w}K'_{u}\sum_{p=1}^{m}K_{u,p}
\end{equation}
times, where $K_{u,p}$ is the degree of $\varphi_{u,p}$ and $K'_{u}$ that of $\Phi_{u}$. Its scale $|s|$ is the subnormalization of this circuit, which follows from the trained coefficients and is not trained on its own. Since $Q$ does not set the shape of the network, we try depths zero and one, one or two inner sums, outer edges of degree two or three and several ways of sharing the $N$ uses among the edges, and keep the network with the lowest validation error.

\paragraph{M-QSP.} The second baseline makes the same calls as the structure-free RegKAN, in the same order, but it has no register. It is the circuit of multivariable QSP (M-QSP)~\cite{rossi2022mqsp}, introduced for inputs that commute, which we use here as a trained model on inputs that do not; multivariate QSP for block-encoded inputs that do not commute is developed in Ref.~\cite{low2026mqsp}. Every slot of the cyclic schedule becomes $K$ uses of $W(A_{v_\ell})$, all acting on one signal qubit, with trained rotations of the signal qubit in between [Fig.~\ref{fig:qspcircuits}(a)]. Its block, with the signal qubit in $|0\rangle$, is again a weighted sum of ordered products, but every use contributes $A$ or $iS_A$ and never the identity, so no term can leave a use out. Between two uses, the circuit carries only the signal qubit.

\paragraph{M-QSP with controlled uses.} The third baseline is M-QSP with the controlled uses of GQSP [Fig.~\ref{fig:qspcircuits}(b)]. Every use is controlled by one qubit $c$, which carries the rotations, all uses share one ancilla in $|+\rangle$, and, as in the edges of RegKAN, the first $\lfloor K/2\rfloor$ uses of each slot are inverse uses. Every use then acts on the data as $\Omega_A$, as $\Omega_A^\dagger$ or not at all, depending on the state of $c$. A forward use applies $\Omega_A$ when $c$ is in $|0\rangle$ and nothing when it is in $|1\rangle$, and an inverse use applies nothing and $\Omega_A^\dagger$, so the $n$-th use is
\begin{equation}\label{eq:cmqspsplit}
\begin{gathered}
C_n=\sum_{y\in\{0,1\}}|y\rangle\langle y|_c\otimes M_n^{y},\\ (M_n^0,M_n^1)=\begin{cases}(\Omega_{A},\,I)&\text{forward use},\\[2pt] (I,\,\Omega_{A}^\dagger)&\text{inverse use},\end{cases}
\end{gathered}
\end{equation}
which is a slot of a register with $q=1$. This model can leave a use out, as RegKAN can, but one qubit both builds the functions of an input and decides what is applied, and nothing beyond $c$ is carried from one use to the next. It is the baseline closest to RegKAN.

\paragraph{Models that are not baselines.} Three further models appear in the case studies. The structured model is told the words of the target, so it is the ceiling and not a competitor. The register alone replaces every edge slot by $K$ raw slots of the same input, so it keeps the register and the queries but has no edges. It is an ablation of RegKAN, and on the chain, whose schedule is raw, it is RegKAN itself. The pruned model is a trained structure-free model retrained on only the slots that it uses.

\begin{table}[tb]
\centering\footnotesize
\begin{tabular}{@{}p{0.17\linewidth}p{0.17\linewidth}p{0.13\linewidth}p{0.18\linewidth}p{0.23\linewidth}@{}}
\toprule
\raggedright model & \raggedright products in a fixed order & \raggedright a call can be left out & \raggedright carried between calls & \raggedright a learned function of one input in a slot\tabularnewline
\midrule
\raggedright plain KA & \raggedright no, only symmetrized & \raggedright no sequence of calls & \raggedright no sequence of calls & \raggedright yes, a real polynomial edge\tabularnewline[3pt]
\raggedright M-QSP & \raggedright yes & \raggedright no & \raggedright the signal qubit & \raggedright only from consecutive uses\tabularnewline[3pt]
\raggedright M-QSP with controlled uses & \raggedright yes & \raggedright yes & \raggedright the control qubit $c$ & \raggedright only from consecutive uses\tabularnewline[3pt]
\raggedright register alone & \raggedright yes & \raggedright yes & \raggedright the register, $q$ qubits & \raggedright no, every slot is raw\tabularnewline[3pt]
\raggedright RegKAN & \raggedright yes & \raggedright yes & \raggedright the register, $q$ qubits & \raggedright yes, an edge with its own control qubit\tabularnewline
\bottomrule

\end{tabular}
\caption{What each model has. \emph{Products in a fixed order}: whether the output can contain products of different inputs with a fixed order of the factors; plain KA has them only in symmetrized combinations. \emph{A call can be left out}: whether a term of the block can omit a use of an input; plain KA does not call its inputs in a sequence. \emph{Carried between calls}: the qubits, besides the data, that pass from one call to the next. \emph{A learned function of one input in a slot}: whether the model can apply a trained function of one input at one place of the sequence; in the two M-QSP circuits, such a function can only come from consecutive uses of the same input, built by the same qubit that carries everything else.}
\label{tab:ingredients}
\end{table}

Table~\ref{tab:ingredients} lists what each model has. Comparing RegKAN with each row removes one or two of its features at a time. Plain KA loses the products in a fixed order. The two M-QSP circuits differ only in whether a call can be left out. M-QSP with controlled uses lacks the auxiliary qubits and the edges of RegKAN, and the register alone lacks only the edges. The auxiliary qubits alone are tested by running RegKAN at different $q$ on the same schedule, since $q=1$ has none.

We do not compare RegKAN with models outside these rules, since each of them answers a different question. Methods that start from the formula of the target are told its structure and belong with the ceiling. These include analytic constructions, such as a time evolution from the Jacobi--Anger expansion~\cite{low2019qubitization,motlagh2024gqsp} or a linear combination of unitaries of the words of a nested commutator~\cite{childs2012lcu}, and quantum algorithms for response functions that estimate each word with a Hadamard test~\cite{pedernales2014correlation,kharazi2025response,loaiza2025spectroscopy,flew2025spectroscopy} or measure the response from driven dynamics~\cite{xiong2026spectroscopy}. Generic variational circuits, with trained gates on the data, and constructions that build controlled uses from uncontrolled ones~\cite{dong2019controlization,odake2023uncontrolled} assume more access to the inputs than the block encodings. Classical regression needs the inputs as classical matrices, and plain KA with complex weights has no cost in queries that we have worked out.

\section{Results}\label{sec:results}
\subsection{The chain: memory}\label{sec:part-chain}
We now test the register on the chain $C_m=\{A_m,\{A_{m-1},\dots\{A_2,A_1\}\dots\}\}$. We start from the anticommutator chain rather than from a commutator because it is the hardest target that plain KA can still make, so the comparison measures what the register saves rather than what plain KA cannot reach at all, and the commutators, which plain KA cannot make, follow in the next two case studies. A plain KA network makes the chain only at depth $m-1$ and, built layer by layer, only with at least $2^{m-1}$ uses of $A_1$. The register can make it on a schedule whose length grows only linearly with $m$, but only if, from one slot to the next, it keeps track of which side of $A_1$ each input goes on, so the chain measures how much memory the register needs. We first write down the words of the chain and the schedules that contain them, then build the ceiling and show that it needs $m-1$ register qubits, and finally train the structure-free model and compare it with plain KA and with the quantum baselines.

\paragraph{The words.} Each anticommutator puts the new input on one side or on the other,
\begin{equation}\label{eq:chainrec}
C_m=C_{m-1}A_m+A_mC_{m-1},\qquad C_1=A_1 ,
\end{equation}
so every word of $C_{m-1}$ gives two words of $C_m$, one in which $A_m$ acts first and one in which it acts last. The chain is therefore a sum of $2^{m-1}$ words, each with the coefficient $1$ and each using every input exactly once. For $m=3$,
\begin{equation}\label{eq:C3words}
C_3=A_3A_2A_1+A_3A_1A_2+A_2A_1A_3+A_1A_2A_3 .
\end{equation}
Every word uses the inputs themselves and not functions of them, so every slot of a schedule for the chain is raw. Reading a word backwards gives another word of the chain, and no word is its own reverse, since its factors are all different, so the words form $2^{m-2}$ reversed pairs.

\paragraph{The structured schedules.} A block that contains every word needs a schedule that contains every word as a subsequence. The palindrome
\begin{equation}\label{eq:palindrome}
v=(m,\dots,2,1,2,\dots,m),
\end{equation}
with $2m-1$ slots, does so. Every word reads $A_m$ and then a word of $C_{m-1}$, or a word of $C_{m-1}$ and then $A_m$, and the palindrome of $C_m$ is that of $C_{m-1}$ with one slot of $A_m$ added at each end. No shorter schedule works, since $C_m$ contains both $A_m\cdots A_1$ and its reverse.

The output, however, needs only half of these words in the block, because the Hermitian part adds to every word of the block its reverse, so one word of each pair is enough. We take the words $A_mw$ in which $A_m$ acts last, with $w$ a word of $C_{m-1}$, and the block
\begin{equation}\label{eq:chainhalf}
F=\frac{1}{2^{m-2}}\sum_{w\in C_{m-1}}A_mw .
\end{equation}
Since $\Herm(A_mw)=\tfrac12\big(A_mw+\mathrm{rev}(w)A_m\big)$, and reversing only permutes the words of $C_{m-1}$, this block gives $2^{m-1}\Herm(F)=C_m$. Its words read a word of $C_{m-1}$ and then $A_m$, so the palindrome of $C_{m-1}$ followed by one slot of $A_m$ contains all of them,
\begin{equation}\label{eq:chainshort}
v=(m-1,\dots,2,1,2,\dots,m-1,m),
\end{equation}
with $2m-2$ slots, one fewer than the palindrome, and we call it the shorter schedule, which for $m=3$ is $(2,1,2,3)$. An exhaustive search shows that no shorter schedule contains one word of every pair for $m\le5$.

\paragraph{The structure-free schedule.} The structure-free model is not told the words. Its schedule repeats the cycle of all inputs $n_{\mathrm{cyc}}$ times, with every slot raw,
\begin{equation}\label{eq:chaincyc}
v=(1,2,\dots,m,\ \dots,\ 1,2,\dots,m),\qquad L=mn_{\mathrm{cyc}} .
\end{equation}
With $n_{\mathrm{cyc}}=m$ cycles it contains the palindrome, and with $n_{\mathrm{cyc}}=m-1$ cycles the shorter schedule, and we train with $n_{\mathrm{cyc}}=m$.

Every raw slot uses its input once, so the structure-free schedule makes $Q=2m^2$ queries and the shorter one only $Q=4(m-1)$, while the plain KA network of depth $m-1$, built layer by layer, makes $Q=2\,(3\cdot2^{m-1}-2)$ queries~(Appendix~\ref{sec:queries}). Not knowing the words costs the structure-free model extra queries, but it still needs fewer than plain KA at every $m\ge3$, and the gap grows exponentially with $m$.

\subsubsection{The ceiling}\label{sec:chainexact}
We first ask how small a register can make the chain when it is told the words, since this sets the ceiling for everything that follows.

The construction rests on one observation. Every word of the chain is built by adding the inputs one at a time, each either before or after everything built so far, so a word is nothing but a list of left-or-right choices, one for each input after $A_1$. A register can hold such a list in its auxiliary qubits, one qubit per choice, and run all the lists at once as branches of a superposition, each branch applying the inputs in the order that its choices set. Because the output adds the reverse of every word, half of the lists are enough, and a register of $m-1$ qubits makes the chain exactly (Fig.~\ref{fig:chainexp} in Appendix~\ref{sec:regconstruct} shows the circuit for $C_3$). Its scale, $2^{m-1}$, is the smallest that any model of the chain can have, so the ceiling is also as cheap to read out as possible.

No smaller register can make the chain on the two structured schedules, since on them $A_1$ sits in a single slot, and the inputs that act before it decide which inputs must act after it, so the register has to carry this history across the slot of $A_1$. The chain has $2^{m-1}$ such histories, all with equal weight, but the register can carry them across only in its $2^{q-1}$ states with the control qubit on, and the Hermitian part, which adds the reversed words, doubles this to $2^q$, so $2^q\ge2^{m-1}$, that is, 
\begin{equation}\label{eq:chainmem}
q_{\min}=m-1 .
\end{equation}
Counting memory by the states that must cross a cut is a standard tool, for noncommutative formulas~\cite{nisan1991lower}, sequences of quantum operations~\cite{bisio2011minimal} and matrix product states~\cite{vidal2003efficient}, and here it gives the memory of the chain exactly, while Low and Shen et al.\ give registers of finite size that build general noncommutative polynomials exactly~\cite{low2026mqsp,shen2026multivariable}. The argument needs a single slot of $A_1$, so it does not apply to the cyclic schedule of the structure-free model, which we turn to next.

\subsubsection{The structure-free model}\label{sec:chain-sf}
\begin{figure}[!tbp]%
\centering
\includegraphics[width=\columnwidth]{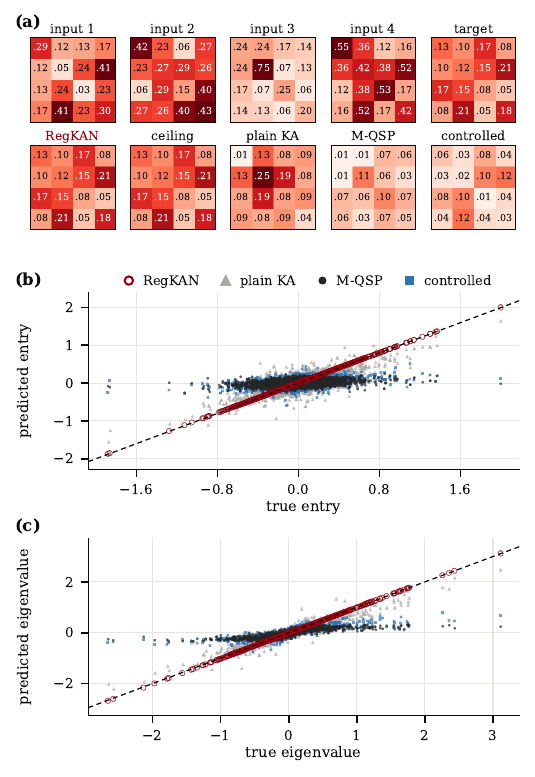}
\caption{All models on the chain $C_4$, on the test tuples of four random $4\times4$ Hermitian inputs. RegKAN: the structure-free model on the cyclic schedule with four cycles and a register of $q=2$ qubits. Ceiling: the construction on the shorter schedule, evaluated from its block without training. Plain KA: a network of depth three, the depth that $C_4$ needs, with several hundred times the queries of RegKAN. M-QSP and M-QSP with controlled uses (labelled controlled): the two quantum baselines, on the schedule and with the number of queries of RegKAN. Each baseline is shown at its start with the lowest validation error. (a) One test example, with the four inputs and the target (top row) and the outputs of the five models (bottom row), as maps of the size of every entry, with one colour scale for the target and the outputs. (b) Every predicted entry, real and imaginary parts, against the true entry; the dashed diagonal is a perfect prediction. (c) The eigenvalues of every output against those of the target, sorted and paired. In (b) and (c), the ceiling lies under RegKAN and is not drawn.}
\label{fig:chainfit}
\end{figure}

We now train the structure-free model, which reads the inputs on the cyclic schedule without being told the words, and ask whether it finds the chain, how large a register it needs for this, and what it builds. Figure~\ref{fig:chainfit} shows one trained model on $C_4$, together with the ceiling and with the baselines, to which we turn below. On a test example, in panel (a), its output cannot be told apart from the target or from the construction, and over all test tuples, in panels (b) and (c), its entries and eigenvalues lie on the diagonal. What deviations remain are rounding errors of double precision, as for the construction. On the chain, the structure-free model therefore reaches the ceiling itself, and what it pays for not knowing the words is a longer schedule, not accuracy.

Whether training succeeds depends on the size of the register. A register that is large enough brings the test error below $10^{-3}$, which we count as success, in most starts, while a register that is too small fails at every random start, with large errors that barely differ from start to start, which points to a register that cannot represent the chain rather than to unlucky training. The model learns the chain in this way up to $m=5$. At $m=6$, no start reaches the threshold, but the error of the largest register is still falling when training ends, so this is a limit of our training and not evidence that the register is too small.

The smallest register that succeeds is not the one that the structured schedules need. At $m=3$ and $m=4$, the cyclic schedule succeeds with one qubit fewer than $m-1$, and at $m=5$ with as many. The cyclic schedule is longer and contains every word of the chain in many places, so the register can choose among more slots from which to apply each input, and it trades these extra queries for memory. How much memory a target needs is therefore a property of the target and the schedule together. The successful models also settle at, or just above, the smallest scale that any model of the chain can have, so they are as cheap to read out as the ceiling.

\begin{figure}[!tbp]
\centering
\includegraphics[width=\columnwidth]{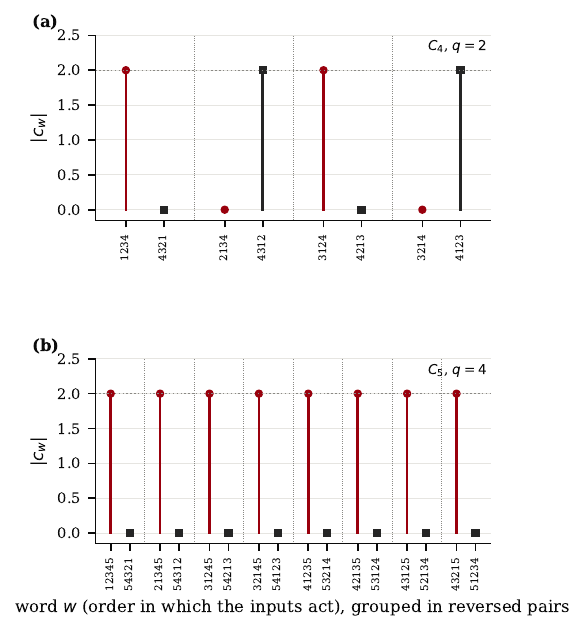}
\caption{What the trained structure-free models build. For every reversed pair of words of the chain, the size of the block coefficients $c_w$ of its two words, read out of the trained register unitaries. Red circles: the word in which $A_m$ acts last; black squares: its reverse, in which $A_m$ acts first. Each label gives the order in which the inputs act, and dotted lines separate the pairs. The output needs the two coefficients of a pair to add up to $2$ (dotted horizontal line). (a) The model of Fig.~\ref{fig:chainfit}, $C_4$ with $q=2$. (b) A model of $C_5$ with $q=4$. In every pair, one word carries the whole weight and the other none.}
\label{fig:chainsfwords}
\end{figure}

We now look inside the trained models. Since every slot is raw, the block times the scale is a sum of words, $sF=\sum_wc_w\,w$, where $c_w$ collects the weights of all the terms that apply the inputs in the order of $w$, and the coefficient of a word in the output is
\begin{equation}\label{eq:chainyw}
y_w=\tfrac12\big(c_w+c_{\mathrm{rev}(w)}^*\big).
\end{equation}
The output has to give $y_w=1$ to every word of the chain, so each reversed pair sets only the sum of the two block coefficients, and the model is free to split it between the two words. Figure~\ref{fig:chainsfwords} shows that the trained models make the same choice, and so do all our other successful starts but one. They put the whole weight of each pair on one of its words and none on the other, and leave the reverse to the Hermitian part, which is the observation on which we built the block of the ceiling, found here by training alone. Keeping one word of each pair halves the number of words that the register has to build. At $m=4$, which word of a pair is kept changes from pair to pair, while at $m=5$ the model keeps exactly the words in which $A_5$ acts last, which is the block of the construction on the shorter schedule, and one of the two successful models takes all of them from the last $m-1$ cycles, so one cycle of its schedule goes unused. At $m=3$, the words that the models keep are both runs of consecutive slots of the cycle, which the register can apply without remembering any earlier choice, which is consistent with a single register qubit being enough there.

\subsubsection{Against plain KA}\label{sec:chainplainka}
\begin{figure}[!tbp]
\centering
\includegraphics[width=\columnwidth]{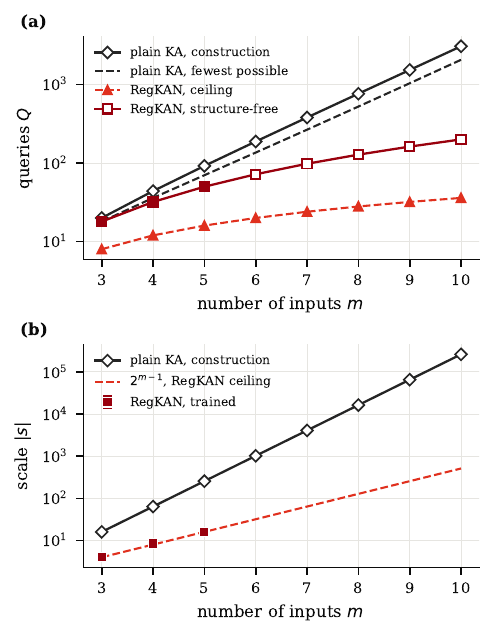}
\caption{The cost of the chain $C_m$ against the number of inputs $m$, on logarithmic axes. (a) The number of queries $Q$. Black diamonds: the plain KA network of depth $m-1$ built layer by layer; black dashed line: the fewest queries that any plain KA network built layer by layer can use. Dark red squares: the structure-free RegKAN on the cyclic schedule with $m$ cycles, whose queries follow from the schedule for every $m$, filled where a trained start made the chain and open where none did ($m=6$) or where we did not train ($m\ge7$). Light red triangles: the ceiling, RegKAN on the shorter schedule. (b) The scale $|s|$, which sets the number of measurement runs. Black diamonds: the plain KA construction. Light red dashed line: $2^{m-1}$, the scale of both RegKAN constructions and the smallest scale that any model of the chain can have. Dark red squares: the trained structure-free RegKAN, with bars spanning all of its successful starts, which exist up to $m=5$.}
\label{fig:chaincost}
\end{figure}

We now compare the structure-free model with plain KA, which is not told the words either. The limits of plain KA already decide the outcome. Plain KA makes the chain only at depth $m-1$, and built as a circuit layer by layer it then uses $A_1$ and $A_2$ at least $2^{m-1}$ times each, and every other input at least once~(Appendix~\ref{sec:queries}), so $N\ge2^m+m-2$, and with $Q=2N$ from Eq.~\eqref{eq:Q},
\begin{equation}\label{eq:chainQplain}
Q_{\text{plain KA}}\ \ge\ 2\big(2^m+m-2\big),
\end{equation}
while the queries of the structure-free RegKAN grow only quadratically with $m$, and those of the ceiling only linearly [Fig.~\ref{fig:chaincost}(a)]. The scale follows the same pattern, since every squaring layer of the plain KA construction multiplies it by four, while RegKAN stays at or just above the smallest possible scale, $2^{m-1}$ [Fig.~\ref{fig:chaincost}(b)], so the plain KA construction needs $4^{m-1}$ times as many measurement runs as the ceiling for the same accuracy. RegKAN pays instead with at most $m-1$ register qubits, a number that grows only linearly.

Training adds that even the plain KA networks that could make the chain rarely find it. At $m=3$, a few starts of depth two succeed, with far more queries than RegKAN, and at $m=4$ none comes close, even at the depth that $C_4$ needs and with several hundred times the queries of RegKAN. Figure~\ref{fig:chainfit} shows how the best of them fails, as it returns a blurred copy of the target and pulls large entries and eigenvalues towards zero, while RegKAN lies on the diagonal. A trained network needs so many queries because it feeds every input into its first layer, so the uses of every input multiply through all the layers above it, whereas the construction brings in the inputs one per layer, in the order of the nesting, which the trained network is not told. 

\subsubsection{Against the quantum baselines}\label{sec:memoryall}
Finally, we compare the structure-free model with the two quantum baselines, which call the inputs in the same order as RegKAN and are not told the words either. At the same number of queries, neither of them comes close to the chain, since both collapse onto a flat band around zero while RegKAN lies on the diagonal (Fig.~\ref{fig:chainfit}). Each baseline lacks something that the chain needs, and each lack sets a floor under its error.

M-QSP cannot leave a use out. A use of an input equal to $\pm I$ then only multiplies the state by $\pm1$, so a circuit that uses this input an even number of times cannot tell $I$ from $-I$, while the chain, which is linear in every input, flips its sign. On one of the two inputs, M-QSP therefore makes a relative error of at least one, which we call the sign floor. The controlled baseline, with one use per slot, applies the unitary $\Omega_v=\Omega_{A_v}$ of Eq.~\eqref{eq:branches} but never its inverse, while a raw slot of RegKAN applies the input itself, $A_v=\tfrac12(\Omega_v+\Omega_v^\dagger)$. Without the backward uses, the output of the controlled baseline matches at most a share $2^{1-m}$ of the squared norm of the chain, on any schedule and with any register. Finally, neither baseline has memory, so neither can make the chain on the palindrome, where one qubit cannot carry the $2^{m-1}$ histories that must cross the slot of $A_1$. We derive the three floors in Appendix~\ref{app:chainmem}. The sign floor bounds the error on the worst input, and the other two hold in the norm of formal words, in which $\Omega_v$ and $\Omega_v^\dagger$ count as independent factors, so none of the three bounds the test error directly, and the last one needs a single slot of $A_1$.

Training shows the same picture, since neither baseline comes close to the chain for any $m$ from $3$ to $5$, and their errors barely depend on the random start. The sharpest case is the chain of three inputs, where RegKAN succeeds with a single register qubit, while the controlled baseline, with the same kind of one-qubit register, fails from every start, which points to what a slot applies, $A_v$ for RegKAN and $\Omega_v$ for the baseline. For M-QSP at an odd number of inputs, none of the floors applies on the cyclic schedule, so its failure there is not explained by them.

\subsection{Time evolution: order and controlled access}\label{sec:part-tevo}
We now test order on the time evolution of an observable. For a Hamiltonian $A$ and an observable $B$, both Hermitian contractions, the observable at time $t$ in the Heisenberg picture is
\begin{equation}\label{eq:tevo}
\mathcal T_t(A,B)=e^{iAt}\,B\,e^{-iAt},
\end{equation}
and the model learns the map from the pair $(A,B)$ to $\mathcal T_t(A,B)$ at one fixed time. The register needs no memory to make this target, since it only has to apply three operators in turn, so the time evolution tests order on its own, as the chain tested memory.

Order matters here because reading the target backwards gives a different operator. Expanding both exponentials writes the target as a sum of words $A^jBA^k$, and reading every word backwards exchanges the two powers of $A$, which turns the evolution forward in time into the evolution backward in time,
\begin{equation}\label{eq:tevorev}
e^{iAt}Be^{-iAt}\ \xrightarrow{\text{reverse every word}}\ e^{-iAt}Be^{iAt}=\mathcal T_{-t}(A,B),
\end{equation}
and the two differ by $2it[A,B]$ already at short times. A plain KA network, whose outputs do not change when every word is read backwards, therefore cannot make the target. Unlike for the chain, the Hermitian part of the output does not help either, because the adjoint of the target is the target itself and not its reverse, so the block has to apply $e^{-iAt}$ first and $e^{iAt}$ last.

Each of the two exponentials has size one on every eigenvalue of $A$, so the edges that apply them need the negative powers of GQSP. The structured schedule is the word itself, $(A,B,A)$, with an edge on each slot of $A$ and $B$ raw, which makes $Q=46$ queries at $K=11$. The structure-free model is not told the word, and its schedule repeats the cycle $(A,B)$ twice, the fewest cycles that contain the word,
\begin{equation}\label{eq:tevocyc}
v=(A,B,A,B),
\end{equation}
with an edge on every slot, so that $Q=88$. Its edges on $B$ have to learn to act like $B$ itself, which an edge with its ancilla in $|+\rangle$ can do exactly. We train on random Hermitian contractions $A$ and $B$ on three qubits, $D=8$, at $t=1.5$, with the settings of Appendix~\ref{app:training}.

\subsubsection{The ceiling}\label{sec:tevoceiling}
We first build the ceiling, which here takes both of its forms. The construction assembles the target from known pieces, a register of a single qubit that applies the three slots in turn, with $B$ raw in the middle and on each side an edge that applies a time evolution through the Jacobi--Anger expansion~\cite{motlagh2024gqsp},
\begin{equation}\label{eq:jacobianger}
e^{-it\cos\theta}=\sum_{n=-\infty}^{\infty}(-i)^nJ_n(t)\,e^{in\theta},
\end{equation}
where $J_n$ are the Bessel functions of the first kind and $\cos\theta$ is an eigenvalue of $A$. Keeping the terms with $|n|\le\mu$ gives the two edges
\begin{equation}\label{eq:pminus}
p_\mp(\theta)=\sum_{n=-\mu}^{\mu}(\mp i)^nJ_n(t)\,e^{in\theta}\approx e^{\mp it\cos\theta},
\end{equation}
each built with at least $2\mu$ queries after dividing it by its largest size $c$, which is slightly above one. Each is a polynomial in $e^{i\theta}$ with powers from $-\mu$ to $\mu$, which an edge with $\mu$ inverse uses and its ancilla in $|+\rangle$ applies on every eigenvector of $A$, so $p_+(A)\approx e^{iAt}$ and $p_-(A)\approx e^{-iAt}$ are the two exponentials that the target puts on either side of $B$. The two series are complex conjugates of each other, so the block $p_+(A)\,B\,p_-(A)/c^2$ is already Hermitian, and with the scale $s=c^2$ the output is
\begin{equation}\label{eq:tevoconstr}
Y=p_+(A)\,B\,p_-(A)
\end{equation}
(Fig.~\ref{fig:tevoexp} in Appendix~\ref{sec:regconstruct}). Its error comes only from the dropped terms of the series, whose size $\eta_\mu$ falls faster than exponentially once $\mu$ exceeds $|t|/2$. On every eigenvalue, each edge differs from its exponential by at most $\eta_\mu$, the summed size of its dropped terms, so $p_\pm(A)=e^{\pm iAt}+\Delta_\pm$ with $\|\Delta_\pm\|\le\eta_\mu$. Then $Y-\mathcal T_t=\Delta_+Be^{-iAt}+e^{iAt}B\Delta_-+\Delta_+B\Delta_-$, and since $\|B\|\le1$, for inputs of any size
\begin{equation}\label{eq:tevoerr}
\big\|Y-\mathcal T_t(A,B)\big\|\le2\eta_\mu+\eta_\mu^2,\qquad \eta_\mu\le2\sum_{n>\mu}|J_n(t)| ,
\end{equation}
so accuracy $\varepsilon$ needs only $O(|t|+\log(1/\varepsilon))$ queries, as for a time evolution built from controlled queries~\cite{low2019qubitization,motlagh2024gqsp}, here on both sides of $B$, as in the block-encoding treatment of correlation functions~\cite{rall2020blockencodings}. The scale of the construction is essentially one, the smallest that any model of the target can have, since the target has the norm of $B$, which can be one, while the Hermitian part of a block is a contraction.

The trained ceiling, the same structured schedule with a two-qubit register, trained from random starts, is more accurate than the construction at the same number of queries. Its edges are not tied to the truncated series, which is only one choice among the polynomials of the same degree, although we have not tested whether this freedom is what lowers the error, and the trained ceiling pays for the lower error with a somewhat larger scale. We therefore compare the structure-free model with the trained ceiling.

\subsubsection{The structure-free model}\label{sec:tevo-sf}
\begin{figure}[!tbp]%
\centering
\includegraphics[width=\columnwidth]{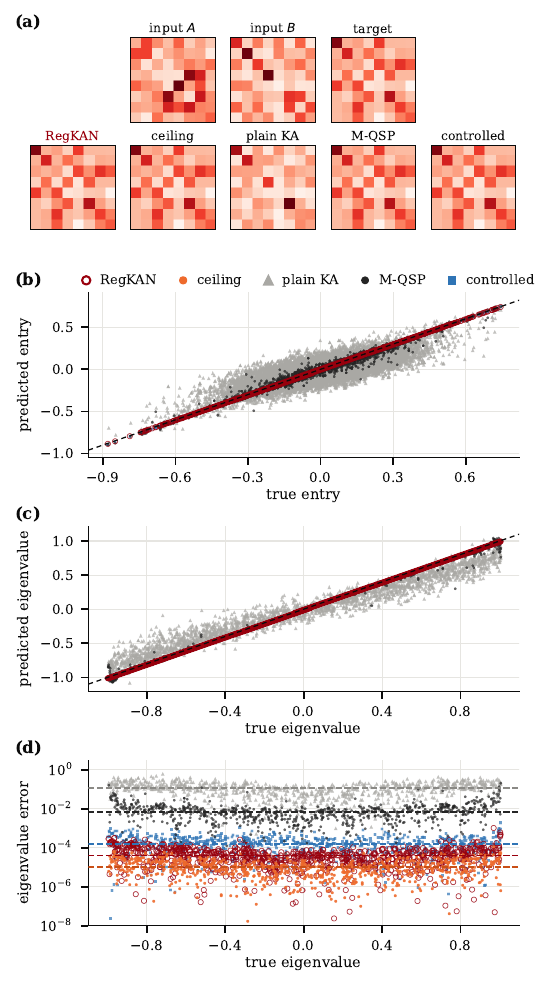}
\caption{All models on the time evolution, on the test pairs of random three-qubit inputs at $t=1.5$. RegKAN: the structure-free model on $(A,B,A,B)$ with an edge on every slot. Ceiling: the trained ceiling, the structured model on $(A,B,A)$ with $B$ raw. Plain KA, M-QSP and M-QSP with controlled uses (labelled controlled): the baselines, with the number of queries of RegKAN. Each model is shown at its start with the lowest validation error. (a) One test example, with the inputs $A$ and $B$ and the target (top row) and the outputs of the five models (bottom row), as maps of the size of every entry, with one colour scale for the target and the outputs. (b) Every predicted entry, real and imaginary parts, against the true entry; the dashed diagonal is a perfect prediction. (c) The eigenvalues of every output against those of the target, sorted and paired. (d) The size of the error of the eigenvalues on a logarithmic axis, for a random subset, the same for every model; dashed lines: the median of each model over all eigenvalues. In (b) and (c), the ceiling lies under RegKAN and is not drawn.}
\label{fig:tevofit}
\end{figure}

We now train the structure-free model on the schedule $(A,B,A,B)$, with an edge on every slot and a register of two qubits, one more than the target needs, which the model is not told. Figure~\ref{fig:tevofit} shows it next to the trained ceiling and the baselines. On a test example, in panel (a), its output and that of the ceiling cannot be told apart from the target. Over all test pairs, its eigenvalue errors, in panel (d), are a few times larger than those of the ceiling, and both grow towards the ends of the spectrum, those of the structure-free model more strongly. The model thus learns the time evolution without being told its word, from every start that we trained, at about twice the queries of the ceiling and a few times its error. Its scale lies somewhat above one, so it needs somewhat more measurement runs than the construction, and about as many as the trained ceiling, whose scale is also somewhat above one.

\begin{figure}[!tbp]
\centering
\includegraphics[width=\columnwidth]{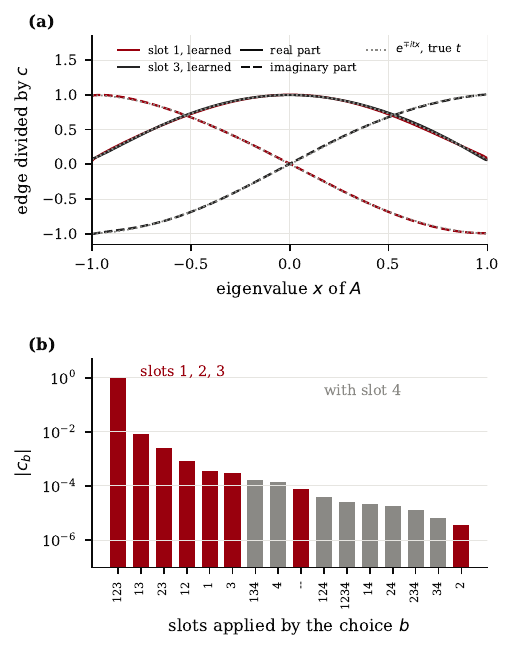}
\caption{What the structure-free model of Fig.~\ref{fig:tevofit} builds. (a) The learned edges of slot $1$ (red) and slot $3$ (black) against the eigenvalue $x$ of $A$, each divided by the constant of its best fit by $e^{\mp it'x}$, with the real part solid and the imaginary part dashed; the dotted grey curves are $e^{\mp itx}$ at the true time $t=1.5$, on which a perfect edge lies. (b) The size of the block coefficient $c_b$ of each of the sixteen choices $b$ of which slots to apply, sorted, labelled by the slots that the choice applies; red: choices without slot $4$, grey: choices with slot $4$.}
\label{fig:tevoreadout}
\end{figure}

We next look inside the trained model, which Fig.~\ref{fig:tevoreadout} shows. Its block is a sum over the choices of which of the four slots to apply, and in panel (b) almost all of the weight sits on one choice, the one that applies the first three slots, while every choice that applies the fourth slot is negligible, so the register has found the word $(A,B,A)$ and left the extra slot unused. Panel (a) shows what the edges of the first and the third slot learned. They are $e^{-iAt}$ and $e^{iAt}$ at the true time, in the order of the target, with the evolution forward in time applied first, while the edge on $B$ simply passes $B$ through. The model has therefore found the word, the direction of time and the time itself from data alone. The small weights on the choices that skip one of the three slots are not errors, since they act as a small multiple of the identity added to each edge, which the register uses to fine-tune the edges.

The read-out also gives a shorter schedule. Removing the unused fourth slot and making the slot of $B$ raw, since its edge only passes $B$ through, leaves exactly the structured schedule $(A,B,A)$, and retraining it, with the edges started from the learned ones, reaches the accuracy of the trained ceiling at the same number of queries. The price of not knowing the word, twice the queries and a few times the error, is therefore removed by pruning, from a model that was never told the word.

\subsubsection{Against plain KA}\label{sec:tevo-plainka}
We now compare the structure-free model with plain KA, which cannot make the time evolution at all, because its outputs do not change when every word is read backwards, while reading the target backwards turns it into the backward evolution. This statement becomes a floor on the error that we can evaluate on data. Every coefficient of a plain KA network is real, so conjugating every input conjugates its output, while conjugating the inputs of the target gives the conjugate of the backward evolution. On an input pair and on its conjugate, a plain KA network therefore has to approximate the forward and the backward evolution with one and the same output, and the best it can do is their average, the part of the target that does not change under reversal. On any set of input pairs that contains the conjugate of every pair, its relative error is therefore at least~(Appendix~\ref{sec:conjfloor})
\begin{equation}\label{eq:tevofloor}
\varepsilon_{\mathrm{floor}}=\left(\frac{\sum_n\|\mathcal T_t(A_n,B_n)-\mathcal T_{-t}(A_n,B_n)\|_F^2}{4\sum_n\|\mathcal T_t(A_n,B_n)\|_F^2}\right)^{1/2},
\end{equation}
whatever its depth, its size, its number of queries and its training, and our random inputs are drawn from a distribution that conjugation leaves unchanged, so that the floor holds on them up to sampling. Since $\mathcal T_t-\mathcal T_{-t}=2it[A,B]+O(t^3)$, the floor is, to first order in $t$, the size of the commutator $t[A,B]$ relative to $B$, the part of the target that no plain KA network can output, and on our random inputs it is $62\%$.

Training ends at this floor, since plain KA networks with the queries of the structure-free model, of depth zero and one and several widths, reach at best an error just above it, and Fig.~\ref{fig:tevofit} shows the best of them next to RegKAN. Its output stays close to the average of the forward and the backward evolution, whose eigenvalues are pulled towards zero, as panel (c) shows, while RegKAN lies on the diagonal, three orders of magnitude below the floor. Where plain KA comes close to its floor, it also pays with a scale that is orders of magnitude larger than that of RegKAN, and with it many more measurement runs.

\subsubsection{Against the quantum baselines}\label{sec:tevo-qsp}
Finally, we compare with the two quantum baselines, which on the time evolution isolate the value of controlled access. Figure~\ref{fig:tevofit}(d) shows that, at the same number of queries, the errors of the three models lie in separate bands, M-QSP far above RegKAN and M-QSP with controlled uses much closer to it.

M-QSP cannot skip a use, and the floor that this sets, which we met on the chain, here takes a sharp form. For an input whose eigenvalues are all $\pm1$, $S_A=\sqrt{I-A^2}=0$, so every use of $W(A)$ applies $A$ itself, whatever the state of its ancilla. On the inputs $A=\sigma^z\otimes I$ and $B=\sigma^x\otimes I$, every term of the block of M-QSP is therefore a multiple of $B^KA^KB^KA^K$, which for odd $K$ is $BABA=(\sigma^x\sigma^z)^2\otimes I=-I$, since $A^2=B^2=I$, and its output is a multiple of the identity whatever its angles and its scale. The target on these inputs,
\begin{equation}\label{eq:tevohard}
\mathcal T_t(\sigma^z\otimes I,\ \sigma^x\otimes I)=\big(\cos(2t)\,\sigma^x-\sin(2t)\,\sigma^y\big)\otimes I ,
\end{equation}
has no part along the identity, since it is traceless. Every multiple $cI$ is then at least as far from it as zero, $\|cI-\mathcal T_t\|_F^2=|c|^2D+\|\mathcal T_t\|_F^2$, so M-QSP makes a relative error of at least one on it at every number of queries, and the trained M-QSP models indeed return a multiple of the identity there. More generally, for any circuit whose uses of the inputs are all uncontrolled, the output on these inputs is proportional to a single Pauli matrix, while the target needs two, so an error remains on them whatever the training. A controlled use can also do nothing, so neither RegKAN nor the controlled baseline has this floor, and the construction makes the target on every input. Like the floors of the chain, this one bounds the error on a single input and not on the random test inputs, on which M-QSP still reaches an error of several percent.

The controlled baseline has controlled access but no register beyond its control qubit, and it builds every function of an input from consecutive uses of that input. It comes within a few times the error of RegKAN, with a somewhat smaller scale, and we have not isolated what accounts for the remaining gap.

\subsection{Second-order response: memory and order together}\label{sec:part-response}
Our third case study is the second-order response, which, as we show below, needs memory and order together. A system that evolves under a Hamiltonian $H$ receives two short pulses, generated by $A$ at time $0$ and by $B$ at time $t_1$, and we measure the observable $C$ at time $t_1+t_2$. The part of the measured signal that is linear in the strengths of both pulses is the expectation value of
\begin{equation}\label{eq:J3}
J_3=i^2\big[[C(t_1+t_2),B(t_1)],A\big],\qquad X(t)=e^{iHt}\,X\,e^{-iHt},
\end{equation}
the second-order response function~\cite{kubo1957,mukamel1995}, the quantity that two-dimensional spectroscopy measures~\cite{mukamel1995}. Probes that are controlled coherently also reach anticommutator and mixed-order correlators, which lie outside this response~\cite{dong2026probe}, but here we keep to the response itself. The delays $t_1$ and $t_2$ are set, and the model learns the map from the four inputs $(H,A,B,C)$ to the operator $J_3$.

The response needs order for the same reason as the time evolution, since reading every word backwards reverses both delays,
\begin{equation}\label{eq:J3rev}
\mathrm{rev}\big(J_3(t_1,t_2)\big)=J_3(-t_1,-t_2),
\end{equation}
so a plain KA network, whose outputs do not change under this reversal, cannot make it. It also needs memory, because it is not a single product. With $M=C(t_1+t_2)\,B(t_1)$, the inner commutator is $M-M^\dagger$, and
\begin{equation}\label{eq:J3words}
J_3=2\Herm\big(AM-MA\big),
\end{equation}
so the block has to hold two products, $AM$ and $-MA$, which differ in whether the pulse $A$ acts after or before $M$, while the Hermitian part supplies their adjoints. A register that applies every slot makes a single product, so two products need two branches and with them one auxiliary qubit.

The three functions of $H$ in $M$ are time evolutions over the delays, so we make them with the edges of the time evolution, the truncated Jacobi--Anger series
\begin{equation}\label{eq:ptau}
p_\tau(\theta)=\sum_{n=-\mu}^{\mu}i^nJ_n(\tau)\,e^{in\theta}\approx e^{i\tau\cos\theta}
\end{equation}
at the times $\tau=-t_1$, $-t_2$ and $t_1+t_2$. The structured schedule is the sandwich
\begin{equation}\label{eq:sandwich}
v=(A,H,B,H,C,H,A),
\end{equation}
whose two slots of $A$ enclose the slots that make $M$, so that its first six slots read $MA$ and its last six read $AM$, and no shorter schedule contains both. Its three slots of $H$ carry edges and its other slots are raw, which makes $Q=74$ at $K=11$. The structure-free model is not told the words, and its schedule repeats the cycle of the four inputs four times, the fewest cycles that contain the sandwich,
\begin{equation}\label{eq:respcyc}
v=(H,A,B,C)^4,
\end{equation}
with an edge on every slot, so that $Q=352$. We train on random Hermitian contractions on two qubits, $D=4$, with the delays $t_1=1$ and $t_2=0.5$.

From a random start, the four slots that read the same input are alike, so we start their edges differently. Every edge on $H$ starts as a time evolution at a time that is none of the delays of the target, and every other edge starts between the identity and its input, with a different mix for every slot. This start tells the edges on $H$ to begin as time evolutions, but it gives away neither the delays, nor the slots to apply, nor the words of the target.

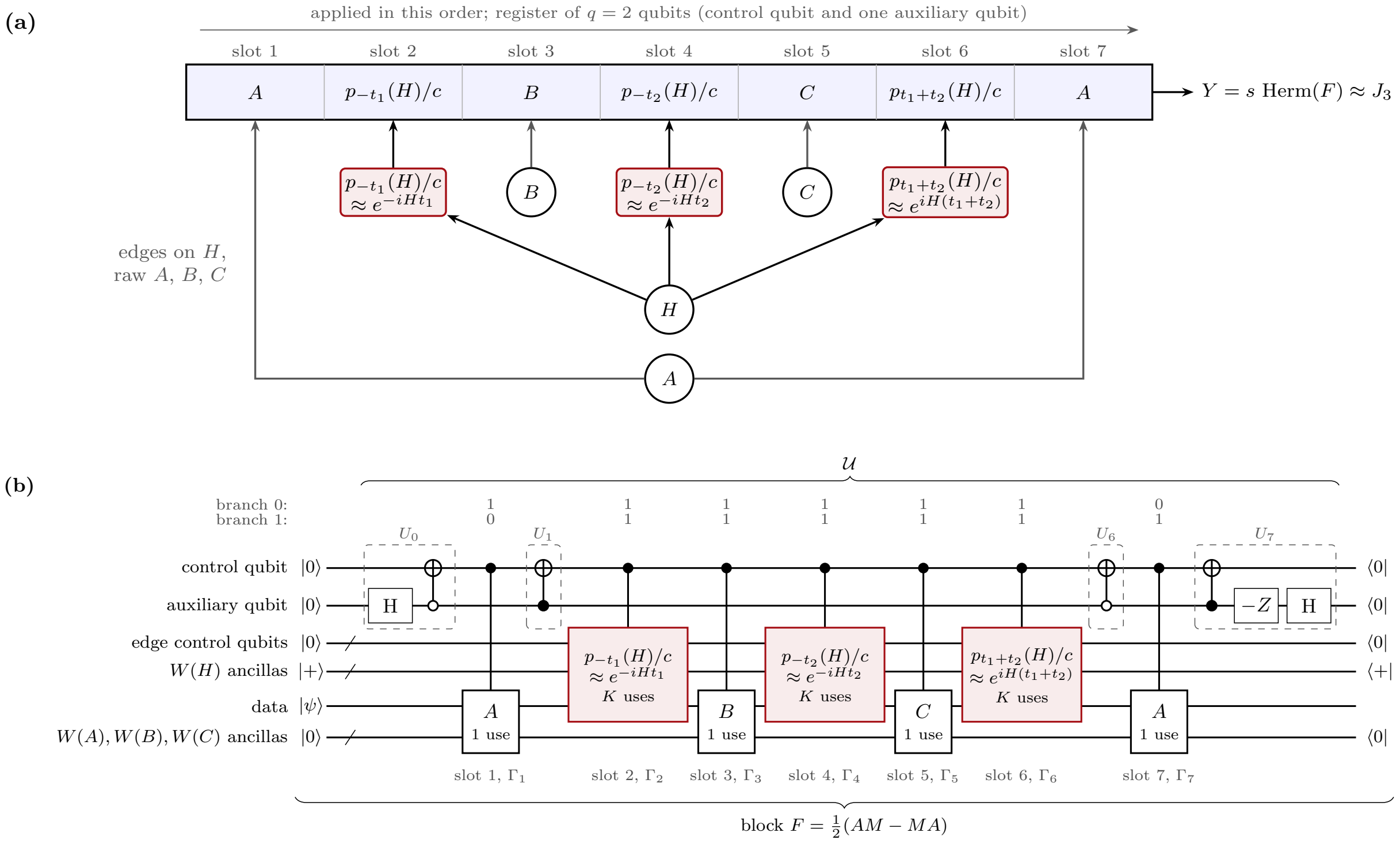
\begin{figure*}[tb]%
\centering
\resizebox{0.9\textwidth}{!}{%
\begin{tikzpicture}[font=\footnotesize,>={Stealth[length=1.7mm]}]
\node[font=\small\bfseries] at (-2.2,4.0) {(a)};
\draw[thick,fill=blue!5] (0.2,2.6) rectangle (14.2,3.4);
\foreach \x/\t in {1.2/{$A$},3.2/{$p_{-t_1}(H)/c$},5.2/{$B$},7.2/{$p_{-t_2}(H)/c$},9.2/{$C$},11.2/{$p_{t_1+t_2}(H)/c$},13.2/{$A$}}{\node at (\x,3.0) {\t};}
\foreach \x in {2.2,4.2,6.2,8.2,10.2,12.2}{\draw[gray!60] (\x,2.6)--(\x,3.4);}
\foreach \x/\s in {1.2/1,3.2/2,5.2/3,7.2/4,9.2/5,11.2/6,13.2/7}{\node[font=\scriptsize,text=gray!60!black] at (\x,3.6) {slot \s};}
\draw[->,gray!70!black] (0.4,3.9)--(14.0,3.9) node[midway,above,font=\scriptsize] {applied in this order; register of $q=2$ qubits (control qubit and one auxiliary qubit)};
\node[xin] (H) at (7.2,-0.15) {$H$};
\node[xin] (A) at (7.2,-1.15) {$A$};
\node[xin] (B) at (5.2,1.55) {$B$};
\node[xin] (C) at (9.2,1.55) {$C$};
\node[xedge,align=center] (e2) at (3.2,1.55) {$p_{-t_1}(H)/c$\\$\approx e^{-iHt_1}$};%
\node[xedge,align=center] (e4) at (7.2,1.55) {$p_{-t_2}(H)/c$\\$\approx e^{-iHt_2}$};
\node[xedge,align=center] (e6) at (11.2,1.55) {$p_{t_1+t_2}(H)/c$\\$\approx e^{iH(t_1+t_2)}$};
\draw[->,thick] (H)--(e2); \draw[->,thick] (H)--(e4); \draw[->,thick] (H)--(e6);
\draw[->,thick] (e2)--(3.2,2.6); \draw[->,thick] (e4)--(7.2,2.6); \draw[->,thick] (e6)--(11.2,2.6);
\draw[->,thick,gray!70!black] (B)--(5.2,2.6); \draw[->,thick,gray!70!black] (C)--(9.2,2.6);
\draw[->,thick,gray!70!black] (A.west)-|(1.2,2.6); \draw[->,thick,gray!70!black] (A.east)-|(13.2,2.6);
\node[anchor=east,align=right,text=gray!70!black] at (0.9,0.5) {edges on $H$,\\ raw $A$, $B$, $C$};
\node[anchor=west] (Y) at (14.8,3.0) {$Y=s\,\Herm(F)\approx J_3$};
\draw[->,thick] (14.2,3.0)--(Y);
\end{tikzpicture}}

\vspace{5mm}
\resizebox{0.9\textwidth}{!}{%
\begin{tikzpicture}[font=\small]
\node[font=\bfseries] at (-4.9,3.9) {(b)};
\draw[thick] (0,2.6)--(16.42,2.6); \node[anchor=east,font=\footnotesize] at (-0.5,2.6) {control qubit}; \node[font=\footnotesize] at (-0.24,2.6) {$|0\rangle$};
\node[font=\footnotesize,anchor=west] at (16.47,2.6) {$\langle0|$};
\draw[thick] (0,2.0)--(16.42,2.0); \node[anchor=east,font=\footnotesize] at (-0.5,2.0) {auxiliary qubit}; \node[font=\footnotesize] at (-0.24,2.0) {$|0\rangle$};
\node[font=\footnotesize,anchor=west] at (16.47,2.0) {$\langle0|$};
\draw[thick] (0,1.4)--(16.42,1.4); \node[anchor=east,font=\footnotesize] at (-0.5,1.4) {edge control qubits}; \node[font=\footnotesize] at (-0.24,1.4) {$|0\rangle$};
\node[font=\footnotesize,anchor=west] at (16.47,1.4) {$\langle0|$};
\draw[thick] (0,0.95)--(16.42,0.95); \node[anchor=east,font=\footnotesize] at (-0.5,0.95) {$W(H)$ ancillas}; \node[font=\footnotesize] at (-0.24,0.95) {$|+\rangle$};
\node[font=\footnotesize,anchor=west] at (16.47,0.95) {$\langle+|$};
\draw[thick] (0,0.4)--(16.42,0.4); \node[anchor=east,font=\footnotesize] at (-0.5,0.4) {data}; \node[font=\footnotesize] at (-0.24,0.4) {$|\psi\rangle$};
\draw[thick] (0,-0.1)--(16.42,-0.1); \node[anchor=east,font=\footnotesize] at (-0.5,-0.1) {$W(A),W(B),W(C)$ ancillas}; \node[font=\footnotesize] at (-0.24,-0.1) {$|0\rangle$};
\node[font=\footnotesize,anchor=west] at (16.47,-0.1) {$\langle0|$};
\draw (0.3,1.2799999999999998)--(0.46,1.52);
\draw (0.3,0.83)--(0.46,1.0699999999999998);
\draw (0.3,-0.22)--(0.46,0.01999999999999999);
\draw[gray!70!black,dashed,rounded corners=2pt] (0.60,1.63) rectangle (2.05,2.97);
\node[font=\scriptsize,text=gray!70!black] at (1.32,3.14) {$U_{0}$};
\node[xg] at (1.02,2.0) {$\mathrm{H}$};
\draw[thick] (1.70,2.73) -- (1.70,2.0); \draw[thick,fill=white] (1.70,2.6) circle (0.13); \draw[thick] (1.57,2.6)--(1.83,2.6); \draw[thick] (1.70,2.73)--(1.70,2.47); \draw[thick,fill=white] (1.70,2.0) circle (2.2pt);
\draw[thick] (2.62,2.6)--(2.62,0.65); \fill (2.62,2.6) circle (2.4pt);
\draw[thick,fill=white] (2.17,-0.35) rectangle (3.07,0.65);
\node[align=center] at (2.62,0.15) {$A$\\[-1pt]{\scriptsize $1$ use}};
\node[font=\scriptsize,text=gray!60!black] at (2.62,-0.72) {slot 1, $\Gamma_{1}$};
\node[font=\scriptsize,text=gray!60!black] at (2.62,3.62) {1}; \node[font=\scriptsize,text=gray!60!black] at (2.62,3.38) {0};
\draw[gray!70!black,dashed,rounded corners=2pt] (3.19,1.63) rectangle (3.74,2.97);
\node[font=\scriptsize,text=gray!70!black] at (3.46,3.14) {$U_{1}$};
\draw[thick] (3.46,2.73) -- (3.46,2.0); \draw[thick,fill=white] (3.46,2.6) circle (0.13); \draw[thick] (3.33,2.6)--(3.59,2.6); \draw[thick] (3.46,2.73)--(3.46,2.47); \draw[thick,fill=black] (3.46,2.0) circle (2.2pt);
\draw[thick] (4.81,2.6)--(4.81,1.65); \fill (4.81,2.6) circle (2.4pt);
\draw[thick,draw=edgecol,fill=edgecol!8] (3.86,0.15) rectangle (5.76,1.65);
\node[align=center,font=\footnotesize] at (4.81,0.9) {$p_{-t_1}(H)/c$\\$\approx e^{-iHt_1}$\\[-1pt]{\scriptsize $K$ uses}};
\node[font=\scriptsize,text=gray!60!black] at (4.81,-0.72) {slot 2, $\Gamma_{2}$};
\node[font=\scriptsize,text=gray!60!black] at (4.81,3.62) {1}; \node[font=\scriptsize,text=gray!60!black] at (4.81,3.38) {1};
\draw[thick] (6.38,2.6)--(6.38,0.65); \fill (6.38,2.6) circle (2.4pt);
\draw[thick,fill=white] (5.93,-0.35) rectangle (6.83,0.65);
\node[align=center] at (6.38,0.15) {$B$\\[-1pt]{\scriptsize $1$ use}};
\node[font=\scriptsize,text=gray!60!black] at (6.38,-0.72) {slot 3, $\Gamma_{3}$};
\node[font=\scriptsize,text=gray!60!black] at (6.38,3.62) {1}; \node[font=\scriptsize,text=gray!60!black] at (6.38,3.38) {1};
\draw[thick] (7.95,2.6)--(7.95,1.65); \fill (7.95,2.6) circle (2.4pt);
\draw[thick,draw=edgecol,fill=edgecol!8] (7.00,0.15) rectangle (8.90,1.65);
\node[align=center,font=\footnotesize] at (7.95,0.9) {$p_{-t_2}(H)/c$\\$\approx e^{-iHt_2}$\\[-1pt]{\scriptsize $K$ uses}};
\node[font=\scriptsize,text=gray!60!black] at (7.95,-0.72) {slot 4, $\Gamma_{4}$};
\node[font=\scriptsize,text=gray!60!black] at (7.95,3.62) {1}; \node[font=\scriptsize,text=gray!60!black] at (7.95,3.38) {1};
\draw[thick] (9.52,2.6)--(9.52,0.65); \fill (9.52,2.6) circle (2.4pt);
\draw[thick,fill=white] (9.07,-0.35) rectangle (9.97,0.65);
\node[align=center] at (9.52,0.15) {$C$\\[-1pt]{\scriptsize $1$ use}};
\node[font=\scriptsize,text=gray!60!black] at (9.52,-0.72) {slot 5, $\Gamma_{5}$};
\node[font=\scriptsize,text=gray!60!black] at (9.52,3.62) {1}; \node[font=\scriptsize,text=gray!60!black] at (9.52,3.38) {1};
\draw[thick] (11.09,2.6)--(11.09,1.65); \fill (11.09,2.6) circle (2.4pt);
\draw[thick,draw=edgecol,fill=edgecol!8] (10.14,0.15) rectangle (12.04,1.65);
\node[align=center,font=\footnotesize] at (11.09,0.9) {$p_{t_1+t_2}(H)/c$\\$\approx e^{iH(t_1+t_2)}$\\[-1pt]{\scriptsize $K$ uses}};
\node[font=\scriptsize,text=gray!60!black] at (11.09,-0.72) {slot 6, $\Gamma_{6}$};
\node[font=\scriptsize,text=gray!60!black] at (11.09,3.62) {1}; \node[font=\scriptsize,text=gray!60!black] at (11.09,3.38) {1};
\draw[gray!70!black,dashed,rounded corners=2pt] (12.16,1.63) rectangle (12.71,2.97);
\node[font=\scriptsize,text=gray!70!black] at (12.44,3.14) {$U_{6}$};
\draw[thick] (12.44,2.73) -- (12.44,2.0); \draw[thick,fill=white] (12.44,2.6) circle (0.13); \draw[thick] (12.30,2.6)--(12.57,2.6); \draw[thick] (12.44,2.73)--(12.44,2.47); \draw[thick,fill=white] (12.44,2.0) circle (2.2pt);
\draw[thick] (13.28,2.6)--(13.28,0.65); \fill (13.28,2.6) circle (2.4pt);
\draw[thick,fill=white] (12.83,-0.35) rectangle (13.73,0.65);
\node[align=center] at (13.28,0.15) {$A$\\[-1pt]{\scriptsize $1$ use}};
\node[font=\scriptsize,text=gray!60!black] at (13.28,-0.72) {slot 7, $\Gamma_{7}$};
\node[font=\scriptsize,text=gray!60!black] at (13.28,3.62) {0}; \node[font=\scriptsize,text=gray!60!black] at (13.28,3.38) {1};
\draw[gray!70!black,dashed,rounded corners=2pt] (13.85,1.63) rectangle (16.10,2.97);
\node[font=\scriptsize,text=gray!70!black] at (14.97,3.14) {$U_{7}$};
\draw[thick] (14.12,2.73) -- (14.12,2.0); \draw[thick,fill=white] (14.12,2.6) circle (0.13); \draw[thick] (13.99,2.6)--(14.25,2.6); \draw[thick] (14.12,2.73)--(14.12,2.47); \draw[thick,fill=black] (14.12,2.0) circle (2.2pt);
\node[xg] at (14.83,2.0) {$-Z$};
\node[xg] at (15.67,2.0) {$\mathrm{H}$};
\node[font=\scriptsize,text=gray!60!black,anchor=east] at (-0.5,3.62) {branch $0$:};
\node[font=\scriptsize,text=gray!60!black,anchor=east] at (-0.5,3.38) {branch $1$:};
\draw[decorate,decoration={brace,amplitude=4pt}] (0.55,3.92)--(16.15,3.92) node[midway,above=4pt,font=\footnotesize]{$\mathcal U$};
\draw[decorate,decoration={brace,amplitude=5pt,mirror}] (-0.5,-1.05)--(17.02,-1.05) node[midway,below=5pt,font=\footnotesize]{block $F=\tfrac12(AM-MA)$};
\end{tikzpicture}}
\caption{The construction of the second-order response $J_3$ on the sandwich. (a) The network. The Hamiltonian $H$ feeds three edges, in slots $2$, $4$ and $6$, the truncated Jacobi--Anger series of $e^{-iHt_1}$, $e^{-iHt_2}$ and $e^{iH(t_1+t_2)}$, each divided by its largest size $c$ on the unit circle, and the kicks $A$ (slots $1$ and $7$) and $B$ (slot $3$) and the observable $C$ (slot $5$) enter raw. The register takes the place of the summing node, and its block $F$ gives the output $Y=s\,\Herm(F)\approx J_3$. (b) The circuit, drawn as in Fig.~\ref{fig:regkan}(c), with the control qubit of the register, its one auxiliary qubit, the ancillas of the slots (slashed wires) and the data. The gates between two slots form one register unitary (dashed boxes). The Hadamard gate $\mathrm H$, not to be confused with the Hamiltonian $H$, splits the auxiliary qubit into the two branches $\beta=0,1$, and the $X$ gates on the control qubit, controlled by the auxiliary qubit (filled dot: when it is $|1\rangle$; open dot: when it is $|0\rangle$), set the control qubit to the bits printed above each slot, branch $0$ in the top row and branch $1$ in the bottom row. With $M=e^{iH(t_1+t_2)}Ce^{-iHt_2}Be^{-iHt_1}$, branch $0$ applies slots $1$ to $6$ and makes $MA$, and branch $1$ applies slots $2$ to $7$ and makes $AM$. The gate $-Z$ gives branch $0$ the phase $-1$, and the second Hadamard gate adds the two branches, so that $F=\tfrac12(AM-MA)$, whose Hermitian part is $J_3/4$.}
\label{fig:respexp}
\end{figure*}

\subsubsection{The ceiling}\label{sec:resp-ceiling}
We first build the ceiling, which here is the construction. The register runs two branches on the sandwich, one that applies the first six slots and makes $MA$, and one that applies the last six and makes $AM$, and with opposite phases its block is
\begin{equation}\label{eq:J3construct}
F=\tfrac12\big(AM-MA\big),\qquad 4\Herm(F)=J_3
\end{equation}
(Fig.~\ref{fig:respexp}). The two words share the three edges and the only slot of $C$, so one circuit runs both pairs of words that quantum algorithms for response functions usually estimate one at a time, each with its own Hadamard test~\cite{pedernales2014correlation,kharazi2025response,loaiza2025spectroscopy,flew2025spectroscopy}. With the truncated edges, every exponential in $M$ becomes its series, which turns $M$ into $\tilde M$, and the output is
\begin{equation}\label{eq:J3constrY}
Y=2\Herm\big(A\tilde M-\tilde MA\big).
\end{equation}

No register on the sandwich can do with less than this one auxiliary qubit. The observable $C$ enters only through its single slot, and as a function of $C$ the response is a sum of four products of the form $L\,C\,R$ that cannot be reduced to fewer, since the map from $C$ to $J_3$ has operator-Schmidt rank four~\cite{nielsen2003schmidt} on every test input. The register can pass the slot of $C$ only through its states with the control qubit on, half of its $2^q$ states, and with the Hermitian part this allows at most $2^q$ such products, so
\begin{equation}\label{eq:respmem}
q_{\min}=2\quad\text{on the sandwich},
\end{equation}
which the construction reaches. Its scale, four, is also the smallest that any model of the response can have, since $\|J_3\|$ can reach four while the Hermitian part of a block is a contraction. Its error comes only from the dropped terms of the three series, whose sizes $\eta_\tau$ fall faster than exponentially, as for the time evolution. Each exponential in $M$ is unitary and $\|B\|,\|C\|\le1$, so to first order in the $\eta_\tau$, $\|\tilde M-M\|\le\eta_{-t_1}+\eta_{-t_2}+\eta_{t_1+t_2}$, and $Y-J_3=2\Herm\big(A(\tilde M-M)-(\tilde M-M)A\big)$, with $\|A\|\le1$, multiplies this by at most four. To first order, for inputs of any size
\begin{equation}\label{eq:resperr}
\|Y-J_3\|\ \lesssim\ 4\big(\eta_{-t_1}+\eta_{-t_2}+\eta_{t_1+t_2}\big),
\end{equation}
so accuracy $\varepsilon$ needs only $O(t_1+t_2+\log(1/\varepsilon))$ queries. The trained ceiling, the same structured model trained from random starts, ends a few times less accurate than the construction and with a larger scale, so we compare the structure-free model with the construction.

\subsubsection{The structure-free model}\label{sec:resp-sf}
\begin{figure}[!tbp]%
\centering
\includegraphics[width=\columnwidth]{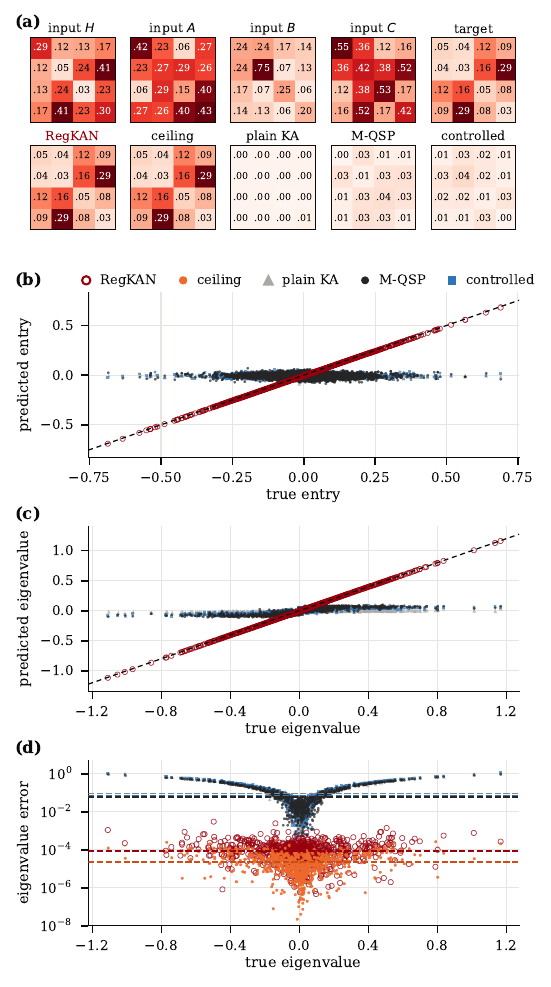}
\caption{All models on the second-order response, on the test tuples of four random $4\times4$ Hermitian inputs. RegKAN: the structure-free model on the cycle $(H,A,B,C)^4$ with an edge on every slot. Ceiling: the construction on the sandwich, with the truncated edges and without training. Plain KA, M-QSP and M-QSP with controlled uses (labelled controlled): the baselines, with the number of queries of RegKAN. Each trained model is shown at its start with the lowest validation error. (a) One test example, with the four inputs and the target (top row) and the outputs of the five models (bottom row), as maps of the size of every entry, with one colour scale for the target and the outputs. (b) Every predicted entry, real and imaginary parts, against the true entry; the dashed diagonal is a perfect prediction. (c) The eigenvalues of every output against those of the target, sorted and paired. (d) The size of the error of the eigenvalues on a logarithmic axis, for a random subset, the same for every model; dashed lines: the median of each model over all eigenvalues. In (b) and (c), the ceiling lies under RegKAN and is not drawn.}
\label{fig:respfit}
\end{figure}

We now train the structure-free model on the cycle $(H,A,B,C)^4$, which is told neither the words, nor the delays, nor which slots to apply. The response is harder to train than the time evolution, since the random starts spread much more widely, and only some of them find the response, while the others stop at errors of several percent. Figure~\ref{fig:respfit} shows the best start next to the construction and the baselines. On a test example its output cannot be told apart from the target, and over all test tuples its errors, in panel (d), are a few times larger than those of the construction, at about five times its queries. It does as well on larger inputs, and on these larger inputs with a fifth cycle most starts succeed. Its scale lies somewhat above four, the smallest possible, so it needs only somewhat more measurement runs than the construction.

\begin{figure}[!tbp]
\centering
\includegraphics[width=\columnwidth]{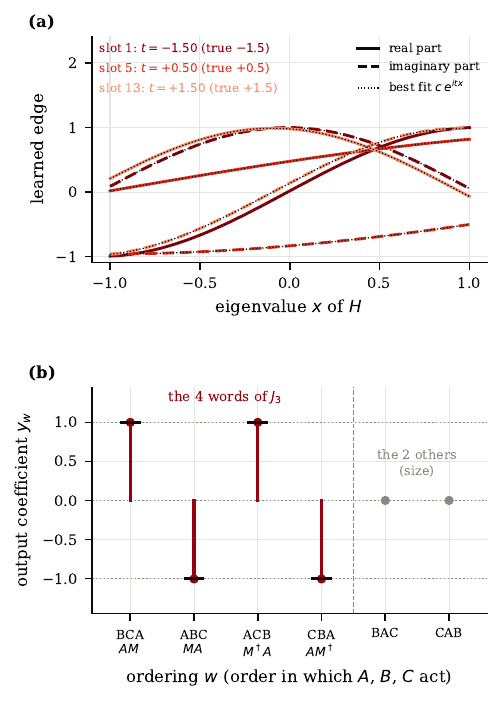}
\caption{What the structure-free model of Fig.~\ref{fig:respfit} builds. (a) The three edges on $H$ that are time evolutions, in slots $1$, $5$ and $13$, against the eigenvalue $x$ of $H$, with the real part solid and the imaginary part dashed, and the best fit by a time evolution dotted; the fitted times are printed with the times of the target that they match. (b) The output coefficient of every order $w$ in which $A$, $B$ and $C$ can each be applied once, labelled by the order in which they act. The terms of the block that apply $A$, $B$ and $C$ in the order $w$, with any edges on $H$ in between, are added up, paired with the adjoints of the terms of the reversed order, as the Hermitian part of the output does, and fitted with the word of $J_3$ in this order at the exact delays. Red: the four words of $J_3$, whose coefficients $\pm1$ are marked by black bars. Grey, right of the dashed line: the two orders that are not in the target, drawn at the size of their terms relative to $J_3$.}
\label{fig:respreadout}
\end{figure}

We next look inside the trained model, which Fig.~\ref{fig:respreadout} shows. Three of its four edges on $H$ have become time evolutions, at times that combine into the delays of the target, as panel (a) shows, and the slots of $A$, $B$ and $C$ that it uses pass their inputs through, while its fourth edge on $H$ is not a time evolution but still carries part of the output, so pruning keeps it. Collecting the terms of the block by the order in which they apply $A$, $B$ and $C$, panel (b) shows that the four words of $J_3$ come out with the coefficients $\pm1$ and the right signs, while the two orders that are not in the target vanish. The model has therefore found the words of the response, their order, their signs and the delays without being told any of them. It has, however, chosen a different pair of words from the one of the sandwich, since it applies $A$ only at the end of its schedule, so that its block holds $AM$ and $-AM^\dagger$, the other way of writing the response,
\begin{equation}\label{eq:J3Alast}
J_3=2\Herm\big(A\,[C(t_1+t_2),B(t_1)]\big).
\end{equation}

The read-out again gives a shorter schedule. Removing the slots that the model does not use, and making its remaining slots of $A$, $B$ and $C$ raw, leaves
\begin{equation}\label{eq:resppruned}
v=(H,C,H,B,H,C,H,A),
\end{equation}
the shortest schedule that holds the pair of words that the model chose, one slot longer than the sandwich, and retrained it becomes more accurate than the trained ceiling and close to the construction.

Finally, we ask what the start of the edges gives away. When the start times of the edges on $H$ are reversed or permuted along the cycle, or when the model is trained on other delays whose sum lies outside their range, it still finds the response, although from fewer starts when the start times are permuted. It does not find the response when the edges on $H$ do not start as time evolutions, or when their start times are spread over a narrower or a much wider range than the delays. What the model takes from the start is therefore only that the slots of $H$ evolve in time, on about the scale of the delays, while the delays themselves, the slots to apply and the words it finds by itself.

\subsubsection{Against plain KA}\label{sec:resp-plainka}
We now compare with plain KA, for which the conjugation argument of the time evolution carries over unchanged. Conjugating every input reverses both delays~(Appendix~\ref{sec:conjfloor}), so on any set of input tuples that contains the conjugate of every tuple, every plain KA network has at least the relative error
\begin{equation}\label{eq:respfloor}
\varepsilon_{\mathrm{floor}}=\left(\frac{\sum_n\big\|J_3(t_1,t_2)-J_3(-t_1,-t_2)\big\|_F^2}{4\sum_n\big\|J_3(t_1,t_2)\big\|_F^2}\right)^{1/2},
\end{equation}
the distance from the response to its part that does not change under reversal. At zero delays this floor vanishes, since the nested commutator is then its own reverse, so what the floor charges to plain KA is the time evolution inside the response and not the nested commutator itself. On our inputs it is about two thirds of the target.

Trained plain KA does even worse than its floor, since, as Fig.~\ref{fig:respfit} shows, the best plain KA network that we trained with the queries of the structure-free model returns almost zero on every tuple, which is the error of the zero output, well above the floor, while RegKAN lies on the diagonal. We trained plain KA networks only up to depth one at this number of queries, and we have not tested why they stay at the zero output rather than near their floor.

\subsubsection{Against the quantum baselines}\label{sec:resp-qsp}
We now compare with the two quantum baselines on the response. None of the floors of the chain carries over to the cycle, since the sign floor needs $A$, $B$ or $C$ to be $\pm I$, where the response vanishes, the floor from memory needs an input with a single slot, and the floor from missing backward uses needs uses in one direction only, while the controlled baseline here has both. The floor of the time evolution does carry over. On the inputs
\begin{equation}\label{eq:resphard}
H=I,\qquad A=C=\sigma^x\otimes I,\qquad B=\sigma^y\otimes I,
\end{equation}
whose eigenvalues are all $\pm1$, every uncontrolled use applies its input itself, so every term of the block of M-QSP is the same product of Pauli matrices, which is a multiple of the identity, while the response on these inputs, $J_3=4\,\sigma^y\otimes I$, has no part along the identity. M-QSP therefore makes an error of at least one on these inputs at every number of queries, and the trained models indeed return a multiple of the identity there, while RegKAN and the controlled baseline, which can skip a use, escape this floor.

Training goes further than the floor, since neither baseline learns the response at all. At the queries of the structure-free model, both stop at the error of the zero output and shrink their outputs towards zero, as plain KA does (Fig.~\ref{fig:respfit}), while RegKAN learns the response. The controlled baseline thus behaves differently on the three case studies. It fails on the chain, which needs memory, comes within a few times the error of RegKAN on the time evolution, which needs functions of the inputs but no memory, and learns nothing on the response, which needs both, even though RegKAN with its control qubit alone, which has no more memory than this baseline, reaches an error of several percent there. We have not tested what accounts for this.

\subsubsection{Memory}\label{sec:resp-memory}
Finally, we ask how much memory the structure-free model needs on the response. On the sandwich, one auxiliary qubit was necessary because $C$ and $B$ are each read once, but on the cycle every input is read in four slots, through edges, so that count does not decide. Differentiating the output with respect to $C$ at $C=0$, where every slot of $C$ applies a number, extends the count to such schedules~(Appendix~\ref{app:chainmem}), and for a schedule that reads $C$ in $n_C$ slots, raw or through edges, it gives
\begin{equation}\label{eq:respmemn}
n_C\,2^q\ \ge\ 4 .
\end{equation}
On the cycle, $n_C=4$, so the count allows a register of a single qubit, and training has to decide.

\begin{figure}[!tbp]
\centering
\includegraphics[width=\columnwidth]{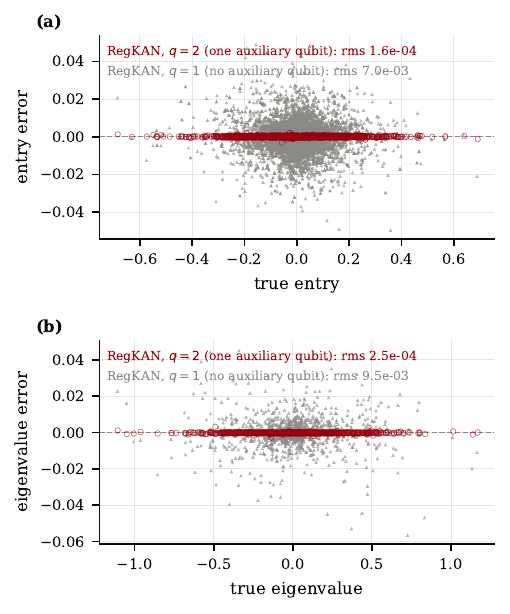}
\caption{Memory on the second-order response. The structure-free RegKAN on the cycle $(H,A,B,C)^4$ with a register of two qubits (red circles), the control qubit and one auxiliary qubit, and with the control qubit alone (grey triangles), with the same schedule, start of the edges and training, each at its finished start with the lowest validation error, on the test tuples of four random $4\times4$ Hermitian inputs. (a) The error of every entry, real and imaginary parts, against the true entry. (b) The error of every eigenvalue of the output against the true eigenvalue, with the eigenvalues sorted and paired with those of the target. The dashed line marks zero error, and the root-mean-square error of each model is printed in its colour.}
\label{fig:respmemory}
\end{figure}

We therefore trained the structure-free model with the control qubit alone and kept everything else unchanged. Figure~\ref{fig:respmemory} shows that with a single qubit the errors spread over several percent of the target, while with one auxiliary qubit added they are too small to see on the same scale. Every finished start with a single qubit stops at several percent or more, so at the same queries, schedule, start and training, the register with memory learns the response and the register without it does not. This does not show that one qubit cannot make the response on the cycle, which the count allows, but only that our training does not find such a model, whereas on the chain the cycle made the memory of the structured schedules unnecessary at three inputs.

\section{Conclusion}\label{sec:conclusion}
We have asked what a KA network can compute when its inputs are non-commuting operators, and what it takes to go further. The answer to the first question comes from the node. A plain KA network adds the outputs of its edges with real weights, so it forgets the order in which they act, and every output it makes is unchanged when its words are read backwards. The network therefore reaches exactly the Jordan algebra of its inputs and never outputs a commutator, and even the nested anticommutator chain, which it can reach, costs it a depth, a number of queries and a scale that grow quickly with the number of inputs.

RegKAN keeps the edges and replaces the node by a small quantum register that applies the edge outputs one after another, so that their order survives. What the register costs is memory, and we found how much on the structured schedules, $m-1$ register qubits for the chain of $m$ inputs and two register qubits, one of them auxiliary, for the second-order response, against a cost in queries and measurement runs that grows exponentially for plain KA. The time evolution needs no memory but needs order and controlled uses of the inputs, since circuits that cannot skip a use keep an error on some inputs that no training removes.

In the three case studies, the structure-free model, which is told neither the words of the target nor its times, learned the chain up to five inputs, the time evolution and the response, with fewer queries than plain KA needs, or where trained plain KA networks failed, while the quantum baselines either failed or, on the time evolution, stayed from several to a few hundred times less accurate. Its trained register and edges could also be read out. They revealed the words of each target, the direction of time, the time of the time evolution and the delays of the response, and removing the slots that the model did not use left short schedules that came close to the accuracy of the ceiling, the structured schedule itself on the time evolution and one a slot longer on the response. The register therefore does not only compute the target, it also exposes its structure.

The study has limits that point to the next steps. Our inputs act on two or three qubits, and our models were simulated exactly, without the statistical error of a finite number of measurement runs and without the noise of real hardware. Training is the main bottleneck, since on the response only some random starts succeed, and the memory that the structure-free schedules need, which our counting arguments leave open, was only probed by training. The floors that we proved for the quantum baselines hold on particular inputs or in the norm of formal words, and not for the test errors themselves. Larger inputs, labels measured with a finite number of runs, better training for longer registers, and targets beyond second order, such as higher-order response functions and out-of-time-order correlators, are natural next tests of whether a register that remembers the order of its inputs is what KA networks need on quantum data.

\begin{acknowledgments}
We thank Identity Quantum Computing for providing the computing hardware and for funding this work. Parts of the simulation and analysis code, and the editing of the manuscript, were carried out with the assistance of an AI model (Claude, Anthropic). The authors designed the study, checked all code, results and text, and take full responsibility for the content of this article.
\end{acknowledgments}

\section*{Data availability}
The simulation code, analysis scripts and data are available on GitHub~\cite{regkan_github} and Zenodo~\cite{regkan_zenodo}.

\appendix

\section{Further limits of plain KA networks}\label{app:limits}
This appendix collects the limits of plain KA networks that Sec.~\ref{sec:limits} states only briefly, and supports two of its other statements. We first show that reversal symmetry is not enough for a polynomial to be reachable, then describe exactly what one layer computes, and then give the grouping trees and the sign test behind the depth law. After that, we show that results proved for formulas carry over to $D\times D$ Hermitian matrices once $D$ is large enough, and that density-matrix inputs cost one more dimension. Finally, we derive the floor that reversal puts under the error of plain KA in two of the case studies.

To measure how much of the reversal-symmetric polynomials a network reaches, we count dimensions. For two inputs, the reversal-symmetric polynomials of length $L$ form a real vector space of dimension
\begin{equation}\label{eq:count}
\frac{2^L+2^{\lceil L/2\rceil}}{2},
\end{equation}
one for each pair $\{w,\mathrm{rev}(w)\}$ of words of length $L$, where a palindrome counts as a pair of one. We call each dimension a \emph{direction}, so that a network that reaches $75$ directions has outputs of that length that span a $75$-dimensional subspace. At length $8$, for example, there are $136$ reversal-symmetric directions.

\subsection{Reversal symmetry is not enough}\label{sec:reversal}%
\begin{figure}[tb]
\centering
\includegraphics[width=\columnwidth]{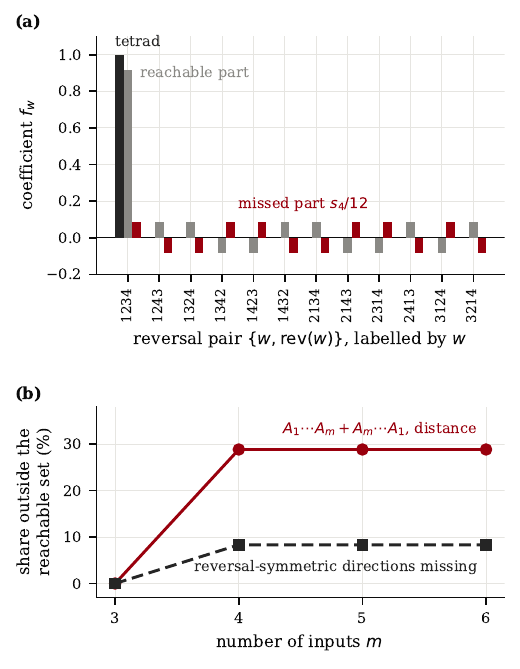}
\caption{The part of the tetrad $A_1A_2A_3A_4+A_4A_3A_2A_1$ that no plain KA network reaches, in the coefficients of the $24$ words of four inputs, taken as orthonormal. Since the Jordan algebra is multigraded, projecting the tetrad onto the multilinear part of the reachable set, the part made of words that use each input once, which fills $11$ of the $12$ reversal-symmetric directions, gives its exact distance from every plain KA output. (a) For each reversal pair $\{w,\mathrm{rev}(w)\}$, the coefficient $f_w$ of its words in the tetrad (black, nonzero only for $1234$), in its reachable part (grey) and in its missed part $s_4/12$ (red), which carries $1/12$ of the squared norm, a relative distance of $1/\sqrt{12}=28.9\%$. (b) Red circles, the relative distance of $A_1\cdots A_m+A_m\cdots A_1$ from the reachable set. Black squares, the share of the reversal-symmetric multilinear directions that no network reaches, $1/12=8.3\%$ from $m=4$ on.}
\label{fig:limtetrad}
\end{figure}

By Theorem~\ref{thm:ceiling}, every output of a plain KA network is reversal-symmetric, and we now ask whether, conversely, every reversal-symmetric polynomial is reachable. For two and for three inputs, the reachable set contains every reversal-symmetric polynomial~\cite{cohn1954,jacobson1968}, but from four inputs on, it is strictly smaller. A product of four inputs plus the same product read backwards is called a \emph{tetrad}, and the tetrad $A_1A_2A_3A_4+A_4A_3A_2A_1$ is the simplest polynomial that goes missing. It is reversal-symmetric, yet Cohn showed that it is not in the Jordan algebra of the inputs, so no plain KA network can output it. A recent criterion decides in general whether a polynomial lies in this algebra~\cite{mashurov2026}. We now find how far the tetrad lies from the reachable set, with the help of the standard polynomial $s_4$, the sum of the $24$ products of the four inputs, each with the sign of its permutation.
\begin{proposition}[The missing part of the tetrad]\label{prop:tetrad}%
For four inputs, in the coefficients of words, taken as orthonormal, the part of the tetrad $A_1A_2A_3A_4+A_4A_3A_2A_1$ outside the reachable set is $s_4/12$. This part carries $1/12$ of the squared norm of the tetrad, so no plain KA network comes closer to the tetrad than $1/\sqrt{12}\approx29\%$.
\end{proposition}
That the tetrad and $s_4/12$ differ by a Jordan polynomial also follows from the known fact that a tetrad changes sign, up to Jordan polynomials, when two of its inputs are swapped~\cite{voronin2010dialgebras}, and the proposition adds that this Jordan polynomial is the closest reachable output, which gives the distance. Figure~\ref{fig:limtetrad} shows the missing part for each pair of words.%

\subsection{One layer: what it sees}\label{sec:onelayer}
The reachable set describes networks of unlimited depth, but a network used in practice has a fixed depth. We now ask what one layer, a network of depth one, computes. For numbers, one layer already reaches every polynomial. For operators, it sees only the run profile of each word. The \emph{runs} of a word are its maximal stretches of one repeated input, so $AABAB$ has the runs $AA$, $B$, $A$, $B$, and its \emph{run profile} records, for each input, the multiset of its run lengths, in which repeats count but order does not. Thus $AABAB$, $ABAAB$, $BAABA$ and $BABAA$ all have the profile $A$-runs $\{2,1\}$, $B$-runs $\{1,1\}$, and one layer cannot tell them apart.

We now show why one layer sees only the run profile of each word. An inner sum has the form $X=c_0+\sum_{p,k}c_{p,k}A_p^k$ with real constants, and we call each power $A_p^k$ of an input a \emph{tile}. An outer edge raises inner sums to powers, and expanding such a power multiplies tiles in every order. For example, $(A^2+B)^2=A^4+(A^2B+BA^2)+B^2$, where the middle part holds both orderings of the tiles $A^2$ and $B$. To name such sums, we collect the tiles in a multiset $M=\{b_1,\dots,b_r\}$, a collection in which a tile may appear more than once, and we write $\Sym(M)$ for the sum of the products of its tiles over all distinct orderings, each counted once. The middle part of the example is thus $\Sym(\{A^2,B\})$, and with a repeated tile, $\Sym(\{A,A\})=A^2$. By Lemma~\ref{lem:Wh}, the outputs of one layer, of any width, form $W_1$, and expanding the powers of inner sums shows that $W_1$ is spanned exactly by the sums $\Sym(M)$, which gives the following result.%

\begin{theorem}[One layer]\label{thm:onelayer}%
Every output $f$ of a one-layer network, of any width, gives the same coefficient, $f_w=f_{w'}$, to any two words $w$ and $w'$ with the same run profile. Conversely, every polynomial with this property is the output of some one-layer network.
\end{theorem}

By Theorem~\ref{thm:onelayer}, counting what one layer reaches means counting run profiles, and comparing this count with the size of the reachable set gives the following result.
\begin{corollary}[One layer misses most of the reachable set]\label{cor:onelayer-gap}%
For two inputs, the fraction of the reachable set that one layer reaches at length $L$ tends to zero as $L$ grows. The dimension of the one-layer outputs at length $L$ is the number of run profiles of length $L$, which grows more slowly than any exponential in $L$. The reachable set consists of all reversal-symmetric polynomials, whose dimension at length $L$ grows like $2^{L-1}$.
\end{corollary}

\begin{figure}[tb]
\centering
\includegraphics[width=\columnwidth]{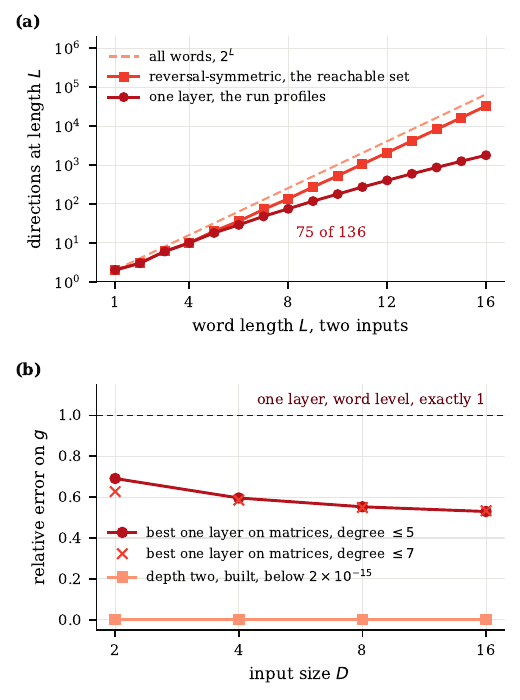}
\caption{(a) The number of directions at word length $L$ for two inputs, on a logarithmic axis. Dark red circles, the directions that one layer reaches, the number of run profiles, which agrees with the exact ranks of the one-layer outputs at $L=4$ to $13$. Red squares, the reversal-symmetric directions, which for two inputs are the reachable set. Light red dashed line, all $2^L$ words. (b) The relative error of the best one-layer output on the target $g=(AABAB+BABAA)-(ABAAB+BAABA)$ against the input size $D$. In the coefficients of words it is exactly $1$ (dashed line). On random Hermitian contractions, the least-squares fit over all one-layer outputs of degree at most $5$ (circles) or $7$ (crosses) keeps $0.69$ to $0.53$ from $D=2$ to $16$, while a depth-two network built from Jordan products of one-layer outputs (light red squares) makes $g$ to below $2\times10^{-15}$.}
\label{fig:limonelayer}
\end{figure}

The share of the reachable set that one layer misses grows quickly with the length. For two inputs at lengths $5$ to $8$, one layer reaches $18$, $29$, $48$ and $75$ directions, out of $20$, $36$, $72$ and $136$ reversal-symmetric ones, and at length $16$ it reaches $1786$ of $32896$ [Fig.~\ref{fig:limonelayer}(a)]. Every one-layer output misses the target $g=(AABAB+BABAA)-(ABAAB+BAABA)$, which only the order of the runs tells apart, entirely in the coefficients of words, while a network of depth two makes it exactly. On matrices, where different words are not orthogonal, the best one-layer output still keeps an error of about $53\%$ at $D=16$ [Fig.~\ref{fig:limonelayer}(b)]. For linear edges, the theorem reduces to the fact that powers of linear combinations of the inputs span all symmetrized products, which underlies non-commutative Waring decompositions~\cite{evert2021waring}, and it extends this fact to polynomial edges, where tiles of one input can merge.

\subsection{Grouping trees and the sign test}\label{sec:trees}
We now give the two lemmas behind the depth law, Theorem~\ref{thm:depthlaw}. We first describe what a network of depth $h$ builds, in the language of trees, and then find a sign test that every shallower network passes and the chain fails. As in Sec.~\ref{sec:depthlaw}, we look only at the multilinear part of a polynomial.

A grouping tree records which inputs a word keeps next to each other, as the brackets of a nested product do. In $\{A_3,\{A_2,A_1\}\}$, for instance, the inner bracket keeps $A_1$ and $A_2$ together, and the outer one adds $A_3$ at either end.

\begin{definition}[Grouping tree]\label{def:tree}%
A \emph{grouping tree} is a rooted tree whose leaves are the inputs, each appearing once, and whose internal vertices each have at least two children. A word \emph{respects} the tree if, for every internal vertex, the leaves below it occupy consecutive positions in the word, where the children of a vertex may appear in any order. The \emph{element} of the tree, $\mathbf 1_T$, is the sum of all words that respect it. The \emph{leaf depth} of a leaf is the number of internal vertices above it, and the \emph{height} of the tree is the largest leaf depth.
\end{definition}

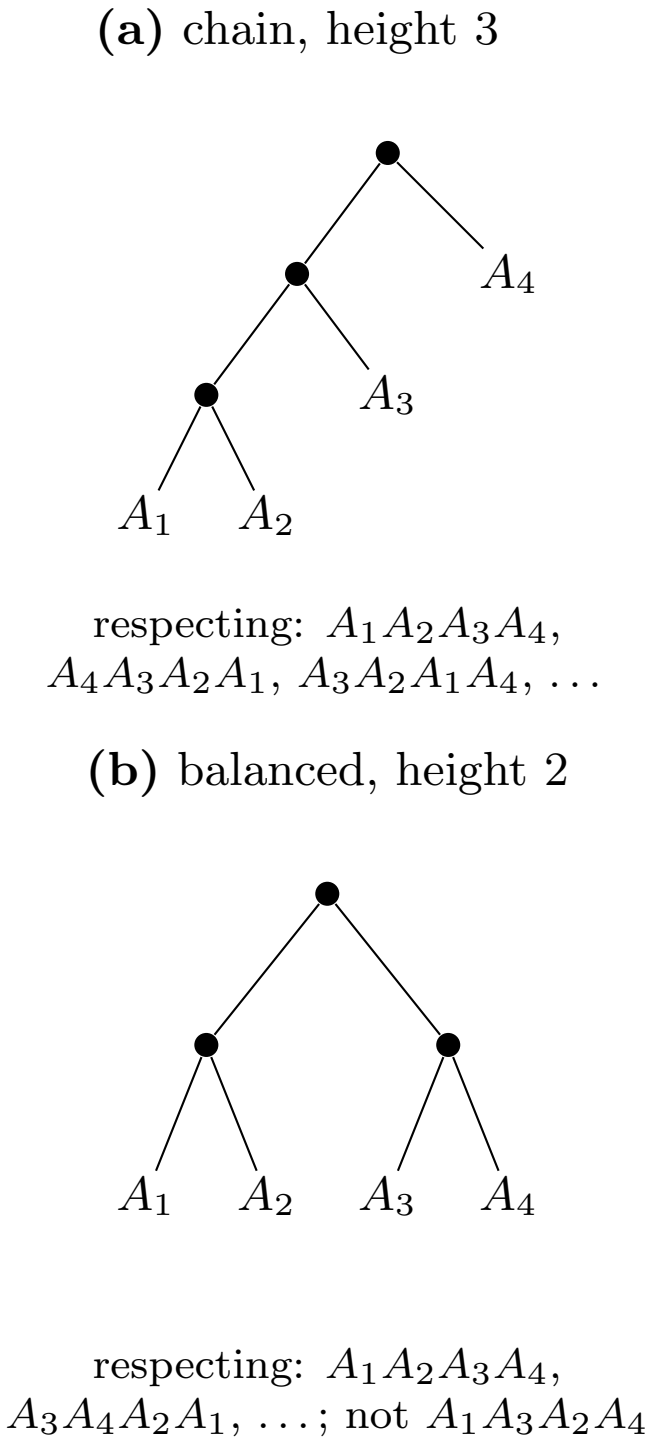
\begin{figure}[tb]
\centering
\begin{tikzpicture}[font=\small,
  int/.style={circle,fill=black,inner sep=1.6pt},
  lf/.style={inner sep=1pt},
  level distance=9mm]
\begin{scope}
\node at (1.0,1.2) {\textbf{(a)} chain, height $3$};
\node[int] (r) at (1.6,0.4) {};
\node[int] (u) at (1.0,-0.4) {};
\node[int] (v) at (0.4,-1.2) {};
\node[lf] (a1) at (0,-2.0) {$A_1$}; \node[lf] (a2) at (0.8,-2.0) {$A_2$};
\node[lf] (a3) at (1.6,-1.2) {$A_3$}; \node[lf] (a4) at (2.4,-0.4) {$A_4$};
\draw (r)--(u); \draw (r)--(a4); \draw (u)--(v); \draw (u)--(a3); \draw (v)--(a1); \draw (v)--(a2);
\node[font=\footnotesize,align=center] at (1.2,-2.9) {respecting: $A_1A_2A_3A_4$,\\ $A_4A_3A_2A_1$, $A_3A_2A_1A_4$, \dots};
\end{scope}
\begin{scope}[yshift=-4.9cm]%
\node at (1.2,1.2) {\textbf{(b)} balanced, height $2$};
\node[int] (R) at (1.2,0.4) {};
\node[int] (L) at (0.4,-0.6) {}; \node[int] (Q) at (2.0,-0.6) {};
\node[lf] (b1) at (0,-1.6) {$A_1$}; \node[lf] (b2) at (0.8,-1.6) {$A_2$};
\node[lf] (b3) at (1.6,-1.6) {$A_3$}; \node[lf] (b4) at (2.4,-1.6) {$A_4$};
\draw (R)--(L); \draw (R)--(Q); \draw (L)--(b1); \draw (L)--(b2); \draw (Q)--(b3); \draw (Q)--(b4);
\node[font=\footnotesize,align=center] at (1.2,-2.9) {respecting: $A_1A_2A_3A_4$,\\ $A_3A_4A_2A_1$, \dots; not $A_1A_3A_2A_4$};
\end{scope}
\end{tikzpicture}
\caption{Two grouping trees on four inputs. A word respects a tree if the leaves under each internal vertex (black dot) stay next to each other. The chain (a) has height $3$, and the balanced tree (b) has height $2$, so depth $2$ builds (b) but not (a).}
\label{fig:trees}
\end{figure}

A binary tree whose internal vertices form a single path, so that it adds one leaf per level, is a \emph{chain}, and \emph{the} chain on $A_1,\dots,A_m$ starts from $A_1$ and $A_2$ and adds the other inputs in order. Its element is the nested anticommutator $C_m$ of Eq.~\eqref{eq:chain}. Every word that respects the chain appears in $C_m$ with coefficient $1$, so $C_m=\mathbf 1_T$, and the chain has height $m-1$, the largest possible (Fig.~\ref{fig:trees}). For three inputs, the words $A_1A_3A_2$ and $A_2A_3A_1$ do not respect the chain, and its height is $2$.

\begin{lemma}[Depth builds grouping trees]\label{lem:trees}%
At any width, the multilinear outputs of networks of depth $h$ are exactly the linear combinations of the elements $\mathbf 1_T$ of grouping trees of height at most $h$.
\end{lemma}

To separate the chain from the shallower trees, we use the sign $\mathrm{sgn}(w)$ of a word, $+1$ or $-1$ according to whether an even or odd number of swaps of neighbouring factors sorts it into $A_1A_2\cdots A_m$, and the standard unit vectors $e_1,\dots,e_m$ of $\R^m$. The \emph{signed first-factor statistic} of a multilinear polynomial $f$ is
\begin{equation}\label{eq:psi}
\Psi(f)=\sum_w f_w\,\mathrm{sgn}(w)\,e_{\text{first factor of }w}.
\end{equation}

The sign test separates the chain from every other tree.
\begin{lemma}[The sign test detects only chains]\label{lem:psi}%
If $T$ is a grouping tree on $m\ge2$ inputs that is not a chain, then $\Psi(\mathbf 1_T)=0$. If $T$ is a chain, and $A_i$ and $A_j$ are the two inputs that it groups first, then $\Psi(\mathbf 1_T)=\pm(e_i-e_j)$, which is not zero.
\end{lemma}

Together, Lemmas~\ref{lem:trees} and~\ref{lem:psi} give the general form of the depth law.
\begin{theorem}[Depth law, general form]\label{thm:depthlaw-general}
Let $m\ge2$ non-commuting inputs be given. No network of depth at most $m-2$, of any width, outputs a polynomial whose multilinear part $g$ has $\Psi(g)\neq0$, so in particular no such network outputs the chain $C_m$.
\end{theorem}

Exact formal ranks confirm the depth law for $m=3$ to $6$ (Table~\ref{tab:depthlaw}). With $m=4$, for instance, depth $2$ reaches only $8$ of the $11$ directions of the reachable set at any width.

\begin{table}[tb]
\centering
\caption{How many multilinear directions networks on $m$ inputs reach. The middle columns count the directions reached at depth $h$, at any width. The column ``any depth'' counts the reachable set, the directions reached by networks of unlimited depth. Bold marks the first depth that reaches all of them, $h=m-1$, after which more depth adds nothing (dashes). The last column counts all $m!/2$ reversal-symmetric directions, which from $m=4$ on are more than any network reaches. The entries are exact ranks, computed from all grouping trees ($4$, $26$, $236$ and $2752$ trees for $m=3$ to $6$).}
\label{tab:depthlaw}
\begin{tabular}{cccccccc}%
\toprule
 & \multicolumn{5}{c}{reached at depth} & reached at & reversal-\\
\cmidrule(lr){2-6}
$m$ & $h=1$ & $h=2$ & $h=3$ & $h=4$ & $h=5$ & any depth & symmetric\\
\midrule
3 & 1 & \textbf{3} & -- & -- & -- & 3 & 3\\
4 & 1 & 8 & \textbf{11} & -- & -- & 11 & 12\\
5 & 1 & 29 & 51 & \textbf{55} & -- & 55 & 60\\
6 & 1 & 122 & 287 & 325 & \textbf{330} & 330 & 360\\
\bottomrule
\end{tabular}
\end{table}

\subsection{From formulas to matrices}\label{sec:finiteD}
The limits of plain KA networks are proved for polynomials in non-commuting symbols, and they carry over to matrices because of a classical result. A nonzero polynomial of degree $L<2D$ does not vanish on any nonempty open set of tuples of $D\times D$ Hermitian matrices, that is, $D\times D$ matrices satisfy no \emph{polynomial identity}, a nonzero polynomial that vanishes on all of them, of degree below $2D$~\cite{rowen1980polynomial,drensky2000free,giambruno2005polynomial}. The bound is sharp, since by the Amitsur--Levitzki theorem the standard polynomial of $2D$ inputs vanishes on all $D\times D$ matrices~\cite{amitsur1950}.

The core of the argument is the case of a multilinear polynomial. Let $e_{ij}$ be the matrix unit, with entry $1$ in row $i$ and column $j$ and zeros elsewhere. A product of matrix units is nonzero only if the column of each factor equals the row of the next, so the staircase
\begin{equation}\label{lem:staircase}
e_{11}\,e_{12}\,e_{22}\,e_{23}\,e_{33}\cdots=e_{1k}
\end{equation}
is nonzero in this order and zero in every other order. After relabelling the inputs, some word $A_1A_2\cdots A_L$ has a nonzero coefficient $c$, and putting the $L$ factors of the staircase in place of $A_1,\dots,A_L$ therefore gives $c\,e_{1k}\neq0$. The staircase of $L$ factors ends at the index $k=\lfloor L/2\rfloor+1$, so it fits into $D\times D$ matrices exactly when $L<2D$.

A general polynomial reduces to this case in three moves. If it vanishes on an open set of Hermitian tuples, it vanishes on all complex tuples, since in a basis of $D^2$ Hermitian matrices its entries are polynomials in the coefficients of the inputs. Rescaling each input $A_p$ by a number $t_p$ then separates its parts of each multidegree, and the standard linearization turns a nonzero part into a nonzero multilinear polynomial of the same degree~\cite{giambruno2005polynomial}.

For a network output $F$ that equals a target $T$ on an open set of Hermitian $D\times D$ tuples, the same moves show that each part of $F-T$ of fixed multidegree vanishes on all matrices. Each such part of $F$ is again an output of the same depth, since the outputs of each depth contain these parts of their elements. A part of $T$ of length $L$ that no network of depth $h$ outputs as a formula therefore stays out of reach on matrices as soon as $2D>L$. For the depth law, the multilinear part of the chain has length $m$, which gives $D\ge\lfloor m/2\rfloor+1$, and two qubits, $D=4$, already carry every result about words of length up to $7$.

The open sets also express that the inputs satisfy no special relations. If instead the real span $\mathfrak g$ of the inputs is closed under $i[\cdot,\cdot]$, as for the spin operators, with $i[J_x,J_y]=-J_z$ and its cyclic versions, one layer with linear edges reaches every Hermitian polynomial in the inputs. Two neighbouring factors in $\mathfrak g$ can then be exchanged at the price of a shorter product,
\begin{equation}\label{rem:lie}
XY=YX-i\,\big(i[X,Y]\big),\qquad X,\ Y,\ i[X,Y]\in\mathfrak g ,
\end{equation}
so a product $Y_1\cdots Y_k$ of elements of $\mathfrak g$ equals its average over all orders, $\Symall(Y_1,\dots,Y_k)/k!$, plus a complex combination of products of $k-1$ elements. By induction on $k$, every polynomial in the inputs is a complex combination of such symmetrized products. By polarization, each of them is a real combination of the powers $(\sum_{i\in S}Y_i)^k$ over subsets $S$ of the factors, which are one-layer outputs with linear inner edges. A Hermitian polynomial $\sum_jc_jH_j$ of such outputs $H_j$ equals $\sum_j\mathrm{Re}(c_j)\,H_j$, which is again a one-layer output. The limits therefore concern inputs without such relations, such as generic density matrices or generic terms of a Hamiltonian.

\subsection{Density matrices}\label{sec:density}
Many quantum inputs are states, and the depth law holds for $D\times D$ density matrices as soon as $D\ge\lfloor m/2\rfloor+2$, one dimension more than for Hermitian inputs. The argument for Hermitian inputs does not apply directly, because density matrices have trace one, so they do not form an open set of Hermitian matrices and cannot be rescaled. The extra dimension absorbs this condition, and we remove it by placing a Hermitian $(D-1)\times(D-1)$ matrix $A_p$, scaled by a real number $t_p$, inside a matrix of trace one,
\begin{equation}\label{thm:density}
\rho_p=\begin{pmatrix}t_pA_p&0\\0&1-t_p\Tr A_p\end{pmatrix},
\end{equation}
which is a density matrix when $A_p$ is positive definite and $0<t_p<1/\Tr A_p$. Sums, products and functions of the eigenvalues act on each block separately, so the top-left block of a network output $F$, or of a polynomial target $T$, is its value at $(t_1A_1,\dots,t_mA_m)$.

Suppose that $F$ equals $T$ on a nonempty set of density-matrix tuples that is open within the density matrices. The full-rank density matrices lie arbitrarily close to every density matrix, and they form an open set within the trace-one Hermitian matrices, which form a shifted linear space. A polynomial that vanishes on an open subset of such a space vanishes on all of it, so $F$ and $T$ agree on every tuple of the block form, for all real $t_p$ and all Hermitian $A_p$, with no positivity needed. Comparing the top-left blocks and the coefficients of each monomial in the $t_p$ shows that each part of $F$ of fixed multidegree equals that of $T$ on Hermitian $(D-1)\times(D-1)$ matrices, and hence as a formula once $2(D-1)$ exceeds its length. For the multilinear part of the chain, of length $m$, this gives $D\ge\lfloor m/2\rfloor+2$, so the chain on six density matrices needs depth $5$ from $D=5$ on, which three qubits provide.

\subsection{A floor for targets that reversal changes}\label{sec:conjfloor}
The time evolution and the second-order response change when every word is read backwards, so no plain KA network makes them. We now derive the floor under the error that Secs.~\ref{sec:tevo-plainka} and~\ref{sec:resp-plainka} evaluate on the test data.

For the time evolution, conjugating the inputs of a plain KA network with output $Y$, and of the target, gives
\begin{equation}\label{eq:pkaconj}
Y(A^*,B^*)=Y(A,B)^*,\quad \mathcal T_t(A^*,B^*)=\mathcal T_{-t}(A,B)^* ,
\end{equation}
because every coefficient of the network is real. Since conjugation changes no norm, the errors on a pair and on its conjugate are $\|Y-\mathcal T_t\|_F$ and $\|Y-\mathcal T_{-t}\|_F$, with $Y=Y(A,B)$, and
\begin{equation}\label{eq:parallelogram}
\begin{aligned}
&\|Y-\mathcal T_t\|_F^2+\|Y-\mathcal T_{-t}\|_F^2\\
&\quad=2\big\|Y-\tfrac12(\mathcal T_t+\mathcal T_{-t})\big\|_F^2+\tfrac12\|\mathcal T_t-\mathcal T_{-t}\|_F^2,
\end{aligned}
\end{equation}
so the two keep at least half the squared difference, a quarter per tuple. Adding this up over a set of input pairs that contains the conjugate of every pair, and dividing by the squared size of the targets, gives the floor of Eq.~\eqref{eq:tevofloor}.

For the response, conjugating every input reverses both delays,
\begin{equation}\label{eq:J3conj}
J_3(t_1,t_2)\big|_{H^*,A^*,B^*,C^*}=\Big(J_3(-t_1,-t_2)\big|_{H,A,B,C}\Big)^* ,
\end{equation}
and the same steps give the floor of Eq.~\eqref{eq:respfloor}.

\section{The cost of the chain as a plain KA circuit}\label{sec:queries}
We now ask what the depth law costs on a circuit. Building the chain layer by layer uses its innermost input $2^{m-1}$ times, while a circuit that applies the inputs in order uses them only $2m-1$ times in total, and we prove that no plain KA construction avoids this gap. Throughout, we count the uses of the inputs by one circuit.

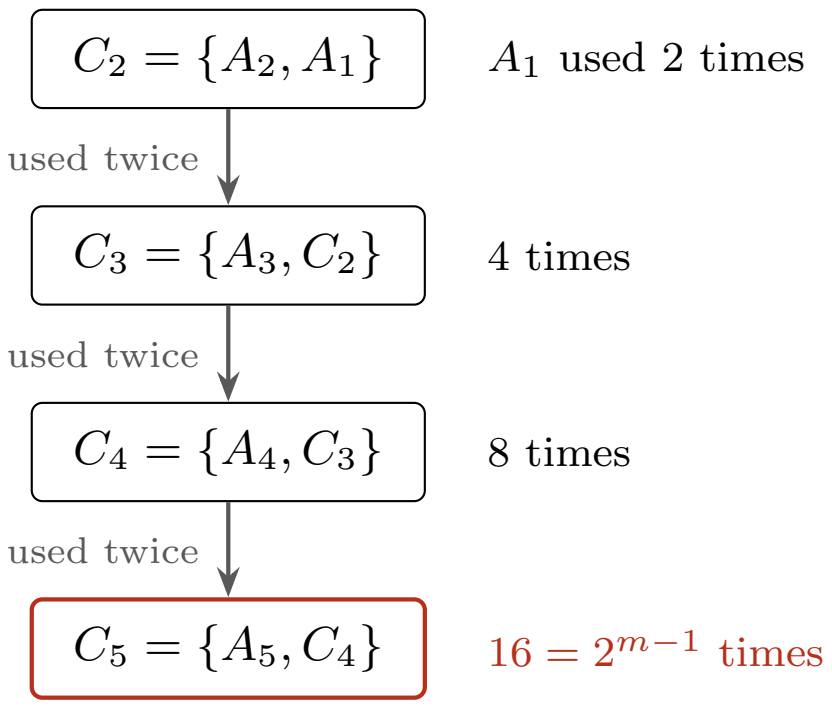
\begin{figure}[tb]
\centering
\begin{tikzpicture}[font=\small,>={Stealth[length=2mm]},
  lv/.style={draw,rounded corners=2pt,minimum width=26mm,minimum height=6.5mm},
  e/.style={->,thick,gray!70!black}]
\node[lv] (l1) at (0,0) {$C_2=\{A_2,A_1\}$};
\node[lv] (l2) at (0,-1.3) {$C_3=\{A_3,C_2\}$};
\node[lv] (l3) at (0,-2.6) {$C_4=\{A_4,C_3\}$};
\node[lv,draw=BrickRed,thick] (l4) at (0,-3.9) {$C_5=\{A_5,C_4\}$};
\draw[e] (l1)--node[left=2pt,font=\scriptsize]{used twice}(l2);
\draw[e] (l2)--node[left=2pt,font=\scriptsize]{used twice}(l3);
\draw[e] (l3)--node[left=2pt,font=\scriptsize]{used twice}(l4);
\node[font=\footnotesize,anchor=west] at (1.6,0) {$A_1$ used $2$ times};
\node[font=\footnotesize,anchor=west] at (1.6,-1.3) {$4$ times};
\node[font=\footnotesize,anchor=west] at (1.6,-2.6) {$8$ times};
\node[font=\footnotesize,anchor=west,text=BrickRed] at (1.6,-3.9) {$16=2^{m-1}$ times};
\end{tikzpicture}
\caption{The doubling of the uses of the innermost input $A_1$ when the chain is built the KA way, for $m=5$. Each box is one layer, and each arrow means that the next layer builds its anticommutator by squaring, which uses the previous result twice. Since unknown quantum data cannot be copied, each use needs fresh calls to the inputs, and the uses of $A_1$ double at every layer, up to $2^{m-1}=16$ at the output $C_5$ (red).}
\label{fig:doubling}
\end{figure}

We first build the chain the KA way, from sums and squares, with one anticommutator per layer. At layer $k$, we use
\[
\{X,Y\}=2\Big(\frac{X+Y}{2}\Big)^2-2\Big(\frac{X-Y}{2}\Big)^2
\]
with $X=C_{k-1}/\alpha_{k-1}$ and $Y=A_k$, both contractions. {Each square then has subnormalization $1$, and combining the two squares with weights $2$ and $-2$ gives $\alpha_k=4\,\alpha_{k-1}$, with $\alpha_1=1$.} The two squares can share one circuit, with the sign of $Y$ controlled by an extra qubit, so each layer uses $X$ twice and $Y$ twice. Since unknown quantum data cannot be copied, every use of $X$ runs the whole circuit of $C_{k-1}$ again, and the uses of the innermost input $A_1$ double at every one of the $m-1$ layers (Fig.~\ref{fig:doubling}). Counting every input in the same way gives
\begin{equation}\label{eq:kacost}
Q_1=2^{m-1},\qquad \sum_{p=1}^mQ_p=3\cdot2^{m-1}-2,\qquad \alpha_m=4^{m-1},
\end{equation}
where $Q_p$ is the number of uses of $A_p$.

A circuit that applies the inputs in order does much better. A control qubit in $|+\rangle$ that applies $Y$ before $X$ on one branch and after it on the other gives a block encoding of $\tfrac12\{X,Y\}$ that uses $X$ once and $Y$ twice~\cite{low2026mqsp}. Repeating this step builds $C_m$ with $2m-1$ uses of the inputs in total and subnormalization $2^{m-1}$, the smallest possible, since $C_m=2^{m-1}I$ when every input is the identity.

We now establish that no plain KA construction avoids the doubling. We say that a network is built \emph{layer by layer} if each node is produced by a circuit that uses the block encodings of the nodes of the level below, or of the inputs, as black boxes, possibly controlled, inverted or shared between edges, and that works for every choice of these black boxes. The ordered construction above is not built this way, since it multiplies $C_{k-1}$ and $A_k$ in order and skips the sums $C_{k-1}\pm A_k$ that a KA network has to form first. We call an edge \emph{nonlinear} if its polynomial has degree at least $2$, and we let $\nu_p(\mathcal N)$ be the largest number of nonlinear edges on a path of non-constant edges from the node $\mathcal N$ down to the input $A_p$, so that $\nu_1=m-1$ for the chain built the KA way.

The first ingredient is a bound on the leaf depth.
\begin{lemma}[Leaf depth]\label{lem:leafdepth}%
Take a node $\mathcal N$ and a set $S$ of inputs, and keep only the words of $\mathcal N$ that use each input of $S$ exactly once and no other input. This part of $\mathcal N$ is a combination of tree elements $\mathbf 1_T$ in which the leaf of every input $A_p$ in $S$ has leaf depth at most $\nu_p(\mathcal N)$.
\end{lemma}

In words, an input can sit only as deep in a grouping tree as the number of nonlinear edges above it in the network. The second ingredient is the polynomial method~\cite{beals2001polynomials}, by which an edge of degree $d$ has to call the block encoding of its child at least $d$ times.

Together, the two ingredients give a lower bound on the queries.
\begin{theorem}[Query lower bound]\label{thm:querybound}%
For a KA network on $m$ inputs built layer by layer, let $\Psi_p$ be the $p$-th component of the sign test, Eq.~\eqref{eq:psi}, applied to the multilinear part of its output. If $\Psi_p\neq0$, the implementation uses $A_p$ at least $2^{m-1}$ times, so every such implementation of $C_m$ uses $A_1$ and $A_2$ at least $2^{m-1}$ times each.
\end{theorem}

The gap between the two constructions is therefore exponential (Fig.~\ref{fig:chaincost}). A plain KA network has to use some input at least $2^{m-1}$ times to make the chain, while a circuit that applies the inputs in order uses them $2m-1$ times in total, and RegKAN is built on this idea of applying the inputs in order.

\section{Proofs}\label{app:proofs}
\paragraph{Notation.}
We use the notation of the main text and of Appendix~\ref{app:limits}, and in addition the following. A polynomial is multihomogeneous if all of its words have one multidegree. For a nonempty set $S$ of inputs, $\pi_S(f)$ keeps the words of $f$ that use each input of $S$ once and no other input, and for all $m$ inputs it is the multilinear part of $f$. For a run profile $\pi$ with $r(\pi)$ runs, $\mathbf 1_\pi$ is the sum of all words with this profile. $G_h(S)$ is the span of the $\mathbf 1_T$ of the grouping trees with the leaves $S$ and height at most $h$. $\Symall(\mathcal N_1,\dots,\mathcal N_k)$ is the sum of the products $\mathcal N_{\sigma(1)}\cdots\mathcal N_{\sigma(k)}$ over all $k!$ orderings $\sigma$. The bottom pair of a chain is the two inputs that it groups first, $\Psi_i$ is the $i$-th component of $\Psi$, and $Q_p(\mathcal N)$ counts the uses of $A_p$ by the circuit of the node $\mathcal N$.

\paragraph{Proof of the outputs of a given depth, Lemma~\ref{lem:Wh}.}
By induction over the levels, every node of level $\ell$ lies in $W_\ell$,
\[
\begin{aligned}
c+\textstyle\sum_p\varphi_p(A_p)&\in\mathrm{span}\{I,A_p^k\}=W_0,\\
c+\textstyle\sum_{\mathcal M}\varphi_{\mathcal M}(\mathcal M)&\in\mathrm{span}\{\mathcal M^k\}\subseteq W_\ell .
\end{aligned}
\]
Conversely, $cI+\sum_{p,k}c_{p,k}A_p^k$ is the inner sum with the edges $\varphi_p(x)=\sum_kc_{p,k}x^k$. For $h\ge1$, the $\mathcal N_j$ in an element $\sum_jc_j\mathcal N_j^{k_j}$ of $W_h$ are outputs of networks of depth $h-1$, by induction, and an output node that applies $c_jx^{k_j}$ to the $j$-th of them makes the element. The powers $k=0$ and $k=1$ give $I\in W_h$ and $W_{h-1}\subseteq W_h$.

For the multigrading, we use the polarization identity
\begin{equation}\label{eq:pf-polar}
\Symall(\mathcal N_1,\dots,\mathcal N_k)=\sum_{R\subseteq\{1,\dots,k\}}(-1)^{k-|R|}\Big(\sum_{i\in R}\mathcal N_i\Big)^k .
\end{equation}
On the right, a sequence of $k$ indices that uses the set $U$ of indices appears for every $R\supseteq U$, with the total sign $\sum_{R\supseteq U}(-1)^{k-|R|}=(1-1)^{k-|U|}$. Only the $k!$ orderings, with $U=\{1,\dots,k\}$, survive, and no step needs the factors to commute. With $\mathcal N^k=\Symall(\mathcal N,\dots,\mathcal N)/k!$, the space $W_h$ is therefore spanned by the sums $\Symall(\mathcal N_1,\dots,\mathcal N_k)$, with the $\mathcal N_i$ in any spanning set of $W_{h-1}$, since $\Symall$ is linear in each argument. $W_0$ is spanned by the multihomogeneous $I$ and $A_p^k$, and $\Symall$ keeps elements multihomogeneous. By induction, every $W_h$ has a multihomogeneous spanning set, so it contains the part of each multidegree of each of its elements.

\paragraph{Proof of the reachable set, Theorem~\ref{thm:ceiling}.}
The Jordan algebra $\mathcal J$ is spanned by the Jordan monomials~\cite{jacobson1968}, the nested products under $\circ$ of $I$ and the inputs. Every $\mathcal N\in\mathcal J$ commutes with its powers, so $\mathcal N^k=\mathcal N\circ\mathcal N^{k-1}\in\mathcal J$ by induction on $k$, which gives $W_0\subseteq\mathcal J$ and $W_h\subseteq\mathcal J$ from $W_{h-1}\subseteq\mathcal J$. Conversely, $W_\infty$ is a linear space that contains $I$ and the inputs, and any two of its elements $X$ and $Y$ lie in a common $W_h$, since the $W_h$ grow with $h$. Then $2\,X\circ Y=(X+Y)^2-X^2-Y^2\in W_{h+1}$, so $W_\infty$ is closed under $\circ$ and contains $\mathcal J$.

For the symmetry, $\mathrm{rev}(XY)=\mathrm{rev}(Y)\,\mathrm{rev}(X)$ gives $\mathrm{rev}(X\circ Y)=\mathrm{rev}(X)\circ\mathrm{rev}(Y)$. The reversal-symmetric polynomials thus form a Jordan algebra that contains $I$ and the inputs, and therefore $\mathcal J$, while $\mathrm{rev}(i[A,B])=-i[A,B]$. On Hermitian $D\times D$ matrices, let an output $F$, which has real coefficients, equal $i[A,B]$ on all pairs of Hermitian contractions. These pairs are closed under complex conjugation, so
\[
i[A^*,B^*]=F(A^*,B^*)=F(A,B)^*=-i[A^*,B^*],
\]
and all such pairs would commute, which fails for $D\ge2$. Finally, Jordan monomials are multihomogeneous and $I\circ X=X$, so the multilinear part of $\mathcal J$ is spanned by the Jordan monomials that use every input once.

\paragraph{Proof of the missing part of the tetrad, Proposition~\ref{prop:tetrad}.}
The polynomial $s_4$ is reversal-symmetric, since reading a word of four inputs backwards is an even permutation of its positions and so keeps its sign. In the coefficients of words, $s_4$ is orthogonal to every Jordan monomial that uses each of the four inputs once, since the innermost product $A_i\circ A_j$ of such a monomial gives every word together with the word in which $A_i$ and $A_j$ are swapped, with equal coefficients, while $s_4$ gives the two words opposite signs. These monomials span the multilinear part of the reachable set, which fills $11$ of the $12$ reversal-symmetric multilinear directions of four inputs (Table~\ref{tab:depthlaw}), so $s_4$ spans the one direction that it misses. The tetrad has coefficient $1$ on the words $A_1A_2A_3A_4$ and $A_4A_3A_2A_1$, both of sign $+1$, and $0$ on the others, so its part along $s_4$ is $(2/24)\,s_4=s_4/12$, whose squared norm $24/144=1/6$ is $1/12$ of the squared norm $2$ of the tetrad. Since the reachable set is multigraded, no output comes closer to the tetrad than this part.

\paragraph{Proof of the one-layer result, Theorem~\ref{thm:onelayer}.}
By Eq.~\eqref{eq:pf-polar}, $W_1$ is spanned by the sums $\Symall(b_1,\dots,b_k)$ in which each $b_i$ is $I$ or a tile. For tiles $b_1,\dots,b_r$ that form the multiset $M$, with $\mu_t$ copies of the tile $t$,
\[
\begin{aligned}
\Symall(I,b_1,\dots,b_r)&=(r+1)\,\Symall(b_1,\dots,b_r),\\
\Symall(b_1,\dots,b_r)&=\Big(\prod_t\mu_t!\Big)\Sym(M),
\end{aligned}
\]
since $I$ can take $r+1$ positions and each distinct ordering of $M$ appears $\prod_t\mu_t!$ times. So $W_1$ is spanned by the sums $\Sym(M)$. The coefficient of a word $w$ in $\Sym(M)$ counts the cuts of $w$ into consecutive pieces that form $M$. A tile is a power of one input, so no piece crosses the boundary between two runs, and a cut of $w$ is a cut of each of its runs on its own. The count therefore depends only on the multiset of the runs, the run profile.

Conversely, it suffices to place each $\mathbf 1_\pi$ in $W_1$. Let $M_\pi$ hold one tile $A_p^\ell$ for each run of $A_p$ of length $\ell$ in $\pi$. A product of the $r(\pi)$ tiles of $M_\pi$ has at most $r(\pi)$ runs, and one with exactly $r(\pi)$ runs has the tiles as its runs, so its profile is $\pi$ and its cut is unique. Every word with the profile $\pi$ arises this way, so
\[
\Sym(M_\pi)=\mathbf 1_\pi+\sum_{r(\pi')<r(\pi)}a_{\pi'}\,\mathbf 1_{\pi'},
\]
with real $a_{\pi'}$. Building the $\mathbf 1_\pi$ in order of $r(\pi)$, from $I$ for the empty profile, each step subtracts only sums already in $W_1$.

\paragraph{Proof of the one-layer count, Corollary~\ref{cor:onelayer-gap}.}
The $\mathbf 1_\pi$ span the one-layer outputs and share no words, so the dimension at length $L$ is the number of profiles of length $L$. For two inputs, a profile is a partition of the total length $a$ of the $A$-runs together with a partition of $L-a$. With $p(n)$ the number of ways to write $n$ as a sum of positive integers, regardless of order, the bound $p(n)\le e^{\pi\sqrt{2n/3}}$~\cite{erdos1942elementary,apostol1976introduction} and $\sqrt a+\sqrt{L-a}\le\sqrt{2L}$ give
\[
\sum_{a=0}^Lp(a)\,p(L-a)\le(L+1)\,e^{2\pi\sqrt{L/3}} .
\]
For two inputs, the reachable set is the set of reversal-symmetric polynomials~\cite{cohn1954}, whose dimension at length $L$, Eq.~\eqref{eq:count}, is at least $2^{L-1}$. The fraction that one layer reaches is therefore at most $(L+1)e^{2\pi\sqrt{L/3}}/2^{L-1}$, which tends to zero.

\paragraph{Proof that depth builds grouping trees, Lemma~\ref{lem:trees}.}
Let the root of $T$ have the subtrees $T_1,\dots,T_r$, where a single leaf $A_p$ has the element $A_p$. The words that respect $T$ are the concatenations, in any order, of words that respect $T_1,\dots,T_r$, and they are all distinct, since the subtrees have disjoint leaves. This is the key identity,
\[
\mathbf 1_T=\Symall(\mathbf 1_{T_1},\dots,\mathbf 1_{T_r}).
\]
Next, let $\mathcal N$ have the constant part $cI$. A product in the expansion of $\mathcal N^k$ contributes to $\pi_S$ exactly when $j$ of its factors are parts $\pi_{U_i}(\mathcal N)$ on nonempty disjoint sets $U_i$ with union $S$, and the other $k-j$ factors are $cI$. Collecting the $j$ parts in every order gives
\begin{equation}\label{eq:pf-power}
\begin{split}
\pi_S(\mathcal N^k)={}&\sum_{j\ge1}\binom kj c^{\,k-j}\\
&\times\sum_{\{U_1,\dots,U_j\}}\Symall\big(\pi_{U_1}(\mathcal N),\dots,\pi_{U_j}(\mathcal N)\big),
\end{split}
\end{equation}
where the binomial coefficient counts the positions of the parts and the inner sum runs over the ways to split $S$ into $j$ nonempty disjoint sets.

We show $\pi_S(W_h)=G_h(S)$ by induction on $h$. For $h=0$, both sides are spanned by $A_p$ if $S=\{p\}$ and are zero otherwise. For $h\ge1$, $\pi_S(W_h)$ is spanned by the terms of Eq.~\eqref{eq:pf-power} with $\mathcal N\in W_{h-1}$, in which $\pi_U(\mathcal N)\in G_{h-1}(U)$ by induction. The terms with $j=1$ lie in $G_{h-1}(S)\subseteq G_h(S)$. By linearity and the key identity, the terms with $j\ge2$ are combinations of elements $\mathbf 1_T$ whose root has subtrees of height at most $h-1$, so they lie in $G_h(S)$. Conversely, a tree $T$ on $S$ of height at most $h$ is a single leaf, with $\mathbf 1_T=A_p\in W_h$, or its root has subtrees $T_i$ on sets $U_i$, of height at most $h-1$. By induction and the multigrading, $\mathbf 1_{T_i}\in\pi_{U_i}(W_{h-1})\subseteq W_{h-1}$. Eq.~\eqref{eq:pf-polar} then places $\mathbf 1_T=\Symall(\mathbf 1_{T_1},\dots,\mathbf 1_{T_r})$ in $W_h$, and since $\mathbf 1_T=\pi_S(\mathbf 1_T)$, also in $\pi_S(W_h)$. For all $m$ inputs, $\pi_S(W_h)$ collects the multilinear parts of the outputs of depth $h$, which are outputs by the multigrading.

\paragraph{Proof of the sign test, Lemma~\ref{lem:psi}.}
The component $\Psi_i(\mathbf 1_T)$ sums $\mathrm{sgn}(w)$ over the words $w$ that respect $T$ and start with $A_i$. If an internal vertex $v$ has two leaf children $A_j$ and $A_k$ other than $A_i$, exchanging $A_j$ and $A_k$ in such a word only reorders the children of $v$ and keeps the first factor. The exchange is a transposition, so it flips $\mathrm{sgn}(w)$, the words cancel in pairs, and $\Psi_i(\mathbf 1_T)=0$.

If no such vertex exists, a lowest internal vertex in the subtree of any internal vertex $u$ has only leaf children, at least two of them and at most one other than $A_i$. Its children are therefore $A_i$ and one other input, so every internal vertex $u$ lies above $A_i$, and the internal vertices form the path from the root to $A_i$. Each vertex on this path has exactly one child off it, a leaf other than $A_i$, since it has at least two children. The tree is therefore a chain with $A_i$ in its bottom pair.

For a chain with the bottom pair $A_i$ and $A_j$, exactly one word that respects it starts with $A_i$, namely $A_iA_j$ followed by the other inputs in the order in which the chain adds them, and exactly one starts with $A_j$. The two words differ by exchanging their first two factors, so their signs are opposite. The three steps give
\[
\Psi(\mathbf 1_T)=
\begin{cases}
0, & \text{not a chain},\\
\pm(e_i-e_j), & \text{chain, bottom pair }A_i,A_j.
\end{cases}
\]

\paragraph{Proof of the depth law, Theorems~\ref{thm:depthlaw} and~\ref{thm:depthlaw-general}.}
A network of depth at most $m-2$ outputs an element of $W_{m-2}$, whose multilinear part $g$ lies in $G_{m-2}$ of all inputs, with $g=0$ for $m=2$. A chain on $m$ leaves has height $m-1$, so none of the trees in this span is a chain, and $\Psi(g)=\sum_Tc_T\,\Psi(\mathbf 1_T)=0$ by the sign test. The chain $C_m$, the element of a chain, instead has $\Psi(C_m)=\pm(e_1-e_2)\neq0$. For the construction, $\{X,Y\}=\tfrac12[(X+Y)^2-(X-Y)^2]$ gives $C_k=\tfrac12[(C_{k-1}+A_k)^2-(C_{k-1}-A_k)^2]$, and, with $C_1=A_1$, the network has the nodes
\[
\begin{aligned}
\text{level }\ell\le m-2:&\quad C_{\ell+1}\pm A_{\ell+2},\ A_{\ell+3},\dots,A_m,\\
\text{level }m-1:&\quad C_m .
\end{aligned}
\]
The edges of level $0$ are linear. At level $\ell\ge1$, the node $C_{\ell+1}\pm A_{\ell+2}$ takes the edges $\tfrac12x^2$ and $-\tfrac12x^2$ from $C_\ell\pm A_{\ell+1}$ and $\pm x$ from $A_{\ell+2}$, each input is passed on with the edge $x$, and all other edges are zero. The widest level, level $0$, has $m$ nodes. For the multilinear part of the reachable set, the key identity gives $\mathbf 1_{T_X}\circ\mathbf 1_{T_Y}=\tfrac12\mathbf 1_T$, where the root of $T$ has the subtrees $T_X$ and $T_Y$. By induction on $k$, a Jordan monomial that uses each of its $k$ inputs once is therefore $2^{-(k-1)}\mathbf 1_T$ for a binary tree $T$. Such a tree on $m$ leaves has $m-1$ internal vertices, so its height is at most $m-1$, and depth $m-1$ builds it.

\paragraph{Proof of the leaf-depth bound, Lemma~\ref{lem:leafdepth}.}
A constant edge passes on only a multiple of $I$, so an input that no path of non-constant edges reaches from $\mathcal N$ appears in no word of $\mathcal N$, and $\pi_S(\mathcal N)=0$ for every $S$ that contains it. For the other sets $S$, we use induction over the levels. At level $0$, $\pi_S(\mathcal N)$ is a multiple of $A_p$ if $S=\{p\}$ and zero otherwise, with leaf depth $0$. At a later level, each power $x^k$ of a non-constant edge $\varphi_{\mathcal M}$ into $\mathcal N$ contributes the terms of Eq.~\eqref{eq:pf-power} with $\mathcal M$ in place of $\mathcal N$, in which $A_p$ sits at a leaf depth of at most
\[
\begin{cases}
\nu_p(\mathcal M)\le\nu_p(\mathcal N), & j=1,\\
\nu_p(\mathcal M)+1\le\nu_p(\mathcal N), & j\ge2.
\end{cases}
\]
For $j=1$, this is the induction hypothesis, and every path from $\mathcal M$ extends along $\varphi_{\mathcal M}$ to a path from $\mathcal N$. For $j\ge2$, the key identity places the trees of the parts $\pi_{U_i}(\mathcal M)$ under a new root, one level deeper, and $j\ge2$ needs $k\ge2$, so $\varphi_{\mathcal M}$ is nonlinear and adds one to the count. Summing over the edges into $\mathcal N$ gives the bound.

\paragraph{Proof of the query lower bound, Theorem~\ref{thm:querybound}.}
The leaf-depth bound with all inputs in $S$ writes the multilinear part of the output as a combination of elements $\mathbf 1_T$ in which $A_p$ sits at depth at most $\nu_p$. By the sign test, $\Psi_p(\mathbf 1_T)\neq0$ only for chains with $A_p$ in the bottom pair, at depth $m-1$, so $\Psi_p\neq0$ requires $\nu_p\ge m-1$. On a path that carries these nonlinear edges, take an edge of degree $d\ge1$ from $\mathcal M$ into $\mathcal N$, and let the circuit of $\mathcal N$ call the block encoding of $\mathcal M$ $N$ times. Each call runs the circuit of $\mathcal M$, its inverse or a controlled version, with $Q_p(\mathcal M)$ uses of $A_p$, so that, starting from the one use of $A_p$ by its own block encoding,
\[
\begin{aligned}
Q_p(\mathcal N)&\ge N\,Q_p(\mathcal M)\ge d\,Q_p(\mathcal M),\\
Q_p(\text{output})&\ge\textstyle\prod_{\text{path}}d\ge2^{\nu_p}\ge2^{m-1}.
\end{aligned}
\]
It remains to show $N\ge d$, by the polynomial method~\cite{beals2001polynomials}. Since the circuit of $\mathcal N$ works for every choice of the black boxes, we let those of the other children encode $0$ and that of $\mathcal M$ be $U(x)=\bigl(\begin{smallmatrix}x&y\\y&-x\end{smallmatrix}\bigr)\otimes I$, with $y=\sqrt{1-x^2}$, which encodes $xI$. The block of $\mathcal N$ is then $f(x)\,I$, with $f(x)=[c'+\varphi_{\mathcal M}(\alpha_{\mathcal M}x)]/\alpha_{\mathcal N}$ of degree exactly $d$, a constant $c'$ and the subnormalizations $\alpha_{\mathcal M}$ and $\alpha_{\mathcal N}$ of the two nodes. Since $U(x)^{-1}=U(x)$, every entry of the circuit is a polynomial of degree at most $N$ in $x$ and $y$, and replacing $y^2$ by $1-x^2$ brings it to the form
\begin{equation}\label{eq:pf-split}
P_0(x)+y\,P_1(x),\qquad \deg P_0\le N .
\end{equation}
If this form equals $f(x)$ on $[-1,1]$, then $(1-x^2)P_1(x)^2=(f(x)-P_0(x))^2$ as polynomials. For $P_1\neq0$, the left side has a zero of odd order at $x=1$, while the right side is zero or has a zero of even order there. Hence $P_1=0$, $f=P_0$ and $N\ge d$. Since $\Psi(C_m)=\pm(e_1-e_2)$, the bound holds for $A_1$ and for $A_2$ in the chain.

\section{Reading the output}\label{app:readout}\label{sec:readout}
The output $F$ of a network is an operator, which an experiment does not see directly. What it measures is a number $\Tr(OF)$, where $O$ is a fixed operator that we call the \emph{probe}, such as a state $\rho$, for which $\Tr(\rho F)$ is the expectation value of $F$. We now show that the plain trace, $O=I$, saves depth, while every probe that is not a multiple of the identity needs the full depth of the operator once $D$ is large enough.

The plain trace saves depth because it is cyclic, $\Tr(XY)=\Tr(YX)$, so words that differ by a cyclic rotation give the same trace and no longer have to be told apart. Cyclicity also gives $\Tr(\{X,Y\}Z)=\Tr(X\{Y,Z\})$, which moves one input at a time from one factor of a trace to the other. Let $\widetilde C_b=\{A_{m-b+1},\{\dots\{A_{m-1},A_m\}\dots\}\}$ be the chain on the last $b$ inputs, grown from $A_m$, with $a+b=m-1$ and $a,b\ge1$. Starting from $\Tr C_m=2\Tr(C_{m-1}A_m)$ and moving $A_{m-1},\dots,A_{a+2}$ gives $\Tr C_m=2\Tr(C_{a+1}\widetilde C_b)$, and expanding $C_{a+1}=\{A_{a+1},C_a\}$ gives
\begin{equation}\label{eq:tracesplit}
\Tr C_m=\tfrac23\,\Tr\,\Symall\big(C_a,A_{a+1},\widetilde C_b\big),
\end{equation}
since, by cyclicity, the six products in $\Symall(X,Y,Z)$ have only the two traces $\Tr(XYZ)$ and $\Tr(YXZ)$, each three times. The two shorter chains need depths $a-1$ and $b-1$, and one more layer of cubic edges forms their symmetrized product with $A_{a+1}$ by polarization. With $a$ and $b$ as equal as possible, the trace of the chain therefore needs at most $\lfloor m/2\rfloor$ layers for $m\ge3$, instead of $m-1$. Exact computations show that this is the minimum for $m\le6$, with depths $1$, $2$, $2$ and $3$ for $m=3$ to $6$. These minima hold on $D\times D$ matrices once $D\ge m$, because a \emph{trace identity}, a polynomial whose trace vanishes on all $D\times D$ matrices without following from cyclicity, has degree at least $D+1$~\cite{razmyslov1974,procesi1976}.

Most physical readouts, however, use a probe that is not a multiple of the identity, such as any state other than the maximally mixed one, and then the saving disappears. To show this, let $G$ be a multilinear polynomial of degree $m\le2D-2$ with $\Tr(O\,G(A))=0$ for all Hermitian inputs. Rotating all inputs by the same unitary $U$ rotates the value of every polynomial, $G(UA_1U^\dagger,\dots,UA_mU^\dagger)=U\,G(A)\,U^\dagger$, so
\begin{equation}\label{prop:probe}
\Tr\big(U^\dagger OU\,G(A)\big)=0\quad\text{for every unitary }U.
\end{equation}
The rotated probes $U^\dagger OU$ span every traceless matrix, because $O$ has a nonzero traceless part and the traceless matrices carry an irreducible representation of the unitary group. Every value $G(A)$ is therefore a multiple of the identity. Then $GX-XG$, with $X$ a new input, vanishes on all Hermitian tuples, and since its degree $m+1$ is below $2D$, it is zero as a formula, which happens only if $G=0$.

Suppose now that a network output $F$ gives $\Tr(OF)=\Tr(OC_m)$ for all inputs. Rescaling the inputs separates the multilinear part $F_{\mathrm{ml}}$ of $F$, and the argument above with $G=F_{\mathrm{ml}}-C_m$ gives $F_{\mathrm{ml}}=C_m$ for $D\ge\lceil m/2\rceil+1$. The output then needs the full depth $m-1$, and the lower bound on the queries of the chain as a plain KA circuit applies to this readout too, since it depends only on the multilinear part. For density-matrix inputs, the trace of a single word, such as $\Tr(\rho_1\rho_2\cdots\rho_k)$, can also be measured on copies of the states in constant depth, by a generalized swap test in which one control qubit applies a cyclic shift of the $k$ states~\cite{ekert2002direct,quek2024multivariate,oszmaniec2024relational}, so for such targets the depth law describes the architecture and not the cheapest measurement.

\section{Explicit circuits}\label{sec:regconstruct}
In this appendix, we give the register unitaries of the branch recipe, build the whole circuit qubit by qubit with its costs, and list the settings of training.

\subsection{The register unitaries of the branch recipe}

The branch recipe runs $r=2^{q-1}$ branches, one for each basis state $|\beta\rangle$ of the auxiliary qubits, and branch $\beta$ applies slot $\ell$ when the bit $b_\ell(\beta)$ is $1$. Two gates on the register carry these choices,
\begin{equation}\label{eq:recipeS}
\begin{gathered}
S_\ell=\sum_{\beta=0}^{r-1}X^{b_\ell(\beta)}\otimes|\beta\rangle\langle\beta| ,\\
Z_\zeta=\sum_{\beta=0}^{r-1}\zeta_\beta\,I\otimes|\beta\rangle\langle\beta| ,
\end{gathered}
\end{equation}
where $X$ is the $X$ gate on the control qubit of the register and $X^0=I$. The gate $S_\ell$ sets the control qubit from $0$ to $b_\ell(\beta)$ in branch $\beta$, and $Z_\zeta$ gives branch $\beta$ its phase $\zeta_\beta$. With $\mathrm H_{\mathrm{aux}}$ for Hadamard gates on all auxiliary qubits, the register unitaries are
\begin{equation}\label{eq:recipeU}
\begin{gathered}
U_0=S_1\,\mathrm H_{\mathrm{aux}},\qquad U_L=\mathrm H_{\mathrm{aux}}\,Z_\zeta\,S_L ,\\
U_\ell=S_{\ell+1}S_\ell\quad(1\le\ell\le L-1) .
\end{gathered}
\end{equation}
Since $S_\ell$ is its own inverse, $U_\ell$ undoes the bit of slot $\ell$ and sets the bit of slot $\ell+1$, so it is an $X$ gate on the control qubit that acts in the branches in which these two bits differ. The first Hadamard gates give every branch the amplitude $r^{-1/2}$, and each branch then applies its own slots to the data. The last Hadamard gates give every branch the amplitude $r^{-1/2}$ along $|0\rangle$ once more, so keeping the register in $|0\rangle$ gives the block $F=r^{-1}\sum_\beta\zeta_\beta\,O_L^{b_L(\beta)}\cdots O_1^{b_1(\beta)}$.

\begin{figure*}[tb]%
\centering
\resizebox{0.55\textwidth}{!}{%
\begin{tikzpicture}[font=\footnotesize,>={Stealth[length=1.7mm]}]
\node[font=\small\bfseries] at (-2.2,3.6) {(a)};
\node[xin] (A) at (4.5,-0.1) {$A$}; \node[xin] (B) at (4.5,1.35) {$B$};
\draw[thick,fill=blue!5] (1.5,2.2) rectangle (7.5,3.0);
\foreach \x/\t in {2.5/{$p_-(A)/c$},4.5/{$B$},6.5/{$p_+(A)/c$}}{\node at (\x,2.6) {\t};}
\foreach \x in {3.5,5.5}{\draw[gray!60] (\x,2.2)--(\x,3.0);}
\foreach \x/\s in {2.5/1,4.5/2,6.5/3}{\node[font=\scriptsize,text=gray!60!black] at (\x,3.2) {slot \s};}
\draw[->,gray!70!black] (1.7,3.5)--(7.3,3.5) node[midway,above,font=\scriptsize] {applied in this order; register of $q=1$ qubit, the control qubit only};
\draw[->,thick] (A)--node[xedge,pos=0.55,align=center]{$p_-(A)/c$\\$\approx e^{-iAt}$}(2.5,2.2);%
\draw[->,thick,gray!70!black] (B)--(4.5,2.2);
\draw[->,thick] (A)--node[xedge,pos=0.55,align=center]{$p_+(A)/c$\\$\approx e^{iAt}$}(6.5,2.2);
\node[anchor=east,align=right,text=gray!70!black] at (1.3,1.1) {edges on $A$,\\ raw $B$};
\node[anchor=west] (Y) at (8.1,2.6) {$Y=s\,\Herm(F)\approx e^{iAt}Be^{-iAt}$};
\draw[->,thick] (7.5,2.6)--(Y);
\end{tikzpicture}}

\vspace{5mm}
\def\tcl#1#2{\draw[thick] (#1,2.05)--(#1,#2); \fill (#1,2.05) circle (2.4pt);}
\resizebox{0.9\textwidth}{!}{%
\begin{tikzpicture}[font=\small]
\node[font=\bfseries] at (-4.6,3.0) {(b)};
\foreach \y/\t/\k in {2.05/{control qubit}/{|0\rangle},1.4/{edge control qubits}/{|0\rangle},0.95/{$W(A)$ ancillas}/{|+\rangle},0.4/{data}/{|\psi\rangle},-0.1/{$W(B)$ ancilla}/{|0\rangle}}{
  \draw[thick] (0,\y)--(9.9,\y);
  \node[anchor=east,font=\footnotesize] at (-0.5,\y) {\t};
  \node[font=\footnotesize] at (-0.24,\y) {$\k$};}
\foreach \y in {1.4,0.95}{\draw (0.3,\y-0.12)--(0.46,\y+0.12);}
\foreach \xa/\xb/\l in {0.45/1.55/{U_0},8.35/9.45/{U_3}}{
  \draw[gray!70!black,dashed,rounded corners=2pt] (\xa,1.68) rectangle (\xb,2.42);
  \node[font=\footnotesize,text=gray!70!black] at ({(\xa+\xb)/2},2.62) {$\l$};}
\node[xg] at (1.0,2.05) {$X$};
\node[xg] at (8.9,2.05) {$X$};
\tcl{2.7}{1.65}
\draw[thick,draw=edgecol,fill=edgecol!8] (1.9,0.15) rectangle (3.5,1.65);
\node[align=center] at (2.7,0.9) {$p_-(A)/c$\\$\approx e^{-iAt}$\\[-1pt]{\scriptsize $K$ uses}};
\tcl{7.3}{1.65}
\draw[thick,draw=edgecol,fill=edgecol!8] (6.5,0.15) rectangle (8.1,1.65);
\node[align=center] at (7.3,0.9) {$p_+(A)/c$\\$\approx e^{iAt}$\\[-1pt]{\scriptsize $K$ uses}};
\tcl{5.0}{0.65}
\draw[thick,fill=white] (4.5,-0.35) rectangle (5.5,0.65);
\node[align=center] at (5.0,0.15) {$B$\\[-1pt]{\scriptsize $1$ use}};
\foreach \x/\l in {2.7/1,5.0/2,7.3/3}{\node[font=\scriptsize,text=gray!60!black] at (\x,-0.72) {slot \l, $\Gamma_{\l}$};}
\foreach \y/\b in {2.05/{\langle0|},1.4/{\langle0|},0.95/{\langle+|},-0.1/{\langle0|}}{\node[font=\footnotesize,anchor=west] at (9.95,\y) {$\b$};}
\draw[decorate,decoration={brace,amplitude=4pt}] (0.35,2.9)--(9.55,2.9) node[midway,above=4pt,font=\footnotesize]{$\mathcal U$};
\draw[decorate,decoration={brace,amplitude=5pt,mirror}] (-0.5,-1.05)--(10.5,-1.05) node[midway,below=5pt,font=\footnotesize]{block $F=p_+(A)\,B\,p_-(A)/c^2$};
\end{tikzpicture}}
\caption{The construction of the time evolution $\mathcal T_t(A,B)=e^{iAt}Be^{-iAt}$ on the structured schedule $(A,B,A)$. (a) The network. The input $A$ feeds two edges, $p_-(A)/c\approx e^{-iAt}$ in slot $1$ and $p_+(A)/c\approx e^{iAt}$ in slot $3$, the truncated Jacobi--Anger series divided by their largest size $c$ on the unit circle, and $B$ enters slot $2$ raw. The register has a single qubit, its control qubit, and applies all three slots, so that with $s=c^2$ the output is $p_+(A)\,B\,p_-(A)\approx e^{iAt}Be^{-iAt}$. (b) The circuit, drawn as in Fig.~\ref{fig:regkan}(c). The register unitaries are $U_0=U_3=X$ (dashed boxes) and $U_1=U_2=I$ (not drawn); the first $X$ gate turns the control qubit on, so that every slot acts, and the last turns it off again. The slashed wires hold the control qubits of the two edges, in $|0\rangle$, and the ancillas of their $W(A)$, in $|+\rangle$, and the bottom wire is the ancilla of $W(B)$ of the raw slot, in $|0\rangle$. The brace above marks the circuit $\mathcal U$ and the brace below its block $F=p_+(A)\,B\,p_-(A)/c^2$. The register has no auxiliary qubit, so the time evolution needs no memory.}
\label{fig:tevoexp}
\end{figure*}
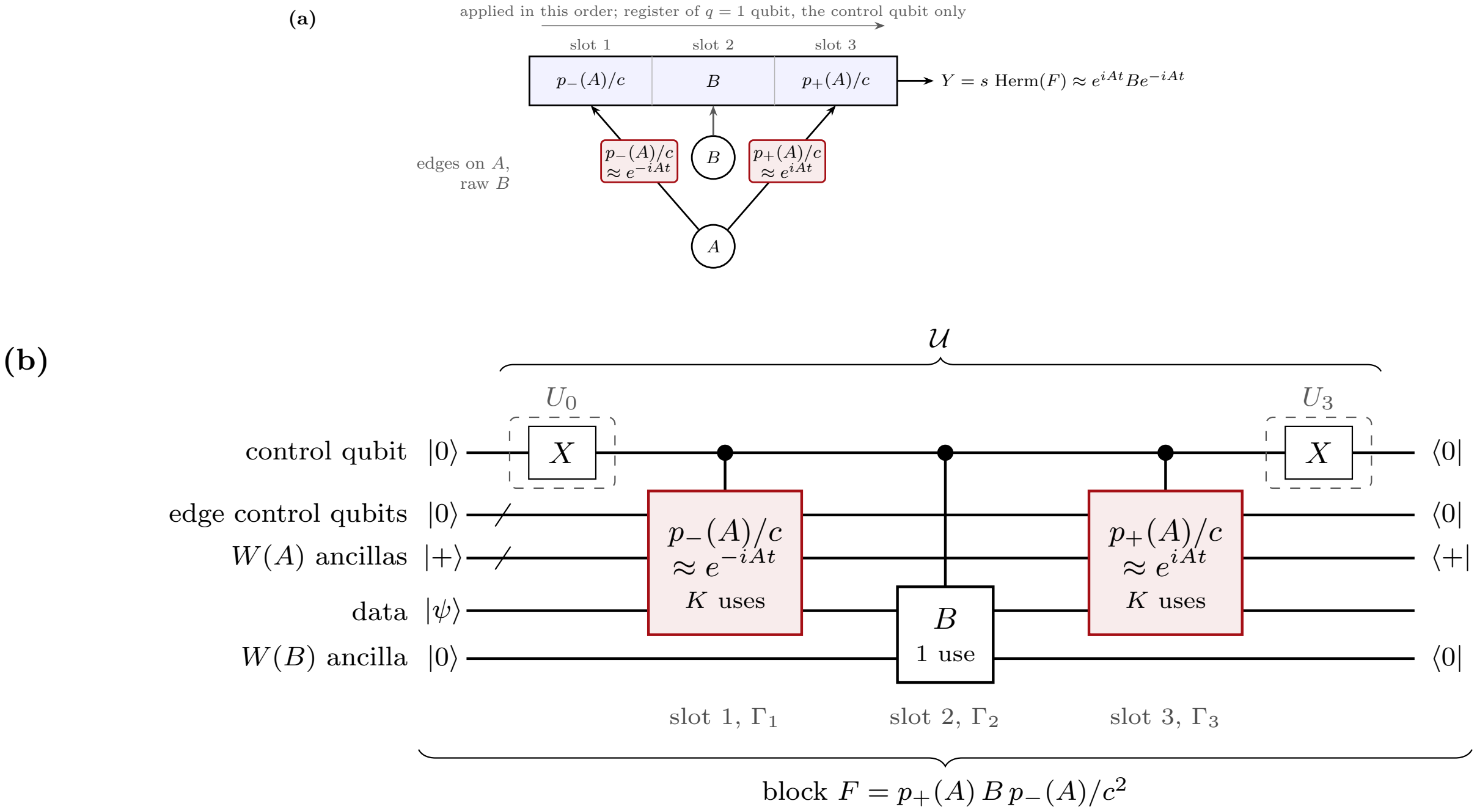

The constructions of the main text follow this recipe. For the chain $C_3$ on $(2,1,2,3)$, branch $0$ has the bits $(0,1,1,1)$, branch $1$ has the bits $(1,1,0,1)$, and both phases are $1$, which gives the gates of Fig.~\ref{fig:chainexp}. For the response on the sandwich, branch $0$ applies slots $1$ to $6$ with the phase $-1$, and branch $1$ applies slots $2$ to $7$ with the phase $1$, so that $Z_\zeta=-Z$ on the auxiliary qubit (Fig.~\ref{fig:respexp}). For the time evolution on $(A,B,A)$, the register has only its control qubit and a single branch, which applies every slot, so $U_0=U_3=X$ and $U_1=U_2=I$ (Fig.~\ref{fig:tevoexp}).

\begin{figure*}[tb]%
\centering%
\resizebox{0.55\textwidth}{!}{%
\begin{tikzpicture}[font=\footnotesize,>={Stealth[length=1.7mm]}]
\node[font=\small\bfseries] at (-2.2,3.6) {(a)};
\node[xin] (A1) at (3.7,1.3) {$A_1$}; \node[xin] (A2) at (3.7,0.45) {$A_2$}; \node[xin] (A3) at (3.7,-0.4) {$A_3$};
\draw[thick,fill=blue!5] (0.6,2.2) rectangle (6.9,3.0);
\foreach \x/\t in {1.4/$A_2$,2.95/$A_1$,4.5/$A_2$,6.1/$A_3$}{\node at (\x,2.6) {\t};}
\foreach \x in {2.15,3.7,5.3}{\draw[gray!60] (\x,2.2)--(\x,3.0);}
\foreach \x/\s in {1.4/1,2.95/2,4.5/3,6.1/4}{\node[font=\scriptsize,text=gray!60!black] at (\x,3.2) {slot \s};}
\draw[->,gray!70!black] (0.8,3.5)--(6.7,3.5) node[midway,above,font=\scriptsize] {applied in this order; register of $q=2$ qubits (control qubit and one auxiliary qubit)};
\draw[->,thick,gray!70!black] (A2)--(1.4,2.2); \draw[->,thick,gray!70!black] (A1)--(2.95,2.2);
\draw[->,thick,gray!70!black] (A2)--(4.5,2.2); \draw[->,thick,gray!70!black] (A3)--(6.1,2.2);
\node[anchor=east,align=right,text=gray!70!black] at (0.5,1.1) {raw inputs,\\ no edges};
\node[anchor=west] (Y) at (7.5,2.6) {$Y=s\,\Herm(F)=C_3$};
\draw[->,thick] (6.9,2.6)--(Y);
\end{tikzpicture}}

\vspace{5mm}
\def\cxt#1#2{\draw[thick] (#1,1.98)--(#1,1.25); \draw[thick,fill=white] (#1,1.85) circle (0.13); \draw[thick] (#1-0.13,1.85)--(#1+0.13,1.85); \draw[thick] (#1,1.98)--(#1,1.72); \draw[thick,fill=#2] (#1,1.25) circle (2.2pt);}
\def\slt#1#2#3{\draw[thick] (#1,1.85)--(#1,0.82); \fill (#1,1.85) circle (2.4pt); \draw[thick,fill=white] (#1-0.45,-0.27) rectangle (#1+0.45,0.82); \node at (#1,0.27) {#2}; \node[font=\scriptsize,text=gray!60!black] at (#1,-0.55) {slot #3, $\Gamma_{#3}$};}
\resizebox{0.9\textwidth}{!}{%
\begin{tikzpicture}[font=\small]
\node[font=\bfseries] at (-4.4,3.1) {(b)};
\foreach \y/\t in {1.85/{control qubit},1.25/{auxiliary qubit},0.55/{ancillas of the slots},0/{data}}{
  \draw[thick] (0,\y)--(9.5,\y);
  \node[anchor=east,font=\footnotesize] at (-0.5,\y) {\t};}
\node[font=\footnotesize] at (-0.24,1.85) {$|0\rangle$};
\node[font=\footnotesize] at (-0.24,1.25) {$|0\rangle$};
\node[font=\footnotesize] at (-0.24,0.55) {$|0\rangle$};
\node[font=\footnotesize] at (-0.24,0) {$|\psi\rangle$};
\draw (0.3,0.43)--(0.46,0.67);
\foreach \xa/\xb/\l in {0.5/2.05/0,2.95/3.65/1,4.55/5.25/2,6.15/6.85/3,7.75/8.95/4}{
  \draw[gray!70!black,dashed,rounded corners=2pt] (\xa,0.98) rectangle (\xb,2.12);
  \node[font=\footnotesize,text=gray!70!black] at ({(\xa+\xb)/2},2.32) {$U_{\l}$};}
\node[xg] at (0.92,1.25) {$\mathrm{H}$};
\cxt{1.68}{black}
\slt{2.5}{$A_2$}{1}
\cxt{3.3}{white}
\slt{4.1}{$A_1$}{2}
\cxt{4.9}{black}
\slt{5.7}{$A_2$}{3}
\cxt{6.5}{black}
\slt{7.3}{$A_3$}{4}
\node[xg] at (8.35,1.85) {$X$};
\node[xg] at (8.35,1.25) {$\mathrm{H}$};
\foreach \y in {1.85,1.25,0.55}{\node[font=\footnotesize] at (9.8,\y) {$\langle0|$};}
\node[font=\scriptsize,text=gray!60!black,anchor=east] at (-0.5,2.78) {branch $0$:};
\node[font=\scriptsize,text=gray!60!black,anchor=east] at (-0.5,2.5) {branch $1$:};
\foreach \x/\u/\v in {2.5/0/1,4.1/1/1,5.7/1/0,7.3/1/1}{
  \node[font=\scriptsize,text=gray!60!black] at (\x,2.78) {\u};
  \node[font=\scriptsize,text=gray!60!black] at (\x,2.5) {\v};}
\draw[decorate,decoration={brace,amplitude=4pt}] (0.4,3.05)--(9.05,3.05) node[midway,above=4pt,font=\footnotesize]{$\mathcal U$};
\draw[decorate,decoration={brace,amplitude=5pt,mirror}] (-0.5,-0.95)--(10.1,-0.95) node[midway,below=5pt,font=\footnotesize]{block $F=(\langle0|\otimes I)\,\mathcal U\,(|0\rangle\otimes I)$};
\end{tikzpicture}}
\caption{The exact construction of the chain $C_3$ on the shorter schedule, the ceiling. (a) The network. The three inputs feed the four slots of the shorter schedule $(2,1,2,3)$ as raw inputs, with no edges, and the register takes the place of the summing node. (b) The circuit, drawn as in Fig.~\ref{fig:regkan}(c), with the control qubit of the register, its one auxiliary qubit, the ancillas of the four raw slots (slashed wire) and the data. The gates between two slots form one register unitary (dashed boxes). The Hadamard gate $\mathrm H$ splits the auxiliary qubit into the two branches $\beta=0,1$. A circled plus is an $X$ gate on the control qubit, controlled by the auxiliary qubit (filled dot: acts when it is $|1\rangle$; open dot: when it is $|0\rangle$), and these gates set the control qubit to the bits printed above each slot, branch $0$ in the top row and branch $1$ in the bottom row. Branch $0$ applies slots $2$, $3$ and $4$ and makes $A_3A_2A_1$, and branch $1$ applies slots $1$, $2$ and $4$ and makes $A_3A_1A_2$. The second Hadamard gate adds the two branches, so $F=\tfrac12(A_3A_2A_1+A_3A_1A_2)$, whose Hermitian part adds the two reversed words, so that $\Herm(F)=C_3/4$ and $s=4$.}
\label{fig:chainexp}
\end{figure*}
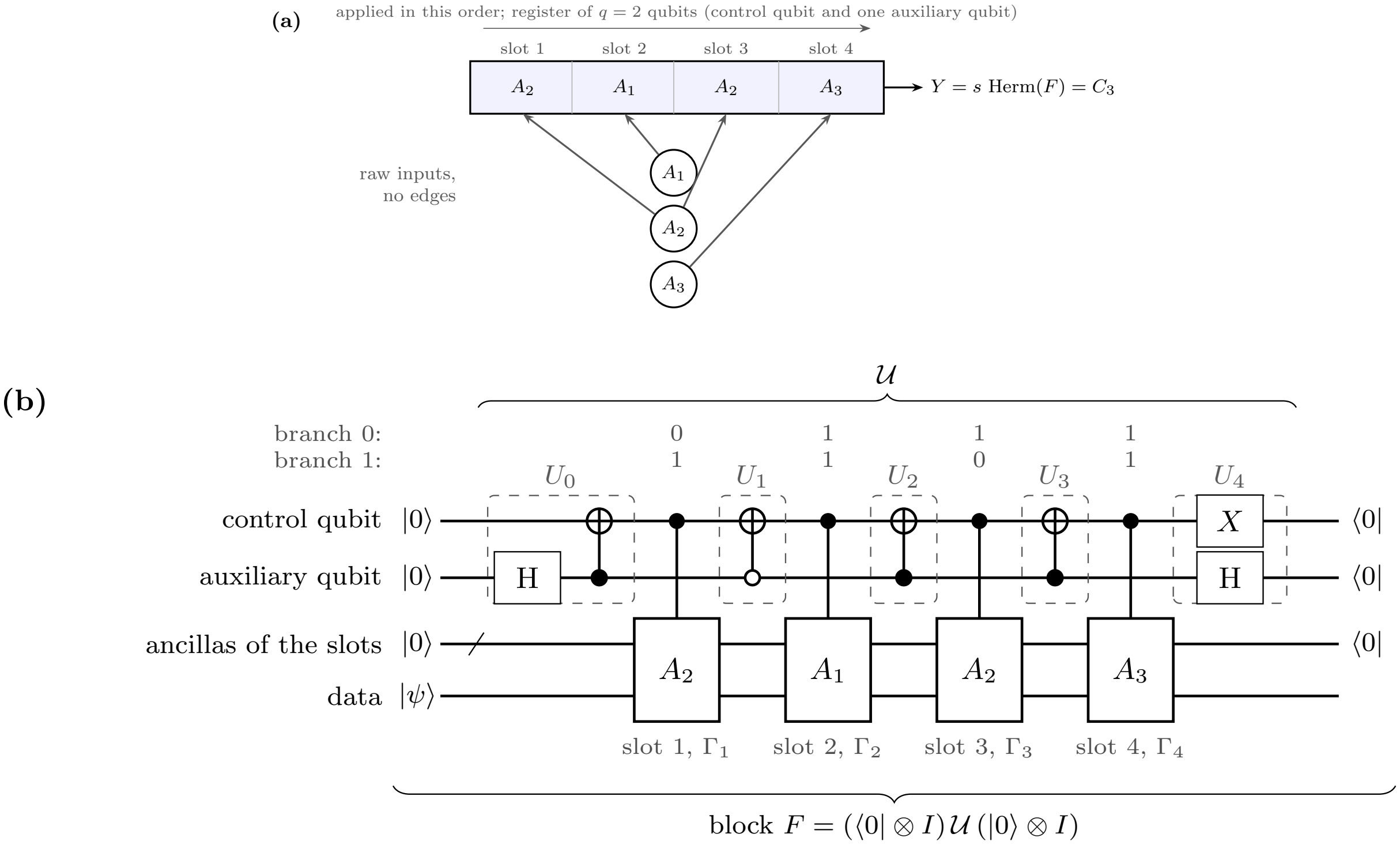

If trained edges replace every slot operator $O_\ell$ by a contraction $O'_\ell$ with $\|O'_\ell-O_\ell\|\le\varepsilon_\ell$, each slot changes by $P_1\otimes(O'_\ell-O_\ell)$. Since every factor of the circuit is a contraction, these changes add up to at most
\begin{equation}\label{eq:telescope}
\|F'-F\|\le\sum_{\ell=1}^{L}\varepsilon_\ell ,\qquad \|Y'-Y\|\le|s|\sum_{\ell=1}^{L}\varepsilon_\ell .
\end{equation}
Finally, a structure-free schedule that contains the structured one makes the same block, with the same register and scale, if every branch takes the bit $0$ at the extra slots. An edge that stands where the structured schedule has a raw slot acts like its input with $P(z)=\tfrac12(z^{\mu+1}+z^{\mu-1})$, since $\Omega_A^{-\mu}P(\Omega_A)=\tfrac12(\Omega_A+\Omega_A^\dagger)=A$.

\subsection{The whole circuit}

\paragraph{Slots as controlled unitaries.} Slot $\ell$ applies its operator through a unitary $V_\ell$ on the data and on ancillas of its own. A raw slot uses $W(A_{v_\ell})$ with one ancilla. An edge slot uses the GQSP edge with its control qubit $c$ and the ancilla of $W$, which a Hadamard gate takes from $|0\rangle$ to $|+\rangle$ and back. The operator $O_\ell$ is then the block of $V_\ell$ with its ancillas in $|0\rangle$. On the circuit, the slot is
\begin{equation}\label{eq:CV}
\mathrm CV_\ell=P_0\otimes I+P_1\otimes V_\ell ,
\end{equation}
which becomes $\Gamma_\ell$ when its ancillas are kept in $|0\rangle$. Replacing every slot by $\mathrm CV_\ell$ gives the circuit $\mathcal U_{\mathrm{full}}$ that we run. When no other slot touches the ancillas of a slot, the block of $\mathcal U_{\mathrm{full}}$ with the register and all ancillas in $|0\rangle$ is $F$.

\paragraph{Separate and shared ancillas.} If slots $1$ and $2$ shared one ancilla $a$, inserting $I=\sum_x|x\rangle\langle x|_a$ between them would give
\begin{equation}\label{eq:shared}
\begin{split}
\langle0|_a\,\mathrm CV_2\,\mathrm CV_1\,|0\rangle_a&=\Gamma_2\,\Gamma_1\\
&\quad+\sum_{x\neq0}\langle0|_a\,\mathrm CV_2\,|x\rangle_a\langle x|_a\,\mathrm CV_1\,|0\rangle_a .
\end{split}
\end{equation}
The extra terms carry the part of the state that slot $1$ pushed out of $|0\rangle$ and that slot $2$ brings back, such as $-S_BS_A$ in $\langle0|W(B)W(A)|0\rangle$. They are not products of slot operators, and with separate ancillas they vanish. On the palindrome of $C_3$, with $q=2$ and $Q=10$, separate ancillas reach a test error of $1.0\times10^{-5}$ with Adam alone, while one ancilla shared by all slots stays at $75\%$ at every learning rate and training length that we tried.

The ancilla of $W$ in the edges is the exception. A forward, an inverse or a skipped use leaves it in $|+\rangle$, since
\begin{equation}\label{eq:plusstays}
\begin{gathered}
W(A)\,|+\rangle|\phi\rangle=|+\rangle\,\Omega_A|\phi\rangle,\\
W(A)^\dagger\,|+\rangle|\phi\rangle=|+\rangle\,\Omega_A^\dagger|\phi\rangle
\end{gathered}
\end{equation}
for every data state $|\phi\rangle$. In the basis $|\pm\rangle$, the extra term then contains $\langle-|\,\mathrm CV_1\,|+\rangle=0$. All edge slots therefore share one such ancilla, with one Hadamard gate at the start and one at the end of the circuit.

\paragraph{An edge slot inside the register.} Controlling a product is the same as controlling each of its factors, so in an edge slot every rotation $R_k$ and every use of $W(A)$ is controlled by the control qubit of the register. Otherwise a skipped slot would still rotate $c$ and multiply its branch by $\langle0|R_K\cdots R_0|0\rangle$. Each use of $W(A)$ then has two controls. One more ancilla $e$ reduces them to one with two Toffoli gates, which are $X$ gates controlled by two qubits. We write $\Pi=P_1\otimes|0\rangle\langle0|_c$ for the projection onto the states in which the slot is applied and $c$ is in $|0\rangle$. The Toffoli gate $T=(I-\Pi)\otimes I+\Pi\otimes X_e$ flips $e$ exactly on these states, and
\begin{equation}\label{eq:CCW}
\begin{split}
T\big(|0\rangle\langle0|_e\otimes I&+|1\rangle\langle1|_e\otimes W(A)\big)\,T\,|0\rangle_e\\
&=|0\rangle_e\otimes\big[I+\Pi\,\big(W(A)-I\big)\big].
\end{split}
\end{equation}
The use of $W(A)$ controlled by $e$ is one query, and $e$ returns to $|0\rangle$, since $W(A)$ acts neither on the register nor on $c$. An inverse use works in the same way, with $c$ in $|1\rangle$. One ancilla $e$ thus serves every use of every slot, and an edge slot with $K$ uses costs $K$ queries, $2K$ Toffoli gates and $K+1$ controlled rotations.

\paragraph{Qubits.} Besides the $\log_2D$ qubits of the data, the circuit uses the $q$ qubits of the register, one ancilla per raw slot and one control qubit $c$ per edge slot. If there are edge slots, it also uses the shared ancilla of $W$ and the ancilla $e$. One more qubit, $h$, reads out the result in the Hadamard test. For $L$ slots of one kind, as on a structure-free schedule, this gives
\begin{equation}\label{eq:nqubits}
n=\begin{cases}q+L+1&\text{raw slots only},\\[2pt] q+L+3&\text{edge slots only},\end{cases}
\end{equation}
and the structured schedule $(A,B,A)$ of the time evolution uses $q+6$. On a long schedule, most qubits are therefore ancillas of slots.

\paragraph{The Hadamard test.} We write $|\Phi\rangle=|0\rangle|\psi\rangle$ for the start state, with the register and all ancillas in $|0\rangle$. The test prepares $h$ in $|+\rangle$, applies $\mathcal U_{\mathrm{full}}$ when $h$ is in $|1\rangle$, applies a Hadamard gate to $h$ and measures it. The outcomes $z=+1$ for $|0\rangle$ and $z=-1$ for $|1\rangle$ have the probabilities $p(\pm1)=\frac12(1\pm\mathrm{Re}\,\langle\Phi|\mathcal U_{\mathrm{full}}|\Phi\rangle)$, so the mean of $z$ is $\langle\psi|\Herm(F)|\psi\rangle$. Only the register unitaries need the control by $h$. When $h$ is in $|0\rangle$, no $U_\ell$ acts, the register stays in $|0\rangle$, and every slot acts as the identity. The test thus makes the $N$ queries of $\mathcal U_{\mathrm{full}}$. Since $z^2=1$, the estimate $\hat y=s\bar z$ from the mean $\bar z$ of $M$ outcomes has the variance
\begin{equation}\label{eq:yvar}
\mathrm{Var}(\hat y)=\frac{s^2\big(1-\langle z\rangle^2\big)}{M}=\frac{s^2-\langle\psi|Y|\psi\rangle^2}{M}\le\frac{s^2}{M},
\end{equation}
which gives the bound $M\le s^2/\varepsilon^2$ on the number of runs.

\paragraph{A block encoding of the output.} When the output is passed on inside a larger circuit, it has to be a block encoding of a Hermitian operator. With one more ancilla $b$ in $|+\rangle$, the linear combination of unitaries~\cite{childs2012lcu,gilyen2019qsvt}
\begin{equation}\label{eq:Vherm}
V_{\mathrm{Herm}}=|0\rangle\langle0|_b\otimes\mathcal U_{\mathrm{full}}+|1\rangle\langle1|_b\otimes\mathcal U_{\mathrm{full}}^\dagger
\end{equation}
averages $\mathcal U_{\mathrm{full}}$ and its adjoint when $b$ is kept in $|+\rangle$. Keeping also the register and the ancillas in $|0\rangle$ turns the two into $F$ and $F^\dagger$. The block is therefore $\Herm(F)=Y/s$, a block encoding of the output with the subnormalization $|s|$. A use of $W$ with the extra control by $b$ is still one query through the ancilla $e$, so $V_{\mathrm{Herm}}$ makes $2N$ queries, which is why we quote $Q=2N$.

\paragraph{Gates and parameters.} The circuit also contains gates that use no input. The Toffoli gates and the controlled rotations of the edge slots come in a fixed number per query. The register unitaries are trained as whole matrices and have to be compiled. A general unitary on $n$ qubits takes single-qubit gates and at most
\begin{equation}\label{eq:cnot}
C(n)=\tfrac{23}{48}\,4^n-\tfrac32\,2^n+\tfrac43
\end{equation}
CNOT gates~\cite{shende2006synthesis}, where a CNOT gate is an $X$ gate controlled by one other qubit. In the Hadamard test, every $U_\ell$ is also controlled by $h$, so the $L+1$ register unitaries take at most $(L+1)\,C(q+1)$ CNOT gates, for instance $20(L+1)$ for $q=2$. None of these gates acts on the data, so their number does not depend on $D$. The trained parameters are the three angles of each of the $K+1$ rotations of every edge, the $4^q$ real entries of every generator $G_\ell$, and the scale. A model with $L$ slots, $L_{\mathrm{edge}}$ of them edge slots, therefore has
\begin{equation}\label{eq:params}
P=3(K+1)\,L_{\mathrm{edge}}+4^q(L+1)+1
\end{equation}
real parameters. For the structured schedule $(A,B,A)$ of the time evolution, with $K=11$ and $q=2$, this is $72+64+1=137$.

\subsection{Training settings}\label{app:training}

Every input is $V\,\mathrm{diag}(\lambda_1,\dots,\lambda_D)\,V^\dagger$, with eigenvalues $\lambda_i$ independent and uniform on $[-1,1]$ and with $V$ drawn uniformly from the unitary group. We draw $2000$ training, $300$ validation and $300$ test tuples. The inputs are $4\times4$, except for the chain at $m\ge5$ and for the time evolution, which use $8\times8$ inputs. Every angle of an edge starts as a Gaussian number with mean zero and standard deviation $0.3$. Every generator $G_\ell$ starts as the Hermitian part of a complex matrix whose entries have Gaussian real and imaginary parts with standard deviation $0.5$, and the scale starts at $s=1$.

Adam takes $4000$ steps on random batches of $256$ training tuples, with a learning rate that decays from $0.03$ to zero along a cosine. L-BFGS then works on the whole training set, in $10$ rounds of $20$ iterations for the chain and $60$ rounds for the other targets. For this stage, we divide the loss by its starting value and switch off the stopping tolerances, since the loss is by then so small that L-BFGS would otherwise stop early. On the chain, every start is trained to the end and reported. For the structure-free models, the screen is the first $1000$ steps of Adam, on five starts for the time evolution, of which two are trained to the end, and on eighteen starts for the response, of which four are trained to the end.

On the response, each edge on $H$ starts as the Jacobi--Anger series of $e^{it'x}$ on the eigenvalue $x$ of $H$, kept to the powers $e^{in\theta}$ with $-\mu\le n\le K-\mu$ and divided by its largest size on the unit circle. The start times $t'$ of the four slots of $H$ are $-2$, $-0.67$, $0.67$ and $2$, in the order of the cycle. The twelve other edges start as mixes $0.999\,[a+(1-a)x]$ of the identity and the input, on the eigenvalue $x$ of their input. The values of $a$ are equally spaced from $0.05$ to $0.95$ along the cycle, and the factor $0.999$ keeps every edge below size one.

We simulate in double precision, with gradients from automatic differentiation. Every input is diagonalized once, so that an edge applies its function to the eigenvalues. The simulation carries only the $2^q$ operators of size $D\times D$ that start from the register in $|0\rangle$, never the full state with its ancillas.

\section{The memory of the chain}\label{app:chainmem}
In this appendix, we build the chain on the two structured schedules, show that no smaller register can make it there, and count the memory of the second-order response. The register has $q$ qubits and $d=2^q$ basis states, and we do not count the ancillas of the slots.

\paragraph{The constructions.} In every word of the chain, $A_k$ acts either before all of $A_1,\dots,A_{k-1}$ or after all of them, since each anticommutator puts its input on one side of everything nested inside it. On the palindrome $(m,\dots,2,1,2,\dots,m)$, $A_1$ has one slot, in the centre, and every other input has an earlier slot, before all slots of the inputs of lower index, and a later slot, after all of them. A word of the chain is therefore a choice of one slot for each $A_k$ with $k\ge2$. In the branch recipe, each basis state of the auxiliary qubits is a branch that applies its own set of slots, and the block is the average of the products of the branches, each with a phase. We let every branch apply $A_1$ and the earlier slot of $A_2$, and let one auxiliary qubit choose the slot of each of $A_3,\dots,A_m$, so that $q=m-1$. The $2^{m-2}$ branches, all with the phase one, give
\begin{equation}
F=\frac{1}{2^{m-2}}\sum_{\substack{w\text{ in }C_m\\ A_2\text{ before }A_1}}w ,
\end{equation}
the half of the words of the chain in which $A_2$ acts before $A_1$. Reading a word backwards moves $A_2$ to the other side of $A_1$, so the Hermitian part adds the other half, $\Herm(F)=C_m/2^{m-1}$, and $s=2^{m-1}$. For $m=3$, the branches apply slots $1,2,3$ and slots $2,3,5$ of $(3,2,1,2,3)$, and $F=\tfrac12(A_1A_2A_3+A_3A_1A_2)$.

The shorter schedule $(m-1,\dots,2,1,2,\dots,m-1,m)$ is the palindrome of $C_{m-1}$ followed by one slot of $A_m$. Every branch applies $A_1$ and the last slot, and one auxiliary qubit chooses the slot of each of $A_2,\dots,A_{m-1}$, so again $q=m-1$, and
\begin{equation}
F=\frac{1}{2^{m-2}}\sum_{w'\text{ in }C_{m-1}}A_mw' .
\end{equation}
The Hermitian part replaces each word $A_mw'$ by the average of it and its reverse $\mathrm{rev}(w')A_m$, and reading backwards only permutes the words of $C_{m-1}$, so
\begin{equation}
2^{m-1}\Herm(F)=A_mC_{m-1}+C_{m-1}A_m=C_m .
\end{equation}
For $m=3$, this is the circuit of Fig.~\ref{fig:chainexp}.

\paragraph{The cut at the slot of $A_1$.} Every slot of the chain is raw, so the block and the output are sums of words,
\begin{equation}
\begin{gathered}
sF=\sum_wc_w\,w,\qquad c_w=s\!\!\sum_{b\text{ reading }w}\!\!a_b,\\
s\,\Herm(F)=\sum_wy_w\,w,\qquad y_w=\tfrac12\big(c_w+c^*_{\mathrm{rev}(w)}\big),
\end{gathered}
\end{equation}
where $c_w$ adds the weights $a_b=\langle0|U_LP_{b_L}\cdots U_1P_{b_1}U_0|0\rangle$ of all choices $b$ of applied slots whose product is $w$, with the earliest factor on the right. The output coefficient $y_w$ follows because the adjoint of a word of Hermitian inputs is its reverse. For formal inputs, the model makes the chain exactly when $y_w=1$ for each of its $2^{m-1}$ words and $y_w=0$ for every other word.

On both structured schedules, $A_1$ sits in a single slot $\ell_\ast$. We write a word with one $A_1$ as $vA_1u$, where $u$ is the product of the inputs applied before slot $\ell_\ast$ and $v$ the product of those applied after it. Any part of a choice that reads $u$ combines with any part that reads $v$, and the weight has $P_1$ at the slot, so the sum over choices factorizes,
\begin{equation}
\begin{aligned}
c_{vA_1u}&=s\sum_x\langle0|R_v|x\rangle\,\langle x|L_u|0\rangle,\\
L_u&=\sum_{\text{reading }u}U_{\ell_\ast-1}P_{b_{\ell_\ast-1}}\cdots U_1P_{b_1}U_0,\\
R_v&=\sum_{\text{reading }v}U_LP_{b_L}\cdots U_{\ell_\ast+1}P_{b_{\ell_\ast+1}}U_{\ell_\ast}.
\end{aligned}
\end{equation}
The register factors $L_u$ and $R_v$ collect everything before and after the slot of $A_1$, and $x$ runs over the $d/2$ register basis states whose control qubit is $1$, which make up $P_1$. The history before the slot, the product $u$, therefore reaches the part after it only through these $2^{q-1}$ states, since in the others the slot does not apply $A_1$.

We arrange the coefficients in a table $T$, with a row for every $u$, a column for every $v$, and the entry $T_{uv}=c_{vA_1u}$. It is a sum of $d/2$ tables of rank one, each a column $\langle x|L_u|0\rangle$ times a row $\langle0|R_v|x\rangle$, so $\mathrm{rank}\,T\le d/2$ for any register unitaries. The output table $Y_{uv}=y_{vA_1u}$ also contains $T'_{uv}=c^*_{\mathrm{rev}(u)A_1\mathrm{rev}(v)}$, the coefficient of the reversed word, in which $\mathrm{rev}(v)$ acts before $A_1$. This is the complex conjugate of a table of the same kind, so
\begin{equation}
\mathrm{rank}\,Y\le\mathrm{rank}\,T+\mathrm{rank}\,T'\le d .
\end{equation}
The block alone carries at most $2^{q-1}$ independent histories across the slot of $A_1$, and the Hermitian part, which adds every word read backwards, carries at most $2^{q-1}$ more.

\paragraph{The rank that the chain needs.} For a set $S\subseteq\{2,\dots,m\}$, we let $u_S$ apply the inputs of $S$ in decreasing order of their index and $v_S$ in increasing order. The word $v_{S'}A_1u_S$ is a word of the chain exactly when $S'$ is the complement of $S$. Every input then acts before or after all inputs of lower index, while otherwise some input appears twice or not at all. With rows $u_S$ and columns $v_{S'}$, the table of the chain is therefore a permutation matrix of size $2^{m-1}$, with one entry $1$ in every row and every column, and its rank is $2^{m-1}$. The bound on $\mathrm{rank}\,Y$ gives
\begin{equation}
2^{m-1}\le d=2^q,\qquad q\ge m-1 ,
\end{equation}
on both structured schedules, since the argument uses only the single slot of $A_1$, and both constructions reach it.

On the shorter schedule, the same count can be made within the block alone. There, $A_m$ has only the last slot, so the block holds no word in which $A_m$ acts first, and $y_w=c_w/2$ for every word $w$ in which $A_m$ acts last. With rows $u_S$ and columns $A_mv_{S'}$, for $S,S'\subseteq\{2,\dots,m-1\}$, the table $T$ must therefore be twice a permutation matrix of size $2^{m-2}$, so $2^{m-2}\le d/2$. The block carries half of the histories through its $d/2$ states, and the reversed words, in which $A_m$ acts first, carry the other half.

\paragraph{Matrices of finite size.} The words of the block have at most $2m-1$ factors on the palindrome and $2m-2$ on the shorter schedule. For $D\ge m$, which all our simulations of the chain satisfy, both are below $2D$, so different words stay linearly independent on $D\times D$ Hermitian inputs~\cite{rowen1980polynomial,drensky2000free}, and the bound $q\ge m-1$ holds on matrices as well.

\paragraph{The slots of the baselines.} We now derive the three floors of the quantum baselines on the chain. A use of an input can act on the data forward, as $\Omega_v=\Omega_{A_v}$, the unitary of Eq.~\eqref{eq:branches}, backward, as $\Omega_v^\dagger$, or not at all, so every slot of these circuits is a sum of three terms,
\begin{equation}\label{eq:threeterm}
\mathcal V_\ell=M_\ell^0\otimes I+M_\ell^+\otimes\Omega_{v_\ell}+M_\ell^-\otimes\Omega_{v_\ell}^\dagger ,
\end{equation}
where $M_\ell^0$ and $M_\ell^\pm$ act on all qubits other than the data, and the models differ in which terms they have. A raw slot of RegKAN applies $A_v=\tfrac12(\Omega_v+\Omega_v^\dagger)$ or nothing, so it has all three, M-QSP cannot leave a use out, so $M_\ell^0=0$, and M-QSP with controlled uses, with one use per slot, has no backward use, so $M_\ell^-=0$.

\paragraph{Without skipped uses.} Without the term that does nothing, M-QSP loses the sign of the chain. An uncontrolled use of $A_v=\pm I$ only multiplies the state by $\pm1$, so a circuit that uses an input an even number of times cannot tell $A_k=I$ from $A_k=-I$, while the chain, which is linear in every input, flips its sign, and one output cannot be close to both $T$ and $-T$,
\begin{equation}\label{eq:signfloor}
\max\big(\|Y-T\|,\|Y+T\|\big)\ge\|T\| .
\end{equation}
For inputs that commute, the parity that the number of uses imposes on the output is known to be intrinsic to the query model of M-QSP~\cite{jing2026mqsp}. The same blindness to the sign of an input is also why uncontrolled uses cannot be combined into a controlled one~\cite{araujo2014control,gavorova2020control}.

\paragraph{The baselines on the palindrome.} We write every slot as in Eq.~\eqref{eq:threeterm}, where the $M_\ell$ now include the gates between slots. We treat $\Omega_v$ and $\Omega_v^\dagger$ as independent factors, with the norm whose square is the sum of the squared sizes of the coefficients of all words. On the palindrome, a word with $\Omega_1$ once and $\Omega_1^\dagger$ not at all sets every slot and its direction. Its coefficient in $F$ is a row from the part after the centre, times $M_{\ell_\ast}^+$, times a column from the part before it, so as a table these coefficients have rank at most $\mathrm{rank}\,M_{\ell_\ast}^+$. The Hermitian part adds to these words the reversed words of $F$ that pass the centre through $M_{\ell_\ast}^-$, so their table has rank at most
\begin{equation}
\rho_{\mathrm c}=\mathrm{rank}\,M_{\ell_\ast}^++\mathrm{rank}\,M_{\ell_\ast}^- .
\end{equation}
A raw slot of RegKAN has $M^\pm=\tfrac12U_\ell P_1$, so $\rho_{\mathrm c}=2^q$. M-QSP applies $\Omega_v$ and $\Omega_v^\dagger$ on two orthogonal states of its signal qubit, so $\rho_{\mathrm c}=2$, and its controlled version with one use per slot has no backward use, so $\rho_{\mathrm c}=1$.

Written in these factors, each of the $2^{m-1}$ words of $C_m$ splits into $2^m$ words with the coefficient $2^{-m}$, so $\|C_m\|^2=\tfrac12$. Among the words with $\Omega_1$ at the centre, each set $S$ of inputs before $A_1$ fills a block of $2^{|S|}\times2^{m-1-|S|}$ entries equal to $2^{-m}$, and blocks of different $S$ share no row and no column. The table of $C_m$ thus has $2^{m-1}$ equal nonzero singular values, each with the square $2^{-m-1}$. By the Eckart--Young theorem~\cite{eckart1936approximation}, the closest matrix of rank at most $\rho$, in the sum of squared entries, keeps the $\rho$ largest singular values. A table of rank at most $\rho_{\mathrm c}$ therefore misses the chain by a squared error of at least $(2^{m-1}-\rho_{\mathrm c})\,2^{-m-1}$, and the words with $\Omega_1^\dagger$ at the centre add the same, so
\begin{equation}\label{eq:centrerank}
\frac{\|s\,\Herm(F)-C_m\|}{\|C_m\|}\ge\sqrt{\max\big(0,1-\rho_{\mathrm c}/2^{m-1}\big)} .
\end{equation}

\paragraph{Without backward uses.} In the same factors, a circuit without backward uses has a block $F$ made only of words in the $\Omega_v$, and its Hermitian part adds only their adjoints, words in the $\Omega_v^\dagger$ alone. Of the $2^m$ words into which each word of $C_m$ splits, all with the same coefficient, these are two, so $s\,\Herm(F)$ can match at most the share $2/2^m$ of the squared norm of $C_m$, and on any schedule and with any register
\begin{equation}\label{eq:directionfloor}
\frac{\|s\,\Herm(F)-C_m\|}{\|C_m\|}\ge\sqrt{1-2^{1-m}} .
\end{equation}

\paragraph{The memory of the response.} On the sandwich $(A,H,B,H,C,H,A)$, the observable $C$ has a single slot. With $M=C(t_1+t_2)\,B(t_1)=E_1CE_2$, where $E_1=e^{iH(t_1+t_2)}$ and $E_2=e^{-iHt_2}Be^{-iHt_1}$, the response $J_3=2\Herm(AM-MA)$ is
\begin{equation}
\begin{aligned}
J_3={}&AE_1\,C\,E_2-E_1\,C\,E_2A\\
&+E_2^\dagger\,C\,E_1^\dagger A-AE_2^\dagger\,C\,E_1^\dagger ,
\end{aligned}
\end{equation}
a sum of four products $L\,C\,R$, with $L$ and $R$ independent of $C$. A linear map $\Phi$ of $D\times D$ matrices can be written as $\Phi(X)=\sum_kL_kXR_k$, and the smallest number of terms is its operator-Schmidt rank $\rho$~\cite{nielsen2003schmidt}. It equals the rank of the $D^2\times D^2$ matrix with the entry $\langle a|\Phi(|b\rangle\langle c|)|e\rangle$ in row $(a,b)$ and column $(c,e)$, to which each term contributes the rank-one matrix $(L_k)_{ab}(R_k)_{ce}$. For $\Phi$, the four-term formula with any matrix $X$ in place of $C$, we find $\rho=4$ on every test input, with $D=4$.

On the register side, the slot of $C$ applies $P_0\otimes I+P_1\otimes C$, and splitting the block there gives
\begin{equation}
F=F_0+\sum_x\mathcal L_x\,C\,\mathcal R_x .
\end{equation}
Here $F_0$ collects the products that skip the slot, $x$ runs over the $d/2$ register states with the control qubit on, and $\mathcal R_x$ and $\mathcal L_x$ are the parts of the circuit before and after the slot, which take the register from $|0\rangle$ to $|x\rangle$ and back. The output holds these $d/2$ products and their adjoints $\mathcal R_x^\dagger C\mathcal L_x^\dagger$. If the model makes $J_3$, the part from $F_0$ vanishes, since $J_3$ vanishes at $C=0$. The rest is linear in $C$ and agrees with $\Phi$ on Hermitian matrices, which span all complex matrices, so it splits $\Phi$ into at most $d$ terms, and
\begin{equation}
d\ \ge\ \rho=4,\qquad q_{\min}=2\quad\text{on the sandwich}.
\end{equation}
Again, only half of the $d$ states carry $C$ across its slot, and the Hermitian part doubles their number.

When a schedule reads $C$ in $n_C$ slots, raw or through edges, we take the derivative of the output at $C=0$ instead. An edge applies a function $f$ to the eigenvalues of its input, so for a Hermitian $X$,
\begin{equation}
f(\varepsilon X)=f(0)\,I+\varepsilon f'(0)\,X+O(\varepsilon^2),
\end{equation}
and a raw slot has $f(x)=x$. At $C=0$, every slot of $C$ applies a number, and the derivative of the block in the direction $X$ is a sum over the $n_C$ slots, each passing through its $d/2$ states with the control qubit on. With the adjoint added, the derivative of the output is a sum of at most $n_C\,d$ products $L\,X\,R$. Since $J_3$ is linear in $C$, this derivative equals $\Phi(X)$ if the model makes the response, so
\begin{equation}
n_C\,2^q\ \ge\ 4 ,
\end{equation}
which on the cycle $(H,A,B,C)^4$, with $n_C=4$, allows a register of a single qubit.
\bibliography{refs,final_extra}

\end{document}